\documentclass[12pt]{article}
\usepackage{eurosym}
\usepackage{amsmath}
\usepackage{amsfonts}
\usepackage{makeidx}
\usepackage{amssymb}
\usepackage{times}
\usepackage{anysize}
\usepackage{pst-node}
\usepackage{pst-tree}
\usepackage{lscape}
\usepackage{graphics,graphicx}
\usepackage{hyperref}
\usepackage{cite}
\usepackage{enumerate}
\usepackage{enumitem}
\usepackage{caption}
\usepackage{subcaption}
\usepackage{xcolor}

\makeatletter
\def\pstree@balancedfit#1#2{\edef\next{\noexpand\pstree@@balancedfit#1\noexpand\@nil#2\noexpand\@nil}\next
\ifnum\pst@cntg=\z@
\pstree@max{#1}\pst@cnth
\else
\pstree@max{#2}\pst@cnth
\fi
\advance\pst@cnth\pst@cnth
\advance\pst@cnth\psk@thistreesep\relax
\advance\pst@cnth\pstree@tspace\relax
\gdef\pstree@tspace{\z@}}
\def\pstree@@balancedfit#1,#2\@nil#3,#4\@nil{\ifnum#1=\pstree@stop
\let\next\relax
\pst@cntg=\@ne
\else
\ifnum#3=\pstree@stop
\let\next\relax
\pst@cntg=\z@
\else
\def\next{\pstree@@balancedfit#2\@nil#4\@nil}\fi
\fi
\next}
\makeatother
\psset{fillstyle=solid}

\newtheorem{theorem}{Theorem}[section]

\newtheorem{assumption}{Assumption}

\newtheorem{corollary}[theorem]{Corollary}

\newtheorem{definition}[theorem]{Definition}
\newtheorem{example}[theorem]{Example}

\newtheorem{lemma}[theorem]{Lemma}

\newtheorem{proposition}[theorem]{Proposition}
\newtheorem{remark}[theorem]{Remark}

\newenvironment{proof}[1][Proof]{\noindent\textbf{#1.} }{\ \rule{0.5em}{0.5em}}
\marginsize{2cm}{2cm}{1cm}{1cm}

\input{tcilatex}
\begin{document}

\title{Metastability of Phase Transitions and Universality of Critical
Exponents for Lattice Quantum Systems}
\author{J.-B. Bru \and W. de Siqueira Pedra \and K. Rodrigues Alves}
\date{\today }
\maketitle

\begin{abstract}
Although long conjectured, first-order phase transitions are expected to be
characterized by divergent fluctuations with universal critical exponents --
that is, exponents determined not by microscopic details, but by general
properties of the system. Here, we prove this assertion by introducing a
unified framework that combines catastrophe theory, cluster expansions, and
a general theory of lattice quantum systems with mean-field interactions. We
demonstrate our approach using explicit, analytically perturbed mean-field
models. As a concrete application, we analyze the strong-coupling Hubbard
model with two mean-field components. The model exhibits the coexistence of
a supermagnetic and superconducting fluids, with notable physical
implications that extend beyond the method itself.\bigskip {}

\bigskip {}

\end{abstract}

\tableofcontents

\section{Introduction}

The phase diagram of a thermodynamic system partitions its parameter space
into distinct phases. Within each phase, thermodynamic potentials -- such as
the canonical free energy density or grand-canonical pressure -- are smooth
functions of the control parameters. At phase boundaries, however, these
potentials exhibit non-analyticities, with discontinuities typically
appearing in their first or higher derivatives. A first-order phase
transition is characterized by a discontinuity in the first derivative of
the relevant potential, which is intrinsically linked to divergent
macroscopic fluctuations. Conversely, the domain where these macroscopic
fluctuations diverge should serve to define all first-order phase
transitions.

The notion of a phase transition is central to equilibrium statistical
mechanics, with the Ising model serving as its first paradigmatic example in
mathematical physics. Phase transitions are associated with key
thermodynamic phenomena such as symmetry breaking and long-range order, as
seen in superconductors. A major advance in the mathematical theory of phase
transitions was established by Pirogov and Sinai. Their original framework 
\cite{Pirogov-Sinai1,Pirogov-Sinai2} (see also \cite{Sinai} or \cite{Minlos}
for pedagogical introductions) was formulated for classical statistical
mechanics, but a quantum extension was subsequently developed to analyze the
stability and continuity of phase diagrams under perturbations (see, e.g., 
\cite{Frohlich-RB-Uelt}, as well as references therein for various
extensions, simplifications, and applications).

While this general framework is well suited for short-range quantum systems
exhibiting discrete symmetry breaking, it does not directly apply to
continuous symmetry breaking or mean-field models. Nevertheless, mean-field
models remain an invaluable tool for describing phase transitions
mathematically, with classic examples including the Curie-Weiss model \cite[%
Chapter 2]{Curie-Weiss}) and BCS-type systems \cite[Chapter VII, Section 4]%
{Thou}. Furthermore, such mean-field models can be formally linked to
short-range interparticle interactions via the so-called Kac or van der
Waals limit (see, e.g., \cite{Kac-limitproceeding,Kac-limit}).

In this paper, we present an alternative approach for lattice quantum
systems (e.g., quantum spins/qudits or fermions on lattices) that exhibit
continuous symmetry breaking and feature mean-field interactions. Using
explicit yet broad, very general mean-field models, we provide a rigorous
demonstration of how catastrophe theory can be used to evaluate the
(meta)stability of phase diagrams under analytic perturbations. Notice that,
heuristically, interpreting phase transitions in terms of catastrophe theory
is a well-known approach. See, for instance, the classical book \cite%
{StewPost}. The novelty of our work lies in presenting a complete
mathematical analysis of the equilibrium states of a class of microscopic
quantum models, which essentially involves results from catastrophe theory
(along with various other arguments of different areas of mathematics).

Furthermore, we establish that the divergence of macroscopic fluctuations is
indeed a universal hallmark of first-order phase transitions. In physics,
these divergent fluctuations are quantified by critical exponents. While
critical exponents are broadly expected to be universal -- depending solely
on key global properties rather than microscopic details -- rigorous proofs
remain missing in many important cases. Here, we establish this universality
within our framework, as in Theorem \ref{theofin1-pertubed copy(1)}. In more
precise terms, this universality manifests as the invariance of critical
exponents under broad classes of perturbations. Provided the perturbation is
sufficiently small, its specific microscopic structure is irrelevant to the
scaling behavior.

The paper is structured according to a progressively increasing level of
complexity, starting with a transparent pedagogical example before advancing
to more complex systems. We begin with a lattice fermion model exhibiting a
superconducting phase transition derived from the strong-coupling
BCS-Hubbard model -- a system extensively studied in \cite{BruPedra1} for
its rich phase diagram. To enrich the physics and leverage the full
apparatus of catastrophe theory, we extend this model by introducing an
additional mean-field interaction that drives a \emph{supermagnetic} phase
transition. To our knowledge, such an interaction has not previously been
considered in condensed matter physics. It can generate a supermagnetic
fluid coexisting with a superconducting condensate of fermion pairs -- a
phase combination that may hold significant physical relevance.

This initial model serves as a pedagogical example, allowing the reader to
grasp the core mathematical framework without getting bogged down in overly
technical machinery, while still capturing physically compelling properties.
It is presented in Section \ref{Example of Mean-Field Models copy(1)}, with
the main theoretical results summarized in Theorems \ref{theofin1-pertubed
copy(2)} and \ref{theofin1-pertubed copy(1)}, as well as Corollary \ref%
{theofin1-pertubed}.

Next, in Section \ref{Example of Mean-Field Models}, we demonstrate how
these results extend naturally to a broad class of mean-field models. To
avoid unnecessary technical overhead, we omit the explicit statements of the
corresponding theorems and corollaries, as they are fully analogous to those
derived in the introductory example. Nevertheless, this section plays a key
role: it formalizes our mathematical framework and precisely defines the
space of admissible perturbations, which encompasses a vast parameter space.

Our approach integrates catastrophe theory \cite{kaue1} with cluster
expansions \cite{Ueltschi} and the general theory \cite{BruPedra2} of
lattice quantum systems with mean-field interactions. In Sections \ref%
{Example of Mean-Field Models copy(1)}--\ref{Example of Mean-Field Models},
we focus on key order parameters determined by a min-max variational
problem, referred to as the thermodynamic game in \cite{BruPedra2}.

Beyond order parameters, a central question concerns the behavior of
equilibrium states, which encode all correlation functions at equilibrium.
Leveraging the characterization of equilibrium states from \cite{BruPedra2},
Section \ref{Complementary Results} investigates their stability under
perturbations. Although this non-trivial analysis requires a sophisticated
mathematical apparatus, it allows us to generalize our main stability
results for phase diagrams. Specifically, we prove the metastability of
equilibrium states under perturbations in systems governed by mean-field
attractions, as formulated in Theorem \ref{Metastable states prop}.

Mean-field attractions are indeed the primary drivers of phase transitions
in these models. In Sections \ref{Mean-field}, \ref{Thm study}, and \ref%
{Section thm study general}, we demonstrate that catastrophes in mean-field
systems stem exclusively from attractive interactions, whereas the repulsive
case remains trivial from a catastrophe-theoretic perspective.

Finally, Section \ref{Appendix} provides essential background material and
auxiliary proofs. While Sections \ref{Cluster Expansions}--\ref{Catastrophe
Theory} briefly review established results on cluster expansions \cite%
{Ueltschi} and catastrophe theory \cite{kaue1}, and Section \ref{Elementary
Study of the Concrete Example} collects explicit (if tedious) computations,
Section \ref{Technical} contains several technical results central to our
main framework. Specifically, Section \ref{Technical} establishes key
properties of multivariable real functions ($\mathbb{R}^{d}\rightarrow 
\mathbb{R}$) that ensure the broad applicability of our approach. While
parts of this section review standard material, several results are novel
or, at least, less conventional. Notable among these is Theorem \ref{th Hess
cont conv}, a version of Alexandrov's theorem that provides an explicit way
to compute the Hessian of convex functions. In the context of statistical
mechanics, this result endows macroscopic fluctuations with a generic
mathematical meaning -- analogous to how Griffiths' arguments \cite[Appendix
C]{BruZagrebnov8} establish the existence of expectation values.
Furthermore, Proposition \ref{critical exponents} serves as a cornerstone
for our discussion of universal critical exponents, presenting a result
that, to our knowledge, does not appear in standard textbooks. Lastly, Lemma %
\ref{Frobenius} offers a practical tool for characterizing the dimension of
submanifolds associated with phase transitions, arising as a direct
application of Frobenius' theorem (see, e.g., \cite[Section 4.1, Theorem 1]%
{Agricola} or \cite[Chapter II\ Theorem 1.1]{frob}).

\begin{remark}[Quantum spin (qudit) systems]
\label{Quantum spin systems}\mbox{ }\newline
Our analysis focuses on lattice-fermion systems, which present additional
technical subtleties compared to quantum spin (qudit) systems due to the
non-commutativity of fermionic operators across distinct lattice sites.
Nevertheless, all methods developed here extend straightforwardly to quantum
spin (qudit) systems with minimal modifications. In particular, both the
cluster expansion techniques (see, e.g., \cite{xuan2023high}) and the
general framework for lattice quantum systems with mean-field interactions 
\cite{BruPedra2} apply directly to quantum spins (qudits).
\end{remark}

\begin{remark}[Periodic quantum lattice systems]
\label{Periodic quantum lattice systems}\mbox{ }\newline
Our analysis focuses on translation-invariant lattice-fermion systems.
However, all results extend directly to spatially periodic systems by
appropriately redefining the spin set\footnote{%
Indeed, the lattice points within a spatial period can be mapped to a single
site on an equivalent lattice, provided the spin set is expanded accordingly.%
}. A completely analogous argument applies to quantum spin models (qudits).
\end{remark}

\section{Universality of Critical Exponents for a Dual-Order Model\label%
{Example of Mean-Field Models copy(1)}}

Describing phase transitions in fermionic systems through the lens of
catastrophe theory is mathematically involved, particularly for readers
unfamiliar with catastrophe theory or the algebraic formulation of fermion
systems via CAR algebras. To transparently demonstrate our methodology, we
begin with an accessible fermionic model. This is a novel mean-field model
with two competing or coexisting long-range orders -- superconducting and
supermagnetic.

\subsection{Superconducting--Supermagnetic Model\label{Section model elem1}}

We consider a system of spin-$1/2$ fermions on a $d$-dimensional lattice $%
\mathfrak{L}\doteq \mathbb{Z}^{d}$ ($d\in \mathbb{N}$), with internal spin
degrees of freedom $\mathrm{S}=\{\uparrow ,\downarrow \}$. Let $\mathcal{P}_{%
\mathrm{f}}\subseteq 2^{\mathfrak{L}}$ denote the collection of all finite
subsets of $\mathfrak{L}$. Our pedagogical model has its local Hamiltonians
defined by%
\begin{eqnarray}
H_{\Lambda }^{MF} &\doteq &\sum_{x\in \Lambda }\left( -\mu \left(
n_{x,\uparrow }+n_{x,\downarrow }\right) -h\left( n_{x,\uparrow
}-n_{x,\downarrow }\right) +2\lambda n_{x,\uparrow }n_{x,\downarrow }\right)
\notag \\
&&-\frac{\gamma _{1}}{|\Lambda |}\sum_{x,y\in \Lambda }a_{x,\uparrow }^{\ast
}a_{x,\downarrow }^{\ast }a_{y,\downarrow }a_{y,\uparrow }-\frac{\gamma _{2}%
}{|\Lambda |}\sum_{x,y\in \Lambda }a_{x,\uparrow }^{\ast }a_{x,\downarrow
}a_{y,\downarrow }^{\ast }a_{y,\uparrow }  \label{ssssdsdsdbis}
\end{eqnarray}%
for any finite subset $\Lambda \in \mathcal{P}_{\mathrm{f}}$, real
parameters $\mu ,h\in \mathbb{R}$ and $\lambda ,\gamma _{1},\gamma _{2}\in 
\mathbb{R}_{0}^{+}$. The operator\footnote{%
Here, $\mathfrak{e}_{x,\mathrm{s}}$ is the canonical orthonormal basis of
the one-particle Hilbert space $\ell ^{2}(\mathfrak{L}\times \mathrm{S})$.
I.e., $\mathfrak{e}_{x,\mathrm{s}}\left( y,\mathrm{t}\right) =1$ only if $%
y=x $ and $\mathrm{t}=\mathrm{s}$. Otherwise, $\mathfrak{e}_{x,\mathrm{s}%
}\left( y,\mathrm{t}\right) =0$. See also Section \ref{CAR Algebras} for
more details.} $a_{x,\mathrm{s}}^{\ast }\doteq a^{\ast }(\mathfrak{e}_{x,%
\mathrm{s}})$ ($a_{x,\mathrm{s}}\doteq a(\mathfrak{e}_{x,\mathrm{s}})$)
creates (annihilates) a fermion with spin $\mathrm{s}\in \{\uparrow
,\downarrow \}$ at lattice position $x\in \mathbb{Z}^{d}$, whereas $n_{x,%
\mathrm{s}}\doteq a_{x,\mathrm{s}}^{\ast }a_{x,\mathrm{s}}$ is the particle
number operator at position $x$ and spin $\mathrm{s}$. The individual terms
of the right-hand side of (\ref{ssssdsdsdbis}) represent the following
physical quantities:

\begin{itemize}
\item The first on-site term represents the strong coupling limit of the
kinetic energy, also called \textquotedblleft atomic
limit\textquotedblright\ in the context of the Hubbard model; see, e.g., 
\cite{atomiclimit1,atomiclimit2}. In this context, $\mu \in \mathbb{R}$ is
the chemical potential (or average energy per particle).

\item The second on-site term represents the interaction of the spins with
an external magnetic field $h\in \mathbb{R}$.

\item The third on-site term, with $\lambda \in \mathbb{R}_{0}^{+}$,
corresponds to the (screened) Coulomb repulsion, as in the standard Hubbard
model.

\item The fourth mean-field term, with $\gamma _{1}\in \mathbb{R}_{0}^{+}$,
corresponds to the BCS interaction represented in the real space ($x$%
--space) for a specific choice of the BCS momentum-dependent coupling
function.

\item The final mean-field term, involving $\gamma _{2}\in \mathbb{R}%
_{0}^{+} $, is an additional attractive interaction that exchanges spin-up
and spin-down particles between lattice sites $x$ and $y$. Notice that the
local operator $a_{x,\uparrow }^{\ast }a_{x,\downarrow }$ is the
spin-raising operator at site $x$, and $a_{y,\downarrow }^{\ast
}a_{y,\uparrow }$ is the spin-lowering operator at site $y$.
\end{itemize}

For $\gamma _{2}=0$, this model was extensively studied in \cite{BruPedra1}
and displays a rich phase diagram containing various phase transitions,
including a superconducting phase transition, the Meissner effect, the
possible coexistence of superconducting and ferromagnetic phases, and a
superconductor--Mott insulator transition. A two-band extension of this
system was subsequently analyzed in \cite{BruPedraAniko} to investigate
electron--hole asymmetry in high-$T_{c}$ superconductors as well as the
reentering behavior \footnote{%
The reentering behavior occurs when the system becomes superconducting below
a critical temperature $T_{1}$, and then develops magnetic order without
superconductivity below a second critical temperature $T_{2}<T_{1}$.}.

Compared to these previous studies, we incorporate a second mean-field term
with $\gamma _{2}\in \mathbb{R}_{0}^{+}$ to provide a richer application of
catastrophe theory. While such a term is, to our knowledge, unconventional
in condensed matter physics, it induces a distinct supermagnetic phase that
can coexist with the superconducting one. This exotic and non-standard phase
suggests potential physical relevance that merits further study.

\subsection{Thermodynamic Study\label{Section model elem2}}

As is usual in quantum statistical mechanics at equilibrium, one analyses
the above quantum many-body model in the thermodynamic limit, which is
defined by so-called van Hove sequences in the lattice $\mathfrak{L}$. For
simplicity, we consider cubic boxes 
\begin{equation}
\Lambda _{L}\doteq \{(x_{1},\ldots ,x_{d})\in \mathfrak{L}:|x_{1}|,\ldots
,|x_{d}|\leq L\}\ ,\qquad L\in \mathbb{N},  \label{eq:def lambda n}
\end{equation}%
to define the thermodynamic limit. Then, at any given inverse temperature $%
\beta \in \mathbb{R}^{+}$, one considers the infinite-volume pressure, which
corresponds for the model (\ref{ssssdsdsdbis}) to the quantity 
\begin{equation}
\mathrm{P}_{0}^{MF}\doteq \underset{L\rightarrow \infty }{\lim }\frac{1}{%
\beta |\Lambda _{L}|}\ln \mathrm{Trace}\left( \mathrm{e}^{-\beta H_{\Lambda
_{L}}^{MF}}\right) \ .  \label{Pressure 0}
\end{equation}%
By \cite[Theorem 5.8]{BruPedra2}, this limit is well-defined and given by a
variational problem over permutation-invariant states. By \cite[Theorem 2.36]%
{BruPedra2}, the thermodynamic pressure is also equal to a variational
problem over complex numbers:%
\begin{equation}
\mathrm{P}_{0}^{MF}=\sup_{c=(c_{1},c_{2})\in \mathbb{C}^{2}}\left\{ \mathrm{P%
}_{0}^{SR}(c)-\gamma _{1}\left\vert c_{1}\right\vert ^{2}-\gamma
_{1}\left\vert c_{2}\right\vert ^{2}\right\} ,  \label{P0-simple}
\end{equation}%
where $\mathrm{P}_{0}^{SR}(c)$ is the thermodynamic pressure associated with
the permutation-invariant Hamiltonian 
\begin{eqnarray}
H_{\Lambda _{L}}^{SR}(c) &\doteq &\sum_{x\in \Lambda _{L}}(-\mu \left(
n_{x,\uparrow }+n_{x,\downarrow }\right) -h\left( n_{x,\uparrow
}-n_{x,\downarrow }\right) +2\lambda n_{x,\uparrow }n_{x,\downarrow }  \notag
\\
&&\qquad -\gamma _{1}\left( c_{1}a_{x,\uparrow }^{\ast }a_{x,\downarrow
}^{\ast }+\overline{c_{1}}a_{x,\downarrow }a_{x,\uparrow }\right) -\gamma
_{2}\left( c_{2}a_{x,\uparrow }^{\ast }a_{x,\downarrow }+\overline{c_{2}}%
a_{x,\downarrow }^{\ast }a_{x,\uparrow }\right) ).  \label{P0-simplebis0}
\end{eqnarray}%
In other words, 
\begin{equation}
\mathrm{P}_{0}^{SR}(c)\doteq \underset{L\rightarrow \infty }{\lim }\frac{1}{%
\beta |\Lambda _{L}|}\ln \mathrm{Trace}\left( \mathrm{e}^{-\beta H_{\Lambda
_{L}}^{SR}(c)}\right) =\beta ^{-1}\ln \mathrm{Trace}\left( \mathrm{e}%
^{-\beta \mathrm{U}\left( c\right) }\right)  \label{P0-simplebis00}
\end{equation}%
where, for any $c=(c_{1},c_{2})\in \mathbb{C}^{2}$, 
\begin{eqnarray}
\mathrm{U}\left( c\right) &\doteq &-\mu \left( n_{0,\uparrow
}+n_{0,\downarrow }\right) -h\left( n_{0,\uparrow }-n_{0,\downarrow }\right)
+2\lambda n_{0,\uparrow }n_{0,\downarrow }  \notag \\
&&-\gamma _{1}\left( c_{1}a_{0,\uparrow }^{\ast }a_{0,\downarrow }^{\ast }+%
\overline{c_{1}}a_{0,\downarrow }a_{0,\uparrow }\right) -\gamma _{2}\left(
c_{2}a_{0,\uparrow }^{\ast }a_{0,\downarrow }+\overline{c_{2}}%
a_{0,\downarrow }^{\ast }a_{0,\uparrow }\right) .  \label{P0-simplebis}
\end{eqnarray}%
The function to be maximized in Equation (\ref{P0-simple}) is
straightforward to compute (see Section \ref{Elementary Study of the
Concrete Example copy(1)}), which demonstrates that the supremum can be
restricted to real parameters: 
\begin{equation}
\mathrm{P}_{0}^{MF}=\sup_{x\in \mathbb{R}^{2}}F_{0}\left( x;\left( \mu
,h,\lambda ,\gamma _{1},\gamma _{2}\right) \right) ,\qquad \mu ,h\in \mathbb{%
R},\ \lambda ,\gamma _{1},\gamma _{2}\in \mathbb{R}_{0}^{+},
\label{P0-simple2}
\end{equation}%
where, for any $x=(x_{1},x_{2})\in \mathbb{R}^{2}$ and parameter vector $%
u=(u_{1},\ldots ,u_{5})\in \mathbb{R}^{5}$, 
\begin{equation}
F_{0}\left( x;u\right) =\beta ^{-1}\ln 2+u_{1}+\beta ^{-1}\ln \left( \cosh
\left( \beta h_{x_{2}}\right) +\mathrm{e}^{-u_{3}\beta }\cosh \left( \beta
g_{x_{1}}\right) \right) -u_{4}x_{1}^{2}-u_{5}x_{2}^{2}  \label{P0-simple3}
\end{equation}%
with 
\begin{equation}
h_{x_{2}}\doteq \sqrt{u_{2}^{2}+u_{5}^{2}x_{2}^{2}}\qquad \text{and}\qquad
g_{x_{1}}\doteq \sqrt{(u_{1}-u_{3})^{2}+u_{4}^{2}x_{1}^{2}}.
\label{P0-simple4}
\end{equation}%
Since $u_{2}=h$ is a magnetic field, observe from this last equality that
the mean-field attraction with $u_{5}=\gamma _{2}\in \mathbb{R}_{0}^{+}$ has
the effect of a magnetic field that is orthogonal to $h$.

By exploiting the self-consistency of equilibrium states (Section \ref%
{Section effective theories}) or directly using (\ref{P0-simple}) alongside
explicit computations, one can show that any solution $(y_{1},y_{2})\in 
\mathbb{R}^{2}$ to the variational problem (\ref{P0-simple}) satisfies the
Euler-Lagrange (or self-consistent) equations%
\begin{equation}
2y_{1}=\omega _{\left( y_{1},y_{2}\right) }\left( a_{0,\uparrow }^{\ast
}a_{0,\downarrow }^{\ast }+a_{0,\downarrow }a_{0,\uparrow }\right) \qquad 
\text{and}\qquad 2y_{2}=\omega _{\left( y_{1},y_{2}\right) }\left(
a_{0,\uparrow }^{\ast }a_{0,\downarrow }+a_{0,\downarrow }^{\ast
}a_{0,\uparrow }\right) ,  \label{selfconsistency eq simple}
\end{equation}%
where 
\begin{equation*}
\omega _{\left( y_{1},y_{2}\right) }\left( \ \cdot \ \right) \doteq \frac{%
\mathrm{Trace}\left( \ \cdot \ \mathrm{e}^{-\beta \mathrm{U}\left(
y_{1},y_{2}\right) }\right) }{\mathrm{Trace}\left( \mathrm{e}^{-\beta 
\mathrm{U}\left( y_{1},y_{2}\right) }\right) }.
\end{equation*}%
This last equation defines a Gibbs state acting on the CAR algebra of a
single lattice site $0$ at inverse temperature $\beta \in \mathbb{R}^{+}$;
we refer to Section \ref{CAR Algebras} for additional background. More
generally, by combining the variational framework over states developed in 
\cite{BruPedra2} (see (\ref{BCS main theorem 1eq})) with Equations (\ref%
{P0-simple})--(\ref{P0-simple3}), \emph{all correlation functions} can be
determined analytically.

\subsection{Phase Transitions and Catastrophe Theory\label{Section model
elem3}}

As seen from Equation (\ref{selfconsistency eq simple}), the quantity $y_{1}$
is naturally interpreted as the expectation value of the Cooper field
forming the superconducting condensate, while $y_{2}$ represents the
expectation value of the supermagnetic field orthogonal to the applied
magnetic field.

Note that $(y_{1},y_{2})=(0,0)$ is always a critical point\footnote{%
That is, $\partial _{x_{1}}F_{0}\left( 0;u\right) =\partial
_{x_{2}}F_{0}\left( 0;u\right) =0$ for any $u\in \mathbb{R}^{5}$. See
Equations (\ref{critical point})--(\ref{derivative1bis}).} of $F_{0}$, which
follows directly from the smoothness and even parity of this function (see (%
\ref{P0-simple3})--(\ref{P0-simple4})). For high temperatures, i.e.,
sufficiently small $\beta \in \mathbb{R}^{+}$, $0\in \mathbb{R}^{2}$ is the 
\emph{unique} solution to the variational problem (\ref{P0-simple2}), by
Lemma \ref{lemma cardinality}.

To a first approximation, the phase diagram of the fermionic system can be
characterized by the parameter regime where $(y_{1},y_{2})=(0,0)$ is the
unique solution to the variational problem (\ref{P0-simple2}). A more
refined description would involve mapping regions where either $y_{1}\neq 0$
or $y_{2}\neq 0$, as well as regions of coexistence where $y_{1},y_{2}\neq 0$%
. While such a complete phase analysis could be achieved by examining all
critical points in (\ref{derivative1})--(\ref{derivative2}) following \cite[%
Section 7]{BruPedra1}, it lies beyond the scope of this paper. Instead, our
first objective is to demonstrate, in a pedagogical manner, how catastrophe
theory can be systematically applied to carry out this analysis.

Specifically, we utilize a (convenient) classification theorem of
catastrophe theory to investigate the phase diagram and its structural
stability under perturbations. In fact, the classification theorem that we
use (Theorem \ref{theofin1bis}) takes into account intrinsic physical
symmetries of the models under consideration. It was proven for this exact
reason and previous (less specific) classification theorems do not yield
useful results. In this context, evaluating the degeneracy of the following
Hessian%
\begin{equation}
H\left[ F_{0}\right] \left( 0;u\right) \doteq \left( 
\begin{array}{cc}
\partial _{x_{1}}^{2}F_{0}\left( 0;u\right) & \partial _{x_{1}}\partial
_{x_{2}}F_{0}\left( 0;u\right) \\ 
\partial _{x_{2}}\partial _{x_{1}}F_{0}\left( 0;u\right) & \partial
_{x_{2}}^{2}F_{0}\left( 0;u\right)%
\end{array}%
\right) \in \mathcal{B}\left( \mathbb{R}^{2}\right)  \label{Hessian-example}
\end{equation}%
at the critical point $0\in \mathbb{R}^{2}$ and for fixed parameters $u\in 
\mathbb{R}^{5}$ is essential. In Section \ref{Study of Critical Points} we
show that the corank 
\begin{equation}
r\doteq \dim \ker H\left[ F_{0}\right] \left( 0;u\right)  \label{corank00}
\end{equation}%
of the Hessian at the critical point $0\in \mathbb{R}^{2}$ can be \emph{any}
number in $\left\{ 0,1,2\right\} $, depending on the parameters $u\in 
\mathbb{R}^{5}$. When $r=0$, the function $F_{0}$ is locally equivalent, in
a neighborhood of the origin $0\in \mathbb{R}^{2}$, to a non-degenerate
quadratic form in $x_{1}$ and $x_{2}$. A catastrophe occurs only for $r\in
\{1,2\}$, which physically corresponds to the emergence of a phase
transition.

Assume that $r\in \{1,2\}$ at a fixed parameter vector $u=\left( \mu
,h,\lambda ,\gamma _{1},\gamma _{2}\right) \in \mathbb{R}^{5}$. A
catastrophe unfolds because an arbitrarily small perturbation of $u$ gives
rise to new local maximizers of $F_{0}(\cdot ;u)$, displacing the
equilibrium state away from the origin $0\in \mathbb{R}^{2}$. To classify
all admissible catastrophes in this system, one has to examine the
expectation values 
\begin{eqnarray}
\partial _{u_{1}}F_{0}\left( x;u\right) &=&\omega _{x}\left( n_{0,\uparrow
}+n_{0,\downarrow }\right) ,  \label{u1} \\
\partial _{u_{2}}F_{0}\left( x;u\right) &=&\omega _{x}\left( n_{0,\uparrow
}-n_{0,\downarrow }\right) ,  \label{u2} \\
\partial _{u_{3}}F_{0}\left( x;u\right) &=&2\omega _{x}\left( n_{0,\uparrow
}n_{0,\downarrow }\right) ,  \label{u3} \\
\partial _{u_{4}}F_{0}\left( x;u\right) &=&x_{1}\omega _{x}\left(
a_{0,\uparrow }^{\ast }a_{0,\downarrow }^{\ast }+a_{0,\downarrow
}a_{0,\uparrow }\right) -x_{1}^{2},  \label{u4} \\
\partial _{u_{5}}F_{0}\left( x;u\right) &=&x_{2}\omega _{x}\left(
a_{0,\uparrow }^{\ast }a_{0,\downarrow }+a_{0,\downarrow }^{\ast
}a_{0,\uparrow }\right) -x_{2}^{2},  \label{u5}
\end{eqnarray}%
near the origin $0\in \mathbb{R}^{2}$ using their Taylor expansions. The
degree of the Taylor polynomials required for these expectation values
depends on both the corank $r\in \{1,2\}$ and the Taylor expansion of $%
F_{0}(x;u)$ itself. We select a sufficient set of parameters to cover all
possible catastrophe scenarios.

Because of the nature of the interactions we consider (see (\ref%
{P0-simplebis})), a crucial observation to the application of catastrophe
theory is that the function $F_{0}$ has a parity symmetry: For any $%
(x_{1},x_{2})\in \mathbb{R}^{2}$, 
\begin{equation*}
F_{0}\left( x_{1},x_{2};0\right) =F_{0}\left( -x_{1},x_{2};0\right) \qquad 
\text{and}\qquad F_{0}\left( x_{1},x_{2};0\right) =F_{0}\left(
x_{1},-x_{2};0\right) .
\end{equation*}%
In other words, $x\mapsto F_{0}(x;u)$ is invariant under the action of the
group $\mathbb{Z}_{2}^{2}\doteq \mathbb{Z}_{2}\times \mathbb{Z}_{2}$, where
the action on $\mathbb{R}^{2}$ is given by 
\begin{equation*}
\left( \gamma _{1},\gamma _{2}\right) \left( x_{1},x_{2}\right) =\left(
\gamma _{1}x_{1},\gamma _{2}x_{2}\right) ,\qquad \gamma _{1},\gamma _{2}\in 
\mathbb{Z}_{2}\doteq \left\{ -1,1\right\} ,\ x_{1},x_{2}\in \mathbb{R}.
\end{equation*}%
We call those functions $\mathbb{Z}_{2}^{2}$-invariant. In order to exhibit
all the catastrophes associated with the degeneracy of $H\left[ F_{0}\right]
\left( 0;u\right) $, $F_{0}(x;u)$ must act as a $\mathbb{Z}_{2}^{2}$\emph{%
-transversal} unfolding\footnote{%
In catastrophe theory, parametric families of function germs are known as
unfoldings.} in a neighborhood of the origin $0\in \mathbb{R}^{2}$ (see
Definition \ref{defstable copy(1)} for details).

Notably, the $\mathbb{Z}_{2}^2$-transversality property can be achieved
through various parameter combinations. Each choice corresponds to a set of
physical quantities that can be tuned experimentally to drive the system
toward the desired bifurcation points or phase transitions. For instance,
the complete set of catastrophes can be realized by controlling the chemical
potential $u_{1}=\mu $, and thereby the particle density (\ref{u1}),
alongside the coupling parameters $u_{4}=\gamma _{1}$ and $u_{5}=\gamma _{2}$%
, which govern the superconducting and supermagnetic fields in Equations (%
\ref{u4})--(\ref{u5}).

The universality of the catastrophes identified for a given function relies
on the existence of coordinate transformations that reduce the system to a
canonical polynomial form. Within bifurcation theory for functions
possessing symmetries, such functions are here termed $\mathbb{Z}_{2}^{2}$%
\emph{-equivalent} (see Definition \ref{defeq2}). Applying this notion to
even multivariable functions leads to the following definition:

\begin{definition}[$\mathbb{Z}_{2}^{2}$-equivalence of even families]
\label{equivalent}\mbox{ }\newline
Let $F,G:\mathbb{R}^{2}\times \mathbb{R}^{q}\rightarrow \mathbb{R}$ be two $%
\mathbb{Z}_{2}^{2}$-invariant functions for $q\in \mathbb{N}$. $F$ at $%
(0,u_{1})\in \mathbb{R}^{2}\times \mathbb{R}^{q}$ is $\mathbb{Z}_{2}^{2}$%
-equivalent to $G$ at $(0,u_{2})\in \mathbb{R}^{2}\times \mathbb{R}^{q}$ if
there exist open neighborhoods $\mathcal{O}\subseteq \mathbb{R}^{2}$ and $%
\mathcal{V}\subseteq \mathbb{R}^{q}$ of the origin $0$ together
with:\smallskip \newline
\emph{(a)} a smooth function $\phi :\mathcal{O}\times \mathcal{V}\rightarrow 
\mathbb{R}^{2}$ such that $\phi (0;0)=0$, and for each parameter vector $%
v\in \mathcal{V}$, $\phi (\cdot ;v)$ is a diffeomorphism on $\mathcal{O}$
that is $\mathbb{Z}_{2}^{2}$-equivariant\footnote{%
I.e., for any $\eta _{1},\eta _{2}\in \{-1,1\}$, $\phi (\eta _{1}x_{1},\eta
_{2}x_{2};v)=(\eta _{1}\phi _{1}(x_{1},x_{2};v),\eta _{2}\phi
_{2}(x_{1},x_{2};v))$ for $x=(x_{1},x_{2})\in \mathcal{O}$, where $\phi
(x;v)=(\phi _{1}(x;v),\phi _{2}(x;v))$.}, \smallskip \newline
\emph{(b) }a smooth parameter diffeomorphism $\psi :\mathcal{V}\rightarrow 
\mathbb{R}^{q}$ satisfying $\psi (0)=0$, and\smallskip \newline
\emph{(c) }a smooth parameter-dependent shift $h:\mathcal{V}\rightarrow 
\mathbb{R}$,\smallskip \newline
such that, for all $x\in \mathcal{O}$ and $v\in \mathcal{V}$,%
\begin{equation*}
F\left( \phi \left( x;v\right) ;u_{1}+\psi \left( v\right) \right) +h\left(
v\right) =G\left( x;u_{2}+v\right) .
\end{equation*}%
We omit $u_{2}$ when it is equal to zero and simply say that $F$ at $%
(0,u_{1})$ is $\mathbb{Z}_{2}^{2}$-equivalent to $G$.
\end{definition}

\noindent Here, $\phi $ and $\psi $ act as coordinate transformations
mapping $F$ to $G$ (and vice versa, given that $\phi (\cdot ;v)$ and $\psi $
are diffeomorphisms).

Applying this to $F_{0}$ yields $5$ parameters ($u\in \mathbb{R}^{5}$) and
the study of its critical points can be reduced to the analysis of
elementary functions, which are here the even polynomials. This connects
directly to the celebrated classification theorem, whose version for $%
\mathbb{Z}_{2}^{2}$-invariant unfoldings is given by Theorem \ref%
{theofin1bis} (see also \cite[Theorem 4.6]{kaue1}). To illustrate this
clearly, we describe below the two cases of corank ($r=1,2$), providing a
fully explicit example for each. We begin with the simplest case, corank $%
r=1 $.

\begin{proposition}[Phase transitions with corank $r=1$]
\label{theofin1 copy(6)}\mbox{ }\newline
Assume that $F_{0}$ is $\mathbb{Z}_{2}^{2}$-transversal in a neighborhood of 
$(0,u)\in \mathbb{R}^{2}\times \mathbb{R}^{5}$ (Definition \ref{defstable
copy(1)}). If the Hessian of $F_{0}$ has corank $r=1$ at the origin (see (%
\ref{corank00})), then $F_{0}$ at $(0;u)$ is $\mathbb{Z}_{2}^{2}$-equivalent
to a polynomial normal form%
\begin{equation*}
\pm x_{2}^{2}\pm x_{1}^{2k}+v_{1}x_{1}^{2}+\cdots
+v_{k-1}x_{1}^{2k-2},\qquad k\in \mathbb{N},\quad k\leq 5.
\end{equation*}%
Furthermore, the diffeomorphism $\phi $ establishing this $\mathbb{Z}%
_{2}^{2} $-equivalence (in the sense of Definition \ref{equivalent}) is of
the form $\phi ((x_{1},x_{2});v)=(\phi _{1}(x_{1};v),\phi
_{2}(x_{1},x_{2};v))$.
\end{proposition}

\begin{proof}
To obtain the equivalent polynomial, it suffices to apply Theorem \ref%
{theofin1bis} to the unfolding $F_{0}$. The corresponding diffeomorphism can
then be constructed directly from the special form of the Hessian of $F_{0}$%
, as given by the following equality: 
\begin{equation}
H\left[ F_{0}\right] \left( 0;u\right) =\left( 
\begin{array}{cc}
\partial _{x_{1}}^{2}F_{0}\left( 0;u\right) & 0 \\ 
0 & \partial _{x_{2}}^{2}F_{0}\left( 0;u\right)%
\end{array}%
\right) ,\qquad u\in \mathbb{R}^{5}.  \label{Hessian-example-simplebis}
\end{equation}%
See Equation (\ref{Hessian-example-simple}) for further details.
\end{proof}

The general phase transition described in Proposition \ref{theofin1 copy(6)}
corresponds to a shift from $0\in \mathbb{R}^{2}$ to either $(y,0)$ or $%
(0,y) $ for some $y\neq 0$, which act as (at least local) maximizers of $%
F_{0}(\cdot ,u)$ under infinitesimal parameter perturbations (see (\ref%
{P0-simple2})). When the transition is toward $(y,0)$, the natural number $%
k\in \mathbb{N}$ in Proposition \ref{theofin1 copy(6)} is determined by the
Taylor expansion of $F_{0}((x_{1},x_{2});u)$ with respect to $x_{1}$.
Specifically, $2k$ equals the degree of the first non-vanishing term in the
Taylor series of $x_{1}\mapsto F_{0}((x_{1},0);u)$ at $x_{1}=0$, as seen by
setting $v_{1}=\cdots =v_{k-1}=0$ in the equivalent polynomial. An analogous
argument applies when $(y,0)$ is replaced by $(0,y)$.

For instance, fix the inverse temperature $\beta =1$, the chemical potential 
$u_{1}=\mu =0$, the magnetic field $u_{2}=h=0$, and the mean-field coupling
constant $u_{5}=\gamma _{2}=0.1$. For these parameter values, there exists a
unique pair consisting of a Hubbard interaction strength $u_{3}=\lambda
\simeq 0.749$ and a BCS mean-field constant $u_{4}=\gamma _{1}\simeq 6.221$
in $\mathbb{R}^{+}\times \mathbb{R}^{+}$ solving the equations%
\begin{equation}
\partial _{x_{1}}^{2}F_{0}\left( 0;u\right) =0\qquad \text{and}\qquad
\partial _{x_{1}}^{4}F_{0}\left( 0;u\right) =0.  \label{dsfsdfsdfsd}
\end{equation}%
In this scenario, the Hessian has corank $r=1$. Moreover, for $\beta \leq 1$%
, the origin $(0,0)$ is the unique solution to the variational problem%
\begin{equation*}
\sup F_{0}\left( \mathbb{R}^{2};u\right) =\max F_{0}\left( \mathbb{R}%
^{2};u\right)
\end{equation*}%
(see (\ref{P0-simple2})), whereas for $\beta >1$ in a neighborhood of $1$,
there is a non-zero maximizer $(y,0)\neq (0,0)$. Applying Proposition \ref%
{theofin1 copy(6)}, we obtain the following corollary:

\begin{corollary}[Explicit example with corank $r=1$]
\label{theofin1 copy(7)}\mbox{ }\newline
Let $\beta =1$, $u_{1}=\mu =u_{2}=h=0$, $u_{5}=\gamma _{2}=0.1$, and let $%
(u_{3},u_{4})=(\lambda ,\gamma _{1})$ be the unique solution to (\ref%
{dsfsdfsdfsd}). Then, $F_{0}$ is $\mathbb{Z}_{2}^2$-equivalent at $(0,u)\in 
\mathbb{R}^{2}\times \mathbb{R}^{5}$ to the polynomial normal form $%
-(x_{2}^{2}+x_{1}^{6}+v_{1}x_{1}^{2}+v_{2}x_{1}^{4})$. In particular, all
possible catastrophes can be realized by controlling just two parameters --
for instance, either $(u_{1},u_{4})=(\mu ,\gamma _{1})$ or $%
(u_{3},u_{4})=(\lambda ,\gamma _{1})$.
\end{corollary}

\begin{proof}
This result follows by combining Proposition \ref{theofin1 copy(6)} with
Example \ref{example r=1}. Note that the analysis can be reduced to just two
parameters, while keeping all others fixed. Indeed, because the constant
function $1$, $\partial _{u_{4}}F_{0}(x;u)$ and either of the derivatives $%
\partial _{u_{1}}F_{0}(x;u)$ or $\partial _{u_{3}}F_{0}(x;u)$ form a
suitable basis in a neighborhood of the critical point $0\in \mathbb{R}^{2}$
-- ensuring that $F_{0}$ is $\mathbb{Z}_{2}^2$-transversal in the sense of
Definition \ref{defstable copy(1)} -- one can select either $(u_{1},u_{4})$
or $(u_{3},u_{4})$ as the unfolding parameters.
\end{proof}

Since the function $\psi $ in\ Definition \ref{equivalent} is a
diffeomorphism, i.e., an isomorphism\footnote{%
A smooth, bijective mapping between two differentiable manifolds whose
inverse is also smooth.} of differentiable manifolds, all parameters $v_{1}$
and $v_{2}$ in a sufficiently small neighborhood of $0\in \mathbb{R}^{2}$
can be reached by moving the parameters around the critical value $u\in 
\mathbb{R}^{5}$ given by the corollary. Meanwhile, the maximizers of the
polynomial $-(x_{2}^{2}+x_{1}^{6}+v_{1}x_{1}^{2}+v_{2}x_{1}^{4})$ can be
explicitly computed. One can therefore use Corollary \ref{theofin1 copy(7)}
to extract all different phase transitions:

\begin{corollary}[First order phase transitions]
\label{theofin1 copy(8)}\mbox{ }\newline
Under the assumption of Corollary \ref{theofin1 copy(7)}, there is a
neighborhood $U\subseteq \mathbb{R}^{2}$ of $(\lambda ,\gamma _{1})$
satisfying the following properties:\smallskip \newline
\emph{(a)} There exists an open subset of $U$ where $0\in \mathbb{R}^{2}$ is
the unique maximizers of $F_{0}$;\smallskip \newline
\emph{(b)} There exists an open subset of $U$ where $F_{0}$ has only two
symmetric maximizers $\left( \pm y,0\right) $ for some $y\in \mathbb{R}%
\backslash \{0\}$;\smallskip \newline
\emph{(c)} There exists a curve in $U$ where $F_{0}$ has three distinct
maximizers: $0\in \mathbb{R}^{2}$ and $\left( \pm y,0\right) $ for some $%
y\in \mathbb{R}\backslash \{0\}$.
\end{corollary}

\begin{proof}
On the one hand, recall from\ Example \ref{example r=1} that the function $%
\left( x;u_{3},u_{4}\right) \mapsto F_{0}\left( x;u\right) $ is $\mathbb{Z}%
_{2}$-transversal in a neighborhood of $\left( 0,0\right) \times
(u_{3},u_{4})\in \mathbb{R}^{2}\times \mathbb{R}^{2}$. So, the parameters $%
v_{1}$ and $v_{2}$ in Corollary \ref{theofin1 copy(7)} can be taken as
functions of $(u_{3},u_{4})\in \mathbb{R}^{2}$ only. On the other hand,
again by Corollary \ref{theofin1 copy(7)}, it suffices to compute all
maximizers over $x_{1}\in \mathbb{R}$ of the function 
\begin{equation*}
G\left( x_{1};\left( v_{1},v_{2}\right) \right) \doteq
-(x_{1}^{6}+v_{1}x_{1}^{2}+v_{2}x_{1}^{4}),\qquad x_{1}\in \mathbb{R},\
\left( v_{1},v_{2}\right) \in \mathbb{R}^{2}.
\end{equation*}%
%TCIMACRO{%
%\TeXButton{Figure 1}{\begin{figure}[h]
%\centering
%\includegraphics[scale=0.7]{min1.pdf}
%\caption{Distribution of the maxima of $-(x^6+v_1x^2+v_2x^4)$. In the red region, the only maximum is $x=0$. In the white region, $x=0$ is not a maximum, and in the red line $\left(v_2=-2\sqrt{v_1}\right)$ the maxima are $x=0, \pm v_1^{1/4}$.}
%\label{fig1}
%\end{figure}}}%
%BeginExpansion
\begin{figure}[h]
\centering
\includegraphics[scale=0.7]{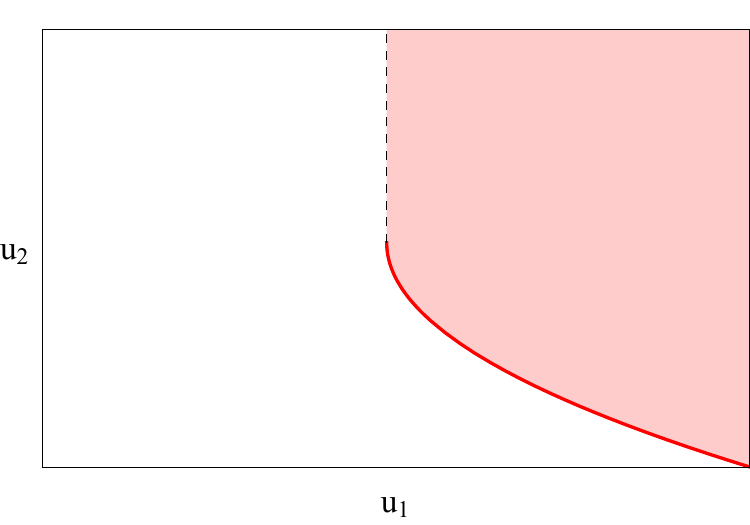}
\caption{Distribution of the maxima of $-(x^6+v_1x^2+v_2x^4)$. In the red region, the only maximum is $x=0$. In the white region, $x=0$ is not a maximum, and in the red line $\left(v_2=-2\sqrt{v_1}\right)$ the maxima are $x=0, \pm v_1^{1/4}$.}
\label{fig1}
\end{figure}%
%EndExpansion
Next, we verify that these values correspond, via coordinate transformation,
not only to local maximizers of $F_{0}$, but also to global maximizers. To
this end, explicit computations show that the origin $0\in \mathbb{R}^{2}$
is the unique critical point of $F_{0}$ for the fixed parameter values
specified in Corollary \ref{theofin1 copy(7)}. See Figure \ref{fig1}.
Consequently, there exists a sufficiently small neighborhood $U\subseteq 
\mathbb{R}^{2}$ of $(u_{3},u_{4})=(\lambda ,\gamma _{1})$ that satisfies the
properties stated in the corollary.
\end{proof}

The emergence of a non-zero maximizers $\left( \pm y,0\right) $ of $F_{0}$
signals the transition to a \emph{superconducting} phase. Case (a) of
Corollary \ref{theofin1 copy(8)} refers to a set of parameters for which no
superconducting phase exists unlike case (b). Case (c) is more singular as
it marks the coexistence of ferromagnetic and superconducting phases and the
existence of a first-order phase transition for the underlying fermionic
system. To gain a deeper understanding of this phenomenon, one can fix the
electron density of the system. See \cite{BruPedra1} for more details.

The existence of non-zero maximizers $\left( 0,\pm y\right) $ of $F_{0}$
characterizes the onset of a \emph{supermagnetic} phase. Reaching
conclusions similar to those for the superconducting phase transition merely
requires a suitable adjustment of parameters. In particular, one can find a
regime where ferromagnetic and supermagnetic phases coexist; however, in
this setting, the strength of the Hubbard interaction $u_{3}=\lambda $ must
be strictly negative, a condition that is typically unphysical.
Consequently, the transition to a supermagnetic phase is generally a
second-order phase transition.

We now describe the scenarios in which the Hessian of $F_{0}$ has corank $%
r=2 $:

\begin{proposition}[Phase transitions with corank $r=2$]
\label{theofin1 copy(5)}\mbox{ }\newline
Assume that $F_{0}$ is $\mathbb{Z}_{2}^{2}$-transversal in a neighborhood of 
$(0,u)\in \mathbb{R}^{2}\times \mathbb{R}^{5}$ (Definition \ref{defstable
copy(1)}). If the Hessian of $F_{0}$ has corank $r=2$ at the origin (see (%
\ref{corank00})), then $F_{0}$ is $\mathbb{Z}_{2}^{2}$-equivalent at $(0,u)$
to a polynomial normal form $G$ of the type: 
\begin{equation*}
\pm \left( x_{1}^{4}+\alpha x_{1}^{2}x_{2}^{2}+x_{2}^{4}\right)
+v_{1}x_{1}^{2}+v_{2}x_{2}^{2}+v_{3}x_{1}^{2}x_{2}^{2},
\end{equation*}%
with $\alpha \in \mathbb{R}\backslash \left\{ -2,2\right\} $.
\end{proposition}

\begin{proof}
See Theorem \ref{theofin1bis} applied to the unfolding $F_{0}$.
\end{proof}

The general phase transition described in Proposition \ref{theofin1 copy(5)}
corresponds to a shift from the origin $0$ to non-zero order-parameters $%
(y_{1},0)$ and $(0,y_{2})$ for $y_{1},y_{2}\neq 0$, as (at least local)
maximizers of $F_{0}$ (see (\ref{P0-simple2})) under an infinitesimal
parameter perturbation.

For instance, fix the inverse temperature $\beta =1$, the chemical potential 
$u_{1}=\mu =0$, the magnetic field $u_{2}=h=0$, the Hubbard interaction
strength $u_{3}=\lambda =0.5$, and the mean-field coupling constants $%
u_{4}=\gamma _{1}\simeq 5.32791$ and $u_{5}=\gamma _{2}\simeq 3.3678$, so
that the Hessian of $F_{0}$ at the origin has corank $r=2$. See Example \ref%
{example r=2}. In this scenario, for $\beta <1$, the origin $(0,0)$ is the
unique solution to the variational problem%
\begin{equation*}
\sup F_{0}\left( \mathbb{R}^{2};u\right) =\max F_{0}\left( \mathbb{R}%
^{2};u\right)
\end{equation*}%
(see (\ref{P0-simple2})), whereas for $\beta >1$ in a neighborhood of $1$,
there are two non-zero maxima $(y,0)$ and $(0,y)$ for some $y\neq 0$.
Applying Proposition \ref{theofin1 copy(5)}, we obtain the following
corollary:

\begin{corollary}[Explicit example with corank $r=2$]
\label{theofin1 copy(4)}\mbox{ }\newline
Let $\beta =1$, $u_{1}=\mu =u_{2}=h=0$, $u_{3}=\lambda =0.5$, and choose $%
u_{4}=\gamma _{1}\simeq 5.328$ and $u_{5}=\gamma _{2}\simeq 3.368$ such that
the Hessian of $F_{0}$ at the origin has corank $r=2$. Then, $F_{0}$ is $%
\mathbb{Z}_{2}^{2}$-equivalent at $(0,u)\in \mathbb{R}^{2}\times \mathbb{R}%
^{5}$ to the polynomial normal form 
\begin{equation*}
-\left( x_{1}^{4}+\left( v_{3}+\alpha \right)
x_{1}^{2}x_{2}^{2}+x_{2}^{4}+v_{1}x_{1}^{2}+v_{2}x_{2}^{2}\right) ,\qquad 
\text{with}\qquad \alpha \simeq 8.491.
\end{equation*}%
In particular, all possible catastrophes can be realized by controlling any
three distinct parameters from the set $\{u_{1},u_{3},u_{4},u_{5}\}$.
\end{corollary}

\begin{proof}
Combining Proposition \ref{theofin1 copy(5)} and Example \ref{example r=2}
yields this result.
\end{proof}

Again, since the function $\psi $ in Definition \ref{equivalent} is a
diffeomorphism, all parameters $v_{1}$, $v_{2}$ and $v_{3}$ within a
sufficiently small neighborhood of the origin $0\in \mathbb{R}^{3}$ can be
reached by varying the parameters near the critical value $u\in \mathbb{R}%
^{5}$ given by the corollary. In view of Corollary \ref{theofin1 copy(4)},
we conclude that it is now analytically feasible to determine the (possibly
metastable) phase diagram of the system up to diffeomorphism. This analysis
is carried out in Section \ref{Section calcul}, which demonstrates how
superconducting and supermagnetic phase transitions arise when tuning the
parameters of the model.

\subsection{Phase Diagram Stability under Kinetic Perturbations\label%
{Section model elem4}}

The model defined by Equation (\ref{ssssdsdsdbis}) is somewhat academic in
that it omits a kinetic term -- a simplification that can initially be
viewed as an important physical limitation. Nevertheless, incorporating such
a term into our framework does not alter our main conclusions. This
robustness is demonstrated here by synthesizing the approach in \cite%
{BruPedra2} with catastrophe theory \cite{kaue1} and cluster expansions \cite%
{Ueltschi, xuan2023high}.

Take indeed a complex-valued function $j:\mathfrak{L}\rightarrow \mathbb{C}$
satisfying 
\begin{equation}
j(-z)=\overline{j(z)}\in \mathbb{C}\text{ },\quad z\in \mathfrak{L},\qquad 
\text{as well as}\qquad \left\Vert j\right\Vert _{1}\doteq \sum\limits_{z\in 
\mathfrak{L}}\left\vert j\left( z\right) \right\vert <\infty .
\label{hopping j}
\end{equation}%
The function $j$ represents the hopping term\footnote{%
For instance, take $j\left( x-y\right) =-\langle \mathfrak{e}_{x,\mathrm{s}%
},\Delta _{\mathrm{d}}\mathfrak{e}_{y,\mathrm{s}}\rangle _{\ell ^{2}\left( 
\mathfrak{L}\right) }\ $for $x,y\in \mathfrak{L}$ and $\mathrm{s}\in \mathrm{%
S}$, where $\Delta _{\mathrm{d}}\in \mathcal{B}(\ell ^{2}(\mathfrak{L}))$ is
the standard $d$--dimensional discrete Laplacian, and $\{\mathfrak{e}_{x,%
\mathrm{s}}\}_{x\in \mathfrak{L},\mathrm{s}\in \mathrm{S}}$ denotes the
canonical orthonormal basis of $\ell ^{2}(\mathfrak{L}\times \mathrm{S})$.}
of the (possibly magnetic) kinetic energy observable%
\begin{equation}
T_{\Lambda }\doteq \sum\limits_{x,y\in \Lambda ,\mathrm{s}\in \{\uparrow
,\downarrow \}}j\left( x-y\right) a_{x,\mathrm{s}}^{\ast }a_{y,\mathrm{s}%
},\qquad \Lambda \in \mathcal{P}_{\mathrm{f}}.  \label{Kinetic}
\end{equation}%
It leads to the perturbed lattice-fermion system 
\begin{equation}
H_{\Lambda ,\varepsilon }^{MF}\doteq H_{\Lambda }^{MF}+\varepsilon
T_{\Lambda }  \label{perturbed model}
\end{equation}%
for each finite subset $\Lambda \in \mathcal{P}_{\mathrm{f}}$ of the $d$%
-dimensional lattice $\mathfrak{L}\doteq \mathbb{Z}^{d}$ and any hopping
strength $\varepsilon \in \mathbb{R}$. Recall that $H_{\Lambda }^{MF}$ is
defined by (\ref{ssssdsdsdbis}) for real parameters $\mu ,h\in \mathbb{R}$
and non-negative couplings $\lambda ,\gamma _{1},\gamma _{2}\in \mathbb{R}%
_{0}^{+}$. In this situation, the model retains its purely attractive
mean-field character, and the theoretical framework of \cite{BruPedra2}
continues to hold.

Indeed, according to \cite[Theorem 2.12]{BruPedra2} (see (\ref{BCS main
theorem 1eq})), the thermodynamic limit 
\begin{equation}
\mathrm{P}_{\varepsilon }^{MF}\doteq \underset{L\rightarrow \infty }{\lim }%
\frac{1}{\beta |\Lambda _{L}|}\ln \mathrm{Trace}\left( \mathrm{e}^{-\beta
(H_{\Lambda _{L}}^{MF}+\varepsilon T_{\Lambda _{L}})}\right) ,\qquad
\varepsilon ,\mu ,h\in \mathbb{R},\ \lambda ,\gamma _{1},\gamma _{2}\in 
\mathbb{R}_{0}^{+},\ \beta \in \mathbb{R}^{+},  \label{Pressure eps}
\end{equation}%
is well-defined and expressed via a variational problem over
translation-invariant states. Furthermore, by \cite[Theorem 2.36]{BruPedra2}
and the inherent symmetries of the model (see, e.g., the discussion
following Assumption \ref{Assumption1}), this infinite-volume pressure
reduces to an explicit variational problem over real numbers:%
\begin{equation}
\mathrm{P}_{\varepsilon }^{MF}=\sup_{c=(c_{1},c_{2})\in \mathbb{C}%
^{2}}\left\{ \mathrm{P}_{\varepsilon }^{SR}\left( c\right) -\gamma
_{1}\left\vert c_{1}\right\vert ^{2}-\gamma _{2}\left\vert c_{2}\right\vert
^{2}\right\} =\sup_{x\in \mathbb{R}^{2}}F_{\varepsilon }\left( x;\left( \mu
,h,\lambda ,\gamma _{1},\gamma _{2},\varepsilon \right) \right) ,
\label{Pression varit eps}
\end{equation}%
where $\mathrm{P}_{\varepsilon }^{SR}$ is a real-valued complex function
defined from (\ref{P0-simplebis0}) and (\ref{Kinetic}) by 
\begin{equation}
\mathrm{P}_{\varepsilon }^{SR}\left( c\right) \doteq \underset{L\rightarrow
\infty }{\lim }\frac{1}{\beta |\Lambda _{L}|}\ln \mathrm{Trace}\left( 
\mathrm{e}^{-\beta (H_{\Lambda _{L}}^{SR}(c)+\varepsilon T_{\Lambda
_{L}})}\right) ,\qquad c\in \mathbb{C}^{2},  \label{eq pressure pertubed2bis}
\end{equation}%
while, for any $x=(x_{1},x_{2})\in \mathbb{R}^{2}$ and $%
u=(u_{1},u_{2},u_{3},u_{4},u_{5})\in \mathbb{R}^{5}$,%
\begin{equation}
F_{\varepsilon }\left( x;u\right) \doteq
-u_{4}x_{1}^{2}-u_{5}x_{2}^{2}+\left. \mathrm{P}_{\varepsilon }^{SR}\left(
x\right) \right\vert _{\mu =u_{1},h=u_{2},\lambda =u_{3},\gamma
_{1}=u_{4},\gamma _{2}=u_{5}}.  \label{F eps}
\end{equation}%
Note that $F_{\varepsilon =0}=F_{0}$ is the function explicitly defined by (%
\ref{P0-simple3})--(\ref{P0-simple4}).

When $\varepsilon \neq 0$, the fermionic system ceases to be permutation
invariant -- retaining only translation invariance -- so that the
computations cannot be restricted to the on-site CAR $C^{\ast }$-algebra. As
a result, explicit and computable expressions for the approximating
pressures (\ref{eq pressure pertubed2bis}) are no longer accessible, unlike
the unperturbed case $\varepsilon =0$ in (\ref{P0-simplebis0}) and (\ref%
{P0-simple3})--(\ref{P0-simple4}). Nevertheless, the approximating pressure
admits an absolutely convergent series representation whenever $|\lambda |$
is sufficiently small as compared to other parameters of the approximating
Hamiltonian, for instance $\gamma _{1}|c_{1}|$ or $\gamma _{2}|c_{2}|$.
Following \cite{Meisner}, this series can be established by combining
Grassmann integration and Brydges-Kennedy tree expansions alongside
determinant bounds \cite{BRetal1,LD1}.

Here, we take a different approach. We use so-called cluster expansions.
This method uses the smallness of $\varepsilon \left\Vert j\right\Vert _{1}$
rather than that of $|\lambda |$. We base this approach on a framework
developed by Ueltschi \cite[Theorem 2.1]{Ueltschi} and recalled in Theorem %
\ref{Analyticity thm}. In fact, \cite{Ueltschi} provides results on cluster
expansions directly for lattice fermions. Alternatively, the results from 
\cite{xuan2023high}, which present a much more recent and refined approach
to cluster expansions, albeit for quantum lattice spins only, can be easily
adapted for lattice fermions. Indeed, if for some sufficiently large
constant $C>0$,%
\begin{equation}
\beta \left\vert \varepsilon \right\vert \sum\limits_{z\in \mathfrak{L}%
}\left\vert j\left( z\right) \right\vert \mathrm{e}^{C\left\vert
z\right\vert }<\infty ,  \label{cluster equation}
\end{equation}%
we can apply Theorem \ref{Analyticity thm} to prove that the pressure $%
\mathrm{P}_{\varepsilon }$ is analytic in a suitable parameter domain.
Consequently, choosing $\varepsilon $ sufficiently small allows us to
control the derivatives of $\mathrm{P}_{\varepsilon }$ up to any desired
order $k$. Combined with the transversality -- and hence stability --
condition (see Theorem \ref{trasnvertheo}), this enables us to recover the
bifurcation points of the unperturbed pressure. Specifically, we obtain the
following results:

\begin{theorem}[Stability of the phase diagram under perturbations -- I]
\label{theofin1-pertubed copy(2)}\mbox{ }\newline
Assume that $F_{0}$ is $\mathbb{Z}_{2}^{2}$-transversal in a neighborhood of 
$(0,u)\in \mathbb{R}^{2}\times \mathbb{R}^{5}$ (Definition \ref{defstable
copy(1)}). Assume that (\ref{cluster equation}) holds for a sufficiently
large constant\footnote{%
An explicit constant $C$ is provided in \cite[Theorem 2.1]{Ueltschi}.} $C>0$%
. Then, there exists $\varepsilon _{\beta }\in \mathbb{R}^{+}$ such that,
for all $\varepsilon \in \lbrack -\varepsilon _{\beta },\varepsilon _{\beta
}]$, there is point $(0,\tilde{u})$ such that $F_{\varepsilon }$ at $(0,%
\tilde{u})$ is $\mathbb{Z}_{2}^{2}$ equivalent to $F_{0}$ at $(0,u)$.
\end{theorem}

\begin{proof}
If $\varepsilon \in \mathbb{R}$ is such that 
\begin{equation}
4\beta \left\vert \varepsilon \right\vert \sum\limits_{z\in \mathfrak{L}%
\backslash \{0\}}\left\vert j\left( z\right) \right\vert \mathrm{e}%
^{C\left\vert z\right\vert }<1,  \label{conditions cluster}
\end{equation}%
then we deduce from cluster expansions (Theorem \ref{Analyticity thm}) that
the function 
\begin{equation*}
\left( x,\mu ,h,\lambda ,\gamma _{1},\gamma _{2},\varepsilon \right) \mapsto 
\mathrm{P}_{\varepsilon }^{SR}\left( x\right)
\end{equation*}%
is real analytic and its derivatives with respect to any parameter $x,\mu
,h,\lambda ,\gamma _{1},\gamma _{2}$ vanish as $\varepsilon \rightarrow 0$.
Therefore, by (\ref{F eps}), the mapping 
\begin{equation*}
(x;(u,\varepsilon ))\mapsto F\left( x;u\right) \doteq F_{\varepsilon }\left(
x;u\right)
\end{equation*}%
defines a parametric families of function germs, i.e., an unfolding.
Moreover, if $F_{0}\left( x;u\right) $ is $\mathbb{Z}_{2}^{2}$-transversal
in a neighborhood of $(0;u)\in \mathbb{R}^{2}\times \mathbb{R}^{5}$, then it
is also $\mathbb{Z}_{2}^{2}$-stable, thanks to Theorem \ref{trasnvertheo}.
Bearing in mind Definition \ref{defeq2} combined with the above property on
vanishing derivatives, we thus deduce the existence of some $\varepsilon
_{\beta }\in \mathbb{R}^{+}$ such that, for any $\varepsilon \in \lbrack
-\varepsilon _{\beta },\varepsilon _{\beta }]$, there is a point $\tilde{u}%
\in \mathbb{R}^{5}$ such that $F_{\varepsilon }$ at $(0,\tilde{u})$ is $%
\mathbb{Z}_{2}^{2}$-equivalent to $F_{0}$ at $(0,u)\in \mathbb{R}^{2}\times 
\mathbb{R}^{5}$, in the sense of Definition \ref{equivalent}.
\end{proof}

\begin{corollary}[Stability of the phase diagram under perturbations -- II]
\label{theofin1-pertubed}\mbox{ }\newline
Under the conditions of Theorem \ref{theofin1-pertubed copy(2)}, $%
F_{\varepsilon }$ at $(0,\tilde{u})$\ is $\mathbb{Z}_{2}^{2}$-equivalent to
a polynomial normal form%
\begin{equation*}
\pm x_{2}^{2}\pm x_{1}^{2k}+v_{1}x_{1}^{2}+\cdots
+v_{k-1}x_{1}^{2k-2},\qquad k\in \mathbb{N},
\end{equation*}%
when the corank $r=1$ at $0$ (see (\ref{corank00})), while for $r=2$ it is $%
\mathbb{Z}_{2}^{2}$-equivalent to a polynomial normal form 
\begin{equation*}
\pm \left( x_{1}^{4}+\alpha x_{1}^{2}x_{2}^{2}+x_{2}^{4}\right)
+v_{1}x_{1}^{2}+v_{2}x_{2}^{2}+v_{3}x_{1}^{2}x_{2}^{2},
\end{equation*}%
with $\alpha \in \mathbb{R}\backslash \left\{ -2,2\right\} $.
\end{corollary}

\begin{proof}
The proof is a combination of Theorem \ref{theofin1-pertubed copy(2)} with
Propositions \ref{theofin1 copy(6)} and \ref{theofin1 copy(5)}.
\end{proof}

Combining Corollary \ref{theofin1-pertubed} with Equation (\ref{Pression
varit eps}) shows that the phase diagram remains preserved near the
degenerate critical point $(0,0)$ for any fixed $\beta \in \mathbb{R}^{+}$.
Consequently, results analogous to Corollaries \ref{theofin1 copy(7)}, \ref%
{theofin1 copy(8)}, and \ref{theofin1 copy(4)} naturally follow. Rigorously
speaking, catastrophe theory provides purely local results, meaning more
strictly that this phase diagram governs metastable phases. Establishing
true (global) phase stability requires a non-local argument, such as proving
the uniqueness of the critical point, as shown in Corollary \ref{theofin1
copy(8)}. Nevertheless, full phase stability is expected for sufficiently
small $|\varepsilon |$, and analogous results concerning global maximizers
should still hold when a kinetic term is included.

\subsection{Phase Transitions and Divergent Fluctuations}

For microscopic fermion systems, i.e., for any finite subset $\Lambda \in 
\mathcal{P}_{\mathrm{f}}$, the observables are self-adjoint and even\
elements $U_{\Lambda }$ of the local CAR $C^{\ast }$-algebra associated with 
$\Lambda $, as defined below in Section \ref{CAR Algebras}. For a general
definition of such observables, see below Equation (\ref{equation fininte
vol dynam0}). For example, for any $\Lambda \in \mathcal{P}_{\mathrm{f}}$, 
\begin{equation}
U_{\Lambda }=\mathrm{U}_{\Lambda ,1}\doteq \gamma _{1}\sum_{x\in \Lambda
}\left( a_{x,\uparrow }^{\ast }a_{x,\downarrow }^{\ast }+a_{x,\downarrow
}a_{x,\uparrow }\right)  \label{gauge1}
\end{equation}%
or 
\begin{equation}
U_{\Lambda }=\mathrm{U}_{\Lambda ,2}\doteq \gamma _{2}\sum_{x\in \Lambda
}\left( a_{x,\uparrow }^{\ast }a_{x,\downarrow }+a_{x,\downarrow }^{\ast
}a_{x,\uparrow }\right) .  \label{gauge2}
\end{equation}%
Four other important examples are given by $U_{\Lambda }=H_{\Lambda }$\ (see
(\ref{ssssdsdsdbis})), $H_{\Lambda }^{SR}(c)$ for any complex number $c\in 
\mathbb{C}$ (see (\ref{P0-simplebis0})), $T_{\Lambda }$ (see (\ref{Kinetic}%
)) and $H_{\Lambda ,\varepsilon }^{MF}$ (see (\ref{perturbed model})).

At equilibrium, the expectation values of these observables for a finite
region $\Lambda \in \mathcal{P}_{\mathrm{f}}$ are given by the Gibbs state
associated with the Hamiltonian $H_{\Lambda ,\varepsilon }^{MF}=H_{\Lambda
}^{MF}+\varepsilon T_{\Lambda }$ (see Equations (\ref{ssssdsdsdbis}) and (%
\ref{Kinetic})--(\ref{perturbed model})):%
\begin{equation}
\left\langle U_{\Lambda }\right\rangle _{\varepsilon }\doteq \frac{\mathrm{%
Trace}\left( U_{\Lambda }\mathrm{e}^{-\beta H_{\Lambda ,\varepsilon
}^{MF}}\right) }{\mathrm{Trace}\left( \mathrm{e}^{-\beta H_{\Lambda
,\varepsilon }^{MF}}\right) }\in \mathbb{R}.  \label{expec}
\end{equation}%
Standard computations yield%
\begin{equation}
\left. \partial _{\alpha }\tilde{\mathrm{P}}_{\Lambda ,\varepsilon
}^{MF}\left( \alpha \right) \right\vert _{\alpha =0}=\left\vert \Lambda
\right\vert ^{-1}\left\langle U_{\Lambda }\right\rangle _{\varepsilon },
\label{expec1}
\end{equation}%
where $\tilde{\mathrm{P}}_{\Lambda ,\varepsilon }^{MF}(\alpha )$ is the
local pressure corresponding to the perturbed Hamiltonian $H_{\Lambda
,\varepsilon }^{MF}-\alpha U_{\Lambda }$ for $\alpha \in \mathbb{R}$ and $%
\Lambda \in \mathcal{P}_{\mathrm{f}}$, defined by%
\begin{equation}
\tilde{\mathrm{P}}_{\Lambda ,\varepsilon }^{MF}\left( \alpha \right) \doteq 
\frac{1}{\beta |\Lambda |}\ln \mathrm{Trace}\left( \mathrm{e}^{-\beta \left(
H_{\Lambda ,\varepsilon }^{MF}-\alpha U_{\Lambda }\right) }\right) .
\label{expec2}
\end{equation}%
Note that $\tilde{\mathrm{P}}_{\Lambda ,\varepsilon }^{MF}(0)=\mathrm{P}%
_{\Lambda ,\varepsilon }^{MF}$. For instance, when the observable $%
U_{\Lambda }$ represents the particle number, the parameter $\alpha $
corresponds precisely to the chemical potential $\mu $ (cf. Equation (\ref%
{ssssdsdsdbis})). More generally, each parameter $\mu ,h\in \mathbb{R}$ and $%
\lambda ,\gamma _{1},\gamma _{2}\in \mathbb{R}_{0}^{+}$ appearing in models (%
\ref{ssssdsdsdbis}) and (\ref{Kinetic})--(\ref{perturbed model}) can be
associated with the expectation value of a corresponding extensive
observable for any finite region $\Lambda \in \mathcal{P}_{\mathrm{f}}$:%
\begin{equation}
\partial _{\mu }\mathrm{P}_{\Lambda ,\varepsilon }^{MF}=\left\vert \Lambda
\right\vert ^{-1}\sum_{x\in \Lambda }\left\langle n_{x,\uparrow
}+n_{x,\downarrow }\right\rangle _{\varepsilon }  \label{choice 1}
\end{equation}%
is the fermion density, 
\begin{equation}
\partial _{h}\mathrm{P}_{\Lambda ,\varepsilon }^{MF}=\left\vert \Lambda
\right\vert ^{-1}\sum_{x\in \Lambda }\left\langle n_{x,\uparrow
}-n_{x,\downarrow }\right\rangle _{\varepsilon }  \label{choice 2}
\end{equation}%
is the magnetization density, 
\begin{equation}
\partial _{\lambda }\mathrm{P}_{\Lambda ,\varepsilon }^{MF}=-\left\vert
\Lambda \right\vert ^{-1}\sum_{x\in \Lambda }2\left\langle n_{x,\uparrow
}n_{x,\downarrow }\right\rangle _{\varepsilon }  \label{choice 3}
\end{equation}%
is minus the Coulomb correlation density,%
\begin{equation}
\partial _{\gamma _{1}}\mathrm{P}_{\Lambda ,\varepsilon }^{MF}=\left\vert
\Lambda \right\vert ^{-2}\sum_{x,y\in \Lambda }\left\langle a_{x,\uparrow
}^{\ast }a_{x,\downarrow }^{\ast }a_{y,\downarrow }a_{y,\uparrow
}\right\rangle _{\varepsilon }  \label{choice 4}
\end{equation}%
is the Cooper pair condensate density and, finally,%
\begin{equation}
\partial _{\gamma _{2}}\mathrm{P}_{\Lambda ,\varepsilon }^{MF}=\left\vert
\Lambda \right\vert ^{-2}\sum_{x,y\in \Lambda }\left\langle a_{x,\uparrow
}^{\ast }a_{x,\downarrow }a_{y,\downarrow }^{\ast }a_{y,\uparrow
}\right\rangle _{\varepsilon }  \label{choice 5}
\end{equation}%
is the density of the supermagnetic fluid orthogonal to the applied magnetic
field. Together, these quantities provide a comprehensive picture of the
system under consideration.

Macroscopic fermion systems are typically described by quantities
constructed from \emph{extensive} observables $U_{\Lambda }$. This means
that the norm of $U_{\Lambda }$ scales proportionally to $|\Lambda |$ as the
finite region $\Lambda $ expands toward the complete lattice in the
thermodynamic limit. See, e.g., Equations (\ref{ssssdsdsdbis}), (\ref%
{P0-simplebis0}), (\ref{Kinetic})--(\ref{perturbed model}), (\ref{gauge1})--(%
\ref{gauge2}), and (\ref{choice 1})--(\ref{choice 5}). Specifically,
adopting the sequence $(\Lambda _{L})_{L\in \mathbb{N}}$ of cubic boxes (see
(\ref{eq:def lambda n})), macroscopic properties are obtained through limits
of the form%
\begin{equation*}
\lim_{L\rightarrow \infty }\left\vert \Lambda _{L}\right\vert
^{-1}\left\langle U_{\Lambda _{L}}\right\rangle _{\varepsilon
}=\lim_{L\rightarrow \infty }\partial _{\alpha }\tilde{\mathrm{P}}_{\Lambda
_{L},\varepsilon }^{MF}\left( \alpha \right) |_{\alpha =0}.
\end{equation*}%
Such limits can always be studied whenever the local pressures converge
pointwise in the thermodynamic limit for all $\alpha $ within a neighborhood 
$\mathcal{V}$ of $0$; that is, when 
\begin{equation}
\lim_{L\rightarrow \infty }\tilde{\mathrm{P}}_{\Lambda _{L},\varepsilon
}^{MF}\left( \alpha \right) =\tilde{\mathrm{P}}_{\varepsilon }^{MF}\left(
\alpha \right) ,\qquad \alpha \in \mathcal{V}.  \label{limit}
\end{equation}%
In this setting, Griffiths' lemma \cite[Appendix C]{BruZagrebnov8} ensures
that%
\begin{equation}
\lim_{\alpha \rightarrow 0^{-}}\partial _{\alpha }\tilde{\mathrm{P}}%
_{\varepsilon }^{MF}\left( \alpha \right) \leq \liminf_{L\rightarrow \infty
}\left\vert \Lambda _{L}\right\vert ^{-1}\left\langle U_{\Lambda
_{L}}\right\rangle _{\varepsilon }\leq \limsup_{L\rightarrow \infty
}\left\vert \Lambda _{L}\right\vert ^{-1}\left\langle U_{\Lambda
_{L}}\right\rangle _{\varepsilon }\leq \lim_{\alpha \rightarrow
0^{+}}\partial _{\alpha }\tilde{\mathrm{P}}_{\varepsilon }^{MF}\left( \alpha
\right) .  \label{ssdsdsdsdsds}
\end{equation}

For a deeper understanding of the physical system, we must go beyond
expectation values and incorporate quantum fluctuations. Guided by the law
of large numbers, we focus on \emph{normal} fluctuations, which for a finite
region $\Lambda \in \mathcal{P}_{\mathrm{f}}$ correspond to quantities of
the form:%
\begin{equation}
\left\vert \Lambda \right\vert ^{-1}\left\langle (U_{\Lambda }-\left\langle
U_{\Lambda }\right\rangle _{\varepsilon })^{2}\right\rangle _{\varepsilon
}=\partial _{\alpha }^{2}\tilde{\mathrm{P}}_{\Lambda ,\varepsilon
}^{MF}\left( \alpha \right) |_{\alpha =0},  \label{expec3}
\end{equation}%
where the expectation value is defined by (\ref{expec}) for a self-adjoint,
even observable $U_{\Lambda }$. As with Equations (\ref{expec1})--(\ref%
{expec2}), this relationship with the second derivative of the perturbed
local pressure can be verified by direct computation. Normal macroscopic
fluctuations are characterized by a finite thermodynamic limit:%
\begin{equation}
\limsup_{L\rightarrow \infty }\left\vert \Lambda _{L}\right\vert
^{-1}\left\langle (U_{\Lambda _{L}}-\left\langle U_{\Lambda
_{L}}\right\rangle _{\varepsilon })^{2}\right\rangle _{\varepsilon
}=\limsup_{L\rightarrow \infty }\partial _{\alpha }^{2}\tilde{\mathrm{P}}%
_{\Lambda _{L},\varepsilon }^{MF}\left( \alpha \right) |_{\alpha =0}<\infty .
\label{expec4}
\end{equation}%
This fluctuation quantity can be analyzed for all extensive observables of
interest, including those in (\ref{ssssdsdsdbis}), (\ref{P0-simplebis0}), (%
\ref{Kinetic})--(\ref{perturbed model}), (\ref{gauge1})--(\ref{gauge2}), and
(\ref{choice 1})--(\ref{choice 5}) (see also (\ref{equation fininte vol
dynam0}) below).

More generally, the Hessians (or Hessian matrices) of local pressures
evaluated at the origin $0$ capture normal quantum (correlation)
fluctuations. To illustrate this, consider the local pressure%
\begin{equation}
\tilde{\mathrm{P}}_{\Lambda ,\varepsilon }^{MF}\left( \alpha \right) \doteq 
\frac{1}{\beta |\Lambda |}\ln \mathrm{Trace}\left( \mathrm{e}^{-\beta \left(
H_{\Lambda ,\varepsilon }^{MF}-\sum_{j=1}^{n}\alpha _{j}U_{\Lambda
,j}\right) }\right)  \label{local pressures}
\end{equation}%
associated with the perturbed Hamiltonian%
\begin{equation*}
H_{\Lambda ,\varepsilon }^{MF}+\sum_{j=1}^{n}\alpha _{j}U_{\Lambda
,j},\qquad \alpha =\left( \alpha _{1},\ldots ,\alpha _{n}\right) \in \mathbb{%
R}^{n},\ n\in \mathbb{N},
\end{equation*}%
for extensive, self-adjoint elements $U_{\Lambda ,1},\ldots ,U_{\Lambda ,n}$
of the local CAR $C^{\ast }$-algebra on a finite subset $\Lambda \in 
\mathcal{P}_{\mathrm{f}}$. In this setting, the corresponding Hessian
(matrix) 
\begin{equation}
H[\tilde{\mathrm{P}}_{\Lambda ,\varepsilon }^{MF}]\left( \alpha \right)
\doteq \left( 
\begin{array}{cccc}
\partial _{\alpha _{1}}^{2}\tilde{\mathrm{P}}_{\Lambda ,\varepsilon
}^{MF}\left( \alpha \right) & \partial _{\alpha _{1}}\partial _{\alpha _{2}}%
\tilde{\mathrm{P}}_{\Lambda ,\varepsilon }^{MF}\left( \alpha \right) & \cdots
& \partial _{\alpha _{1}}\partial _{\alpha _{n}}\tilde{\mathrm{P}}_{\Lambda
,\varepsilon }^{MF}\left( \alpha \right) \\ 
\partial _{\alpha _{2}}\partial _{\alpha _{1}}\tilde{\mathrm{P}}_{\Lambda
,\varepsilon }^{MF}\left( \alpha \right) & \partial _{\alpha _{2}}^{2}\tilde{%
\mathrm{P}}_{\Lambda ,\varepsilon }^{MF}\left( \alpha \right) & \cdots & 
\partial _{\alpha _{2}}\partial _{\alpha _{n}}\tilde{\mathrm{P}}_{\Lambda
,\varepsilon }^{MF}\left( \alpha \right) \\ 
\vdots & \vdots & \ddots & \vdots \\ 
\partial _{\alpha _{n}}\partial _{\alpha _{1}}\tilde{\mathrm{P}}_{\Lambda
,\varepsilon }^{MF}\left( \alpha \right) & \partial _{\alpha _{n}}\partial
_{\alpha _{2}}\tilde{\mathrm{P}}_{\Lambda ,\varepsilon }^{MF}\left( \alpha
\right) & \cdots & \partial _{\alpha _{n}}^{2}\tilde{\mathrm{P}}_{\Lambda
,\varepsilon }^{MF}\left( \alpha \right)%
\end{array}%
\right) \in \mathcal{B}\left( \mathbb{R}^{n}\right)  \label{Hessian000}
\end{equation}%
is well-defined and positive semi-definite for any $\alpha \in \mathbb{R}%
^{n} $, as local pressures are smooth, convex functions of their parameters.
For instance, one can explicitly compute these Hessians with respect to the
parameters $\mu ,h\in \mathbb{R}$ and $\lambda ,\gamma _{1},\gamma _{2}\in 
\mathbb{R}_{0}^{+}$ appearing in models (\ref{ssssdsdsdbis}) and (\ref%
{perturbed model}).

When the limit (\ref{limit}) exists for all $\alpha \in \mathbb{R}^{n}$, the
limiting function $\alpha \mapsto \tilde{\mathrm{P}}_{\varepsilon
}^{MF}(\alpha )$ is convex, as it is the pointwise limit of a sequence of
convex functions. If, in addition, $\tilde{\mathrm{P}}_{\varepsilon }^{MF}$
is of class $C^{2}$, its Hessian $H[\tilde{\mathrm{P}}_{\Lambda ,\varepsilon
}^{MF}](\alpha )$ is well-defined by (\ref{Hessian00}) and coincides with
the thermodynamic limit ($L\rightarrow \infty $) of the finite-volume
Hessians (\ref{Hessian000}). This limiting Hessian characterizes the normal
fluctuations of the system in the thermodynamic limit.

Although one generally cannot guarantee that fluctuations remain normal
everywhere, this difficulty can be bypassed using Theorem \ref{th Hess cont
conv}. Consider an arbitrary continuous cutoff function $\chi :\mathbb{R}%
\rightarrow \mathbb{[}0,1\mathbb{]}$ and a scale function $a:\mathbb{R}%
^{+}\rightarrow \mathbb{R}^{+}$ satisfying:%
\begin{equation}
\chi \left( \left( -\infty ,-1\right) \right) =\left\{ 1\right\} ,\qquad
\chi \left( \left( 1,\infty \right) \right) =\left\{ 0\right\} \qquad \text{%
and}\quad \lim_{r\rightarrow 0^{+}}ra\left( r\right) =\infty .
\label{conditionsbis}
\end{equation}%
According to Theorem \ref{th Hess cont conv}, for Lebesgue-almost every
(a.e.) $\alpha \in \mathbb{R}^{n}$, the following double limit exists:%
\begin{equation}
\lim_{r\rightarrow 0^{+}}\lim_{L\rightarrow \infty }\left\vert B_{r}\left(
\alpha \right) \right\vert ^{-1}\int_{\mathbb{R}^{n}}\chi \left( a\left(
r\right) \left( \left\Vert y-\alpha \right\Vert _{\mathbb{R}^{n}}-r\right)
\right) H[\tilde{\mathrm{P}}_{\Lambda _{L},\varepsilon }^{MF}]\left(
y\right) \mathrm{d}^{n}y\doteq H[\tilde{\mathrm{P}}_{\varepsilon
}^{MF}]\left( \alpha \right) \in \mathcal{B}\left( \mathbb{R}^{n}\right)
^{+}.  \label{limit exists}
\end{equation}%
This limit is independent of the specific choice of Van Hove sequence $%
(\Lambda _{L})_{L\in \mathbb{N}}$ and the auxiliary functions $\chi $ and $a$
satisfying (\ref{conditionsbis}). Whenever $\tilde{\mathrm{P}}_{\varepsilon
}^{MF}$ is of class $C^{2}$, the mollified definition (\ref{limit exists})
coincides with the standard Hessian (\ref{Hessian00}) (applied to $\tilde{%
\mathrm{P}}_{\varepsilon }^{MF}$). Crucially, because the limit (\ref{limit
exists}) holds only Lebesgue-almost everywhere, we refer to fluctuations in
this general regime as \emph{quasi-normal} fluctuations. To our knowledge,
this concept -- along with Theorem \ref{th Hess cont conv} on which it
relies -- is introduced here for the first time.

First-order phase transitions correspond to points where the pressure fails
to be differentiable (cf. Equation (\ref{expec1})). Physically, this
non-differentiability reflects a divergence of (quantum) fluctuations at the
transition boundary in the thermodynamic limit, i.e., \emph{non}%
-(quasi-)normal fluctuations at the phase transition. Conversely, the region
where fluctuations fail to be (quasi-)normal, which carries Lebesgue measure
zero, can itself be used to identify first-order phase transitions. Indeed,
first-order transitions are characterized by the non-uniqueness of tangent
functionals to the pressure (cf. (\ref{ssdsdsdsdsds})), which directly
corresponds to the coexistence of multiple equilibrium states. To illustrate
this mechanism, we now return to our pedagogical model.

Regarding phase transitions, the most informative quantities for our model
are obtained by choosing the observables $\mathrm{U}_{\Lambda ,1}$ and $%
\mathrm{U}_{\Lambda ,2}$ given in (\ref{gauge1})--(\ref{gauge2}). Note that
their expectation values vanish identically,%
\begin{equation*}
\left\langle \mathrm{U}_{\Lambda ,1}\right\rangle _{\varepsilon
}=\left\langle \mathrm{U}_{\Lambda ,2}\right\rangle _{\varepsilon }=0,
\end{equation*}%
owing to the internal symmetries of the model (see Assumption \ref%
{Assumption1}). We study the local pressures (\ref{local pressures})
perturbed specifically by these two observables. Analogously to (\ref%
{Pression varit eps}), the thermodynamic limit of the pressure exists and is
given by 
\begin{equation}
\tilde{\mathrm{P}}_{\varepsilon }^{MF}\left( \alpha \right) \doteq \underset{%
L\rightarrow \infty }{\lim }\tilde{\mathrm{P}}_{\Lambda _{L},\varepsilon
}^{MF}\left( \alpha \right) =\sup_{x\in \mathbb{R}^{2}}\left\{ \mathrm{P}%
_{\varepsilon }^{SR}\left( x+\alpha \right) -\gamma _{1}x_{1}^{2}-\gamma
_{2}x_{2}^{2}\right\} ,\qquad \alpha =\left( \alpha _{1},\alpha _{2}\right)
\in \mathbb{R}^{2},  \label{Pression varit eps2}
\end{equation}%
for any fixed $\varepsilon ,\mu ,h\in \mathbb{R}$,\ $\lambda ,\gamma
_{1},\gamma _{2}\in \mathbb{R}_{0}^{+}$ and $\beta \in \mathbb{R}^{+}$, by
virtue of \cite[Theorem 2.12 and 2.36]{BruPedra2} (see also (\ref{BCS main
theorem 1eq})) together with the model symmetries (see the discussion
following Assumption \ref{Assumption1}).

Phase transitions in the model occur at parameter values $(\mu ,h,\lambda
,\gamma _{1},\gamma _{2},\varepsilon )$ for which the Hessian $H\left[
F_{\varepsilon }\right] (0)$ of the function $F_{\varepsilon }$ defined by (%
\ref{F eps}) has non-zero corank:%
\begin{equation*}
r_{\varepsilon }\doteq \dim \ker H\left[ F_{\varepsilon }\right] \left(
0\right) \in \{1,2\}.
\end{equation*}%
At such points, macroscopic fluctuations necessarily diverge as the
parameters are tuned toward the transition line. This behavior follows
directly from the result below:

\begin{theorem}[Towards universal critical exponents]
\label{theofin1-pertubed copy(1)}\mbox{ }\newline
Let $\beta \in \mathbb{R}^{+}$. Assume that $0\in \mathbb{R}^{2}$ is the
unique maximizer of (\ref{P0-simple2}). Then, there is $\varepsilon _{\beta
}\in \mathbb{R}^{+}$ such that, for any $\varepsilon \in \lbrack
-\varepsilon _{\beta },\varepsilon _{\beta }]$, $\mu ,h\in \mathbb{R}$,\ $%
\lambda ,\gamma _{1},\gamma _{2}\in \mathbb{R}^{+}$, $0\in \mathbb{R}^{2}$
is the unique maximizer of (\ref{Pression varit eps}) and the equality $%
r_{\varepsilon }=0$ yields 
\begin{equation}
H[\tilde{\mathrm{P}}_{\varepsilon }^{MF}]\left( 0\right) +2\left( 
\begin{array}{cc}
\gamma _{1} & 0 \\ 
0 & \gamma _{2}%
\end{array}%
\right) =-\left( H\left[ F_{\varepsilon }\right] \left( 0\right) \right)
^{-1}.  \label{sssdsdsdssds}
\end{equation}%
If $F_{0}\left( x;u\right) $ is additionally $\mathbb{Z}_{2}^{2}$%
-transversal in a neighborhood of $(0;u)\in \mathbb{R}^{2}\times \mathbb{R}%
^{5}$, then $\varepsilon _{\beta }$ can be chosen such that, for $%
\varepsilon \in \lbrack -\varepsilon _{\beta },\varepsilon _{\beta }]$,
there are $w\in \mathbb{R}^{5}$ and smooth functions $\phi :\mathcal{O}%
\times \mathcal{V}\rightarrow \mathbb{R}^{2}$ and $\psi :\mathcal{V}%
\rightarrow \mathbb{R}^{5}$ as in Definition \ref{equivalent} (a)--(b)%
\footnote{%
I.e, $\mathcal{O}\subseteq \mathbb{R}^{2}$and $\mathcal{V}\subseteq \mathbb{R%
}^{5}$ are two neighborhoods of the origin $0$. $\phi (0,0)=0$ and $\psi
(0)=0$. In addition, $\psi :\mathcal{V}\rightarrow \mathbb{R}^{5}$\ and $%
\phi (\cdot ,v):\mathcal{O}\rightarrow \mathbb{R}^{2}$, $v\in \mathcal{V}$,
are (smooth) diffeomorphisms and, for any $\eta _{1},\eta _{2}\in \{-1,1\}$, 
$\phi (\eta _{1}x_{1},\eta _{2}x_{2};v)=(\eta _{1}\phi
_{1}(x_{1},x_{2};v),\eta _{2}\phi _{2}(x_{1},x_{2};v))$ for $%
x=(x_{1},x_{2})\in \mathcal{O}$, where $\phi (x;v)=(\phi _{1}(x;v),\phi
_{2}(x;v))$.} such that\footnote{%
To explicitly highlight the dependence of the Hessian $H\left[
F_{\varepsilon }\right] \left( 0\right) $ on the parameter vector $u\in 
\mathbb{R}^{5}$, we adopt the notation $H\left[ F_{\varepsilon }\right]
\left( 0;u\right) $.} 
\begin{equation*}
H\left[ F_{\varepsilon }\right] \left( 0\right) \equiv H\left[
F_{\varepsilon }\right] \left( 0;w+\psi \left( v\right) \right) =J_{\phi
}\left( 0\right) ^{\top }H\left[ F_{0}\right] \left( 0;u+v\right) J_{\phi
}\left( 0\right) ,\qquad v\in \mathcal{V},
\end{equation*}%
where $A^{\top }$ denotes the transpose of a matrix $A$ and $J_{\phi }\left(
0\right) $ is the Jacobian matrix (\ref{Jacobian}) of $\phi $ at $x=0$.
\end{theorem}

\begin{proof}
Let $\beta \in \mathbb{R}^{+}$ and $\varepsilon _{\beta }\in \mathbb{R}^{+}$
be chosen such that (\ref{conditions cluster}) holds for all $\varepsilon
\in \lbrack -\varepsilon _{\beta },\varepsilon _{\beta }]$. Then, according
to Theorem \ref{Analyticity thm}, the function $x\mapsto \tilde{\mathrm{P}}%
_{\varepsilon }^{MF}\left( x\right) $ is real-analytic on this interval. If $%
\varepsilon _{\beta }\in \mathbb{R}^{+}$ is chosen sufficiently small, $0\in 
\mathbb{R}^{2}$ remains the unique maximizer of the variational problem (\ref%
{Pression varit eps}) for $\varepsilon \in \lbrack -\varepsilon _{\beta
},\varepsilon _{\beta }]$. Furthermore, the non-degeneracy condition $%
r_{\varepsilon }=0$ implies that the $H[\tilde{\mathrm{P}}_{\varepsilon
}^{MF}](0)\in \mathcal{B}(\mathbb{R}^{2})$ is positive definite. Therefore,
combining Equations (\ref{Pression varit eps}) and (\ref{Pression varit eps2}%
) with Proposition \ref{critical exponents} yields Equality (\ref%
{sssdsdsdssds}) in the case where $r_{\varepsilon }=0$. Moreover, if $%
F_{0}(x;u)$ is $\mathbb{Z}_{2}^{2}$-transversal in a neighborhood of $%
(0;u)\in \mathbb{R}^{2}\times \mathbb{R}^{5}$, then Theorem \ref%
{theofin1-pertubed copy(2)} guarantees that, for some $w\in \mathbb{R}^{5}$, 
$F_{\varepsilon }$ at $(0,w)$ is $\mathbb{Z}_{2}^{2}$ equivalent to $F_{0}$
at $(0,u)\in \mathbb{R}^{2}\times \mathbb{R}^{5}$ in the sense of Definition %
\ref{equivalent}. By Definition \ref{equivalent} and Equation (\ref{chain
rule}), there exist $w\in \mathbb{R}^{5}$ together with smooth functions $%
\phi :\mathcal{O}\times \mathcal{V}\rightarrow \mathbb{R}^{2}$ and $\psi :%
\mathcal{V}\rightarrow \mathbb{R}^{5}$, as specified in the theorem, such
that for any $v\in \mathcal{V}$,%
\begin{equation*}
H\left[ F_{\varepsilon }\right] \left( 0;w+\psi \left( v\right) \right)
=J_{\phi }\left( 0\right) ^{\top }H\left[ F_{0}\right] \left( 0;u+v\right)
J_{\phi }\left( 0\right) +\sum_{i=1}^{2}\partial _{x_{i}}F_{0}\left(
0,u+v\right) H\left[ \phi _{i}\right] \left( 0;u+v\right) .
\end{equation*}%
Here, $\phi \left( x;u\right) =(\phi _{1}\left( x;u\right) ,\phi _{2}\left(
x;u\right) )$. Because $0$ is a critical point of $F_{0}(0;u+v)$ for all $%
v\in \mathcal{V}$, the second term on the right-hand side vanishes,
establishing the final assertion of the theorem.
\end{proof}

At high temperatures, that is, for sufficiently small $\beta \in \mathbb{R}%
^{+}$, recall that Lemma \ref{lemma cardinality} imply that $0\in \mathbb{R}%
^{2}$ is the unique maximizer of (\ref{P0-simple2}). Furthermore, while
Theorem \ref{theofin1-pertubed copy(1)} is formulated at a specific
maximizer of the variational problem (\ref{P0-simple2}) (namely $0\in 
\mathbb{R}^{2}$), it can be straightforwardly extended to any other
maximizer, up to suitable adaptations to account for non-uniqueness. This
rigorously establishes that every phase transition in the model is
accompanied by divergent macroscopic fluctuations. Beyond this
characterization, the theorem provides a prototypical illustration of the
universality of \emph{critical exponents}:

\begin{itemize}
\item Consider, for instance, the observables (\ref{gauge1})--(\ref{gauge2}%
). Fix the model parameters $\mu ,h\in \mathbb{R}$ and $\lambda ,\gamma
_{1,c},\gamma _{2,c}\in \mathbb{R}_{0}^{+}$ in (\ref{ssssdsdsdbis}) with
critical couplings $\gamma _{1}=\gamma _{1,c}$ and $\gamma _{2}=\gamma
_{2,c} $, chosen such that the Hessian corank satisfies $r_{\varepsilon }\in
\{1,2\} $, and $0\in \mathbb{R}^{2}$ is the unique maximizer of (\ref%
{P0-simple2}) for all $\gamma _{1}<\gamma _{1,c}$\ and $\gamma _{2}<\gamma
_{2,c}$. By Theorem \ref{theofin1-pertubed copy(1)}, there is $\varepsilon
_{\beta }\in \mathbb{R}^{+}$ such that%
\begin{equation*}
\lim_{(\gamma _{1},\gamma _{2})\rightarrow (\gamma _{1,c},\gamma
_{2,c})^{-}}\Vert H[\tilde{\mathrm{P}}_{\varepsilon }^{MF}](0)\Vert _{%
\mathcal{B}(\mathbb{R}^{2})}=\mathcal{+\infty }
\end{equation*}%
for any pair $(\gamma _{1},\gamma _{2})$ converging to the critical
parameters $(\gamma _{1,c},\gamma _{2,c})$ at fixed $\varepsilon \in \lbrack
-\varepsilon _{\beta },\varepsilon _{\beta }]$. Near the phase transition,
that is, within these limits, one typically finds that 
\begin{equation*}
\Vert H[\tilde{\mathrm{P}}_{\varepsilon }^{MF}](0)\Vert _{\mathcal{B}(%
\mathbb{R}^{2})}=\mathcal{O}\left( |\gamma _{1,c}-\gamma _{1}|^{-\eta
_{1}}|\gamma _{2,c}-\gamma _{2}|^{-\eta _{2}}\right)
\end{equation*}%
for fixed $\eta _{1},\eta _{2}\in \mathbb{R}^{+}$. These constants represent
the critical exponents associated with the physical quantities (\ref{gauge1}%
)--(\ref{gauge2}), respectively. See Section \ref{ex crtiical} for further
details and illustrative examples.

\item While such critical exponents are widely believed -- though not proven
-- to be universal in depending solely on global characteristics rather than
microscopic details, Theorem \ref{theofin1-pertubed copy(1)} provides a
rigorous proof of this universality within our class of models.
Specifically, because the Jacobian matrix (\ref{Jacobian}) of a
diffeomorphism is everywhere invertible, Theorem \ref{theofin1-pertubed
copy(1)} establishes that the asymptotic behavior of the Hessian $H[\tilde{%
\mathrm{P}}_{\varepsilon }^{MF}]\left( 0\right) $ near the phase transition
coincides with that of $H[\tilde{\mathrm{P}}_{0}^{MF}]\left( 0\right) $ for
all $\varepsilon \in \lbrack -\varepsilon _{\beta },\varepsilon _{\beta }]$,
up to a diffeomorphic transformation of the parameters $\gamma _{1}$ and $%
\gamma _{2}$. While this result is established here for the explicit
perturbations given by (\ref{Kinetic}), it extends directly to a vast class
of perturbations via Theorem \ref{Analyticity thm}, demonstrating that the
fine details of the model are entirely irrelevant to the critical exponents.
\end{itemize}

\subsubsection{Critical Exponents: An Illustrative Example\label{ex crtiical}%
}

When a physical system approaches a phase transition, many observable
quantities experimentally obey power-law scaling of the form $\sim t^{\kappa
}$, where $t$ denotes a reduced control parameter measuring the distance to
criticality. The exponent $\kappa $ is termed a \emph{critical exponent}.
More precisely, given a physical quantity $\chi :\mathbb{R}^{r}\rightarrow 
\mathbb{R}$ depending on the system parameters (e.g., macroscopic
fluctuations) and a smooth path $v:[-1,1]\rightarrow \mathbb{R}^{r}$ in
parameter space passing through a critical point at $v(0)$, the critical
exponent $\kappa $ associated with $\chi $ along $v(t)$ is defined by 
\begin{equation}
\kappa \doteq \lim_{t\rightarrow 0}\frac{\ln |\chi (v(t))|}{\ln |t|}
\label{critexp}
\end{equation}%
provided the limit exists. This formalizes the power-law scaling behavior%
\footnote{%
If the physical observable has a logarithmic correction, e.g., $v(t)\sim
t^{\kappa }\left( \ln t\right) ^{\eta }$, the limit (\ref{critexp}) still
extracts $\kappa $.} $v(t)\sim t^{\kappa }$. When the one-sided limits as $%
t\rightarrow 0^{+}$ and $t\rightarrow 0^{-}$ differ, one defines two
distinct critical exponents, $\kappa _{+}$ and $\kappa _{-}$, by 
\begin{equation*}
\kappa _{\pm }\doteq \lim_{t\rightarrow 0^{\pm }}\frac{\ln |\chi (v(t))|}{%
\ln |t|},
\end{equation*}%
provided these limits exist.

Critical exponents in mean-field theory have a long tradition, most notably
originating in the seminal work of Landau and Ginzburg \cite%
{landau1,ginzburg1} on phase transitions\footnote{%
It is known as the Ginzburg-Landau theory of phase transitions.}. While
their phenomenological approach relied heavily on heuristic assumptions
regarding the validity of polynomial expansions of thermodynamic potentials,
the framework presented here employs catastrophe theory to establish this
correspondence with mathematical rigor.

Consider the setup of Corollary \ref{theofin1 copy(7)}, in which the
function $F_{0}$ is $\mathbb{Z}_{2}^2$-equivalent to the normal form%
\begin{equation}
G_{0}\left( x_{1},x_{2};v_{1},v_{2}\right) \doteq
-(x_{2}^{2}+x_{1}^{6}+v_{1}x_{1}^{2}+v_{2}x_{1}^{4}).  \label{P0-simple2bis}
\end{equation}%
Fixing $v_{2}=c\doteq 0.2>0$, and considering the path in parameter space $%
(v_{1},v_{2})\in \mathbb{R}^{2}$ parameterized by $v_{1}(t)=t$ and $%
v_{2}(t)=c$ for $t\in \mathbb{R}$, an explicit calculation shows that the
set $\mathcal{C}_{t}$ of maximizers of $G_{0}$ with respect to $x_{1}\in 
\mathbb{R}$ (with $x_{2}=0$) is given by%
\begin{equation*}
\mathcal{C}_{t}=\left\{ 
\begin{array}{lll}
\{0\} & \text{if} & t\in \left[ 0,\infty \right) . \\ 
\left\{ \left( \frac{c}{3}\left( \sqrt{1-\frac{3t}{c^{2}}}-1\right) \right)
^{\frac{1}{2}},-\left( \frac{c}{3}\left( \sqrt{1-\frac{3t}{c^{2}}}-1\right)
\right) ^{\frac{1}{2}}\right\} & \text{if} & t\in \left( -\infty ,0\right) .%
\end{array}%
\right.
\end{equation*}%
This in turn implies the existence of a (second-order) phase transition at
the parameter point $(0,c)$. Indeed, by Equation (\ref{selfconsistency eq
simple}) and Corollary \ref{theofin1 copy(7)}, for parameters $t\in \lbrack
0,\infty )$, any equilibrium state $\omega _{t}$ of the system satisfies%
\begin{equation*}
\omega _{t}(a_{0,\uparrow }^{\ast }a_{0,\downarrow }^{\ast }+a_{0,\downarrow
}a_{0,\uparrow })=0,
\end{equation*}%
whereas for $t\in (-\infty ,0)$, there is an equilibrium state $\omega _{t}$
satisfying%
\begin{equation*}
\omega _{t}(a_{0,\uparrow }^{\ast }a_{0,\downarrow }^{\ast }+a_{0,\downarrow
}a_{0,\uparrow })\neq 0.
\end{equation*}

The expectation value of $a_{0,\uparrow }^{\ast }a_{0,\downarrow }^{\ast
}+a_{0,\downarrow }a_{0,\uparrow }$ is called the \emph{order parameter} of
the system in this context. The critical exponent of this quantity at the
critical point (along $v(t)$) is given by%
\begin{equation*}
\kappa _{-}\doteq \lim_{t\rightarrow 0^{-}}\frac{\ln |\omega
_{t}(a_{0,\uparrow }^{\ast }a_{0,\downarrow }^{\ast }+a_{0,\downarrow
}a_{0,\uparrow })|}{\ln |t|}=\lim_{t\rightarrow 0^{-}}\frac{\ln \sqrt{\frac{c%
}{3}\left( \sqrt{1-\frac{3t}{c^{2}}}-1\right) }}{\ln |t|}=\frac{1}{2},
\end{equation*}%
which is in line with Ginzburg-Landau theory, see, for example, \cite[%
Chapter 4]{tinkham1}. Note that we use above the invariance of expression (%
\ref{critexp}) under a diffeomorphic reparametrization of the curve, as
guaranteed by the limit 
\begin{equation*}
\lim_{t\rightarrow 0}\frac{\ln |\phi (t)|}{\ln |t|}=1,
\end{equation*}%
for any origin-preserving diffeomorphism $\phi $. This property establishes
the universality of critical exponents under smooth transformations, such as
those in Corollary \ref{theofin1 copy(7)}.

A similar analysis can be performed for the fluctuations at $t=0$ by
following the procedure outlined above. Specifically, since%
\begin{equation*}
\partial _{x_{1}}^{2}G_{0}(0)=-2t,
\end{equation*}%
the critical exponent governing the inverse susceptibility is given by%
\begin{equation*}
\kappa ^{\prime }\doteq \lim_{t\rightarrow 0^{-}}\frac{\ln |\partial
_{x_{1}}^{2}F_{0}(0)|}{\ln |t|}=\lim_{t\rightarrow 0^{-}}\frac{\ln |\partial
_{x_{1}}^{2}G_{0}(0)|}{\ln |t|}=1,
\end{equation*}%
which again fully agrees with Ginzburg-Landau theory.

\begin{remark}[Phase transition and symmetry breakings]
\mbox{ }\newline
The phase transitions studied in the models (\ref{ssssdsdsdbis}) and (\ref%
{perturbed model}) are characterized by symmetry breaking, such as the
breaking of $U(1)$-gauge symmetry (cf. the discussion following Assumption %
\ref{Assumption1}). At the critical point, this phenomenon is reflected by
infinite fluctuations associated with the physical observables (\ref{gauge1}%
)--(\ref{gauge2}). See, for instance, \cite{BruPedra1} for further details
on the case $\gamma _{2}=0$.
\end{remark}

\subsection{The Model with Mean-Field Repulsion\label{Mean-field}}

We conclude the discussion of our pedagogical models (\ref{ssssdsdsdbis})
and (\ref{perturbed model}) by examining the case with strictly negative $%
\gamma _{2}<0$, while keeping the other parameter $\gamma _{1}>0$ strictly
positive. In this setting, we obtain Hamiltonians that combine attractive
and repulsive mean-field interactions, given respectively by 
\begin{equation}
-\frac{\gamma _{1}}{|\Lambda |}\sum_{x,y\in \Lambda }a_{x,\uparrow }^{\ast
}a_{x,\downarrow }^{\ast }a_{y,\downarrow }a_{y,\uparrow }\qquad \text{and}%
\qquad \frac{(-\gamma _{2})}{|\Lambda |}\sum_{x,y\in \Lambda }a_{x,\uparrow
}^{\ast }a_{x,\downarrow }a_{y,\downarrow }^{\ast }a_{y,\uparrow }.
\label{dfdf}
\end{equation}%
Even in this case, the pressures $\mathrm{P}_{0}$ (\ref{Pressure 0}) and $%
\mathrm{P}_{\varepsilon }$ (\ref{Pressure eps}) again exist, thanks to \cite[%
Theorem 2.12]{BruPedra2}. The primary difference appears in the variational
problems over complex numbers. Indeed, since we now have $\gamma _{1}>0$ and 
$\gamma _{2}<0$, it follows from \cite[Theorem 2.36]{BruPedra2} that%
\begin{equation}
\mathrm{P}_{\varepsilon }^{MF}=\sup_{c_{1}\in \mathbb{C}}\inf_{c_{2}\in 
\mathbb{C}}\left\{ \mathrm{P}_{\varepsilon }^{SR}\left( c_{1},c_{2}\right)
-\gamma _{1}\left\vert c_{1}\right\vert ^{2}-\gamma _{2}\left\vert
c_{2}\right\vert ^{2}\right\} =\sup_{x_{1}\in \mathbb{R}}\inf_{x_{2}\in 
\mathbb{R}}F_{\varepsilon }\left( x;\left( \mu ,h,\lambda ,\gamma
_{1},\gamma _{2},\varepsilon \right) \right) .  \label{ssdsdsdsd}
\end{equation}%
Compare these equalities with Equations (\ref{P0-simple2})--(\ref{P0-simple4}%
) and (\ref{Pression varit eps})--(\ref{F eps}).

Even for $\gamma _{2}\in \mathbb{R}^{-}$ (i.e., $\gamma _{2}<0$), the origin 
$(0,0)$ remains a critical point of the function $F_{0}$, owing simply to
the fact that $F_{0}$ is even (cf. Equations (\ref{P0-simple3})--(\ref%
{P0-simple4})). Using direct computations (cf. (\ref{derivative1bis})), one
verifies that, for all $\beta \in \mathbb{R}^{+}$, $\mu ,h\in \mathbb{R}$,\ $%
\lambda ,\gamma _{1}\in \mathbb{R}_{0}^{+}$ and $\gamma _{2}\in \mathbb{R}%
^{-}$, 
\begin{eqnarray}
\mathrm{P}_{0}^{MF} &=&\sup_{x_{1}\in \mathbb{R}}\inf_{x_{2}\in \mathbb{R}%
}F_{0}\left( x;\left( \mu ,h,\lambda ,\gamma _{1},\gamma _{2}\right) \right)
=\inf_{x_{2}\in \mathbb{R}}\sup_{x_{1}\in \mathbb{R}}F_{0}\left( x;\left(
\mu ,h,\lambda ,\gamma _{1},\gamma _{2}\right) \right)  \label{ssdsdsdsd0} \\
&=&\sup_{x_{1}\in \mathbb{R}}F_{0}\left( \left( x_{1},0\right) ;\left( \mu
,h,\lambda ,\gamma _{1},\gamma _{2}\right) \right) .  \notag
\end{eqnarray}%
In particular, at high temperatures, that is, for sufficiently small $\beta
\in \mathbb{R}^{+}$, the origin $0=(0,0)\in \mathbb{R}^{2}$ is the unique 
\emph{saddle} point of the variational problem (\ref{ssdsdsdsd0}). This can
be shown by adapting the proof of Lemma \ref{lemma cardinality} to the
present case where $\gamma _{2}<0$. To a first approximation, the phase
diagram of the fermionic system under consideration can therefore be
characterized by the parameter region in which $(0,0)$ is the unique saddle
point of (\ref{ssdsdsdsd0}).

In this setting, we can invoke the \emph{splitting lemma} for even functions
(Lemma \ref{splitting lemma}) to apply the classification theorem of
catastrophe theory once again. This general strategy is discussed in further
detail in Section \ref{Example of Mean-Field Models}. In the explicit
context presented here, it reduces to the following lemma:

\begin{lemma}[Splitting lemma]
\label{splitting lemma copy(1)}\mbox{ }\newline
Let $\beta \in \mathbb{R}^{+}$ and $u=(\mu ,h,\lambda ,\gamma _{1},\gamma
_{2})$ with $\mu ,h\in \mathbb{R}$,\ $\lambda ,\gamma _{1}\in \mathbb{R}%
_{0}^{+}$ and $\gamma _{2}\in \mathbb{R}^{-}$. Then%
\begin{equation*}
r\doteq \dim \ker H\left[ F_{0}\right] \left( 0;u\right) \in \left\{
0,1\right\}
\end{equation*}%
and there exists a neighborhood $\mathcal{O}\subseteq \mathbb{R}$ of the
origin and a diffeomorphism $\phi =(\phi _{1},\phi _{2}):\mathcal{O}%
\rightarrow \mathbb{R}^{2}$, satisfying 
\begin{equation*}
\phi _{1}(x_{1},x_{2})=x_{1},\;\;\phi _{2}(-x_{1},x_{2})=\phi
_{2}(x_{1},x_{2})\;\;\text{and}\;\;\phi _{2}(x_{1},-x_{2})=-\phi
_{2}(x_{1},x_{2}),\;\;\text{for }(x_{1},x_{2})\in \mathcal{O},
\end{equation*}%
such that, for $x=(x_{1},x_{2})\in \mathcal{O}$, 
\begin{equation*}
F_{0}(\phi (x);u)=F_{0}\left( \left( x_{1},\phi _{2}\left(
x_{1},x_{2}\right) \right) ;u\right) =\left\{ 
\begin{array}{lll}
F_{0}\left( 0;u\right) \pm x_{1}^{2}+x_{2}^{2} & \text{if} & r=0, \\ 
F_{0}\left( \left( x_{1},0\right) ;u\right) +x_{2}^{2}, & \text{if} & r=1.%
\end{array}%
\right.
\end{equation*}%
Here, for $r=1$, $x_{1}\mapsto F_{0}\left( x_{1},0;u\right) $ has vanishing
derivatives up to order $3$ at $x=0$.
\end{lemma}

\begin{proof}
This can be done by direct computations. See Lemma \ref{splitting lemma} for
a general proof. Note that the sign of the polynomial $\pm x_{2}^{2}$ must
be positive as $\partial _{x_{2}}^{2}F_{0}(0;u)>0$ for any set of parameters
satisfying the hypothesis of the lemma, which can be viewed by a
straightfoward analysis of (\ref{derivativesecond2}).
\end{proof}

In fact, by Lemma \ref{lemma concave strict}, the Hessian of $F_{0}$ with
respect to the variables associated with mean-field repulsion -- such as the
second term in (\ref{dfdf}) with $(-\gamma _{2})>0$ -- is always
non-degenerate. Therefore, by Lemma \ref{splitting lemma copy(1)}, there
exists a coordinate transformation (a diffeomorphism that does not mix the
parameters with the variables), preserving the parity symmetry of $F_{0}$,
under which the repulsive variables appear as a quadratic polynomial, such
as $-x_{2}^{2}$. Indeed, because of the fact that our diffeomorphism $\phi
(x_{1},x_{2})$ satisfies 
\begin{equation*}
\phi _{1}(x_{1},x_{2})=x_{1},\quad \phi _{2}(-x_{1},x_{2})=\phi
_{2}(x_{1},x_{2})\quad \text{and}\quad \phi _{2}(x_{1},-x_{2})=-\phi
_{2}(x_{1},x_{2}),
\end{equation*}%
when $(0,0)$ is the unique saddle point in (\ref{ssdsdsdsd0}), we have the
identity 
\begin{align*}
\mathrm{P}_{0}^{MF}=& \sup_{x_{1}\in \mathbb{R}}\inf_{x_{2}\in \mathbb{R}%
}F_{0}\left( x;u\right) =\sup_{x_{1}\in \mathbb{R}}\inf_{x_{2}\in \mathbb{R}%
}F_{0}\left( \phi \left( x\right) ;u\right) \\
=& \sup_{x_{1}\in \mathbb{R}}\inf_{x_{2}\in \mathbb{R}}\left\{ F_{0}\left(
\left( x_{1},0\right) ;u\right) +x_{2}^{2}\right\} =\sup_{x_{1}\in \mathbb{R}%
}F_{0}\left( x_{1},0;u\right) .
\end{align*}%
Consequently, any catastrophe is driven solely by the attractive variables,
here $x_{1}\in \mathbb{R}$. In this setting, one can thus directly apply the
general strategy outlined for the models (\ref{ssssdsdsdbis}) and (\ref%
{perturbed model}), focusing exclusively on the variables associated with
mean-field attraction.

\section{Prototypical Mean-Field Models\label{Example of Mean-Field Models}}

In the previous section, we discussed a pedagogical model intended to
clarify the overarching strategy of this paper. We now demonstrate how our
approach extends to a broader -- though still specialized -- class of
models. To establish this generalization, we first introduce a more
comprehensive mathematical framework, beginning with CAR algebras on $d$%
-dimensional lattices.

\subsection{CAR Algebras and Important $\ast $-Automorphisms\label{CAR
Algebras}}

Recall that we study fermions on $\mathfrak{L}\doteq \mathbb{Z}^{d}$ with $%
d\in \mathbb{N}$. Here, the spin set $\mathrm{S}$ is no longer restricted to 
$\{\uparrow ,\downarrow \}$, but represents an arbitrary, fixed finite
orthonormal basis of spin modes. For fermions confined to any nonempty
subset $\Lambda \subseteq \mathfrak{L}$, the one-particle Hilbert space is
given by $\mathfrak{h}_{\Lambda }\doteq \ell ^{2}(\Lambda \times \mathrm{S})$%
. The corresponding CAR $C^{\ast }$-algebra $\mathcal{U}_{\Lambda }$ for $%
\Lambda \subseteq \mathfrak{L}$ is the universal $C^{\ast }$-algebra
generated by the identity $\mathfrak{1}$ and elements $a(f)$ for $f\in 
\mathfrak{h}_{\Lambda }$, satisfying the Canonical Anti-commutation Relations%
\footnote{%
For any $f,g\in \mathfrak{h}_{\Lambda }$, $\{a(f),a(g)\}=\{a^{\ast
}(f),a^{\ast }(g)\}=0$ and$\ \{a(f),a^{\ast }(g)\}=(f,g)_{\mathfrak{h}%
_{\Lambda }}\mathfrak{1}$, where $\{A,B\}=AB+BA$ denotes the standard
anti-commutator.} (CAR). The real Banach subspace of self-adjoint elements
in $\mathcal{U}_{\Lambda }$ is denoted by $\mathcal{U}_{\Lambda }^{\mathbb{R}%
}\varsubsetneq \mathcal{U}_{\Lambda }$. For simplicity, we write $\mathfrak{h%
}\doteq \mathfrak{h}_{\mathfrak{L}}$, $\mathcal{U}\doteq \mathcal{U}_{%
\mathfrak{L}}$, $\mathcal{U}^{\mathbb{R}}\doteq \mathcal{U}_{\mathfrak{L}}^{%
\mathbb{R}}$ and $\mathcal{U}_{\emptyset }\doteq \mathbb{C}$. To abbreviate
expressions, particularly within the context of mean-field models, we adopt
the notation%
\begin{equation}
\left\vert A\right\vert ^{2}\doteq A^{\ast }A,\qquad A\in \mathcal{U}%
_{\Lambda },\ \Lambda \subseteq \mathfrak{L}.  \label{carre de A}
\end{equation}

\begin{remark}
\mbox{}\newline
The family $(\mathcal{U}_{\Lambda })_{\Lambda \subseteq \mathfrak{L}}$ forms
a net of separable, simple, unital CAR $C^{\ast }$-algebras under natural
inclusions, and the total algebra $\mathcal{U}\doteq \mathcal{U}_{\mathfrak{L%
}}$ is the norm closure of their union (or the inductive limit of this net).
See, e.g., \cite[Sections 4.8 and 5.1.2]{BruPedra-textbook} for further
details.
\end{remark}

For any $\alpha \in \mathbb{R}$, let $\mathrm{g}_{\alpha }$ be the unique $%
\ast $-automorphism of the CAR $C^{\ast }$-algebra $\mathcal{U}$ satisfying
the condition 
\begin{equation}
\mathrm{g}_{\alpha }(a(f))=\mathrm{e}^{-i\alpha }a(f),\qquad f\in \mathfrak{h%
}\doteq \ell ^{2}(\mathfrak{L}\times \mathrm{S}).
\label{automorphism gauge invariance}
\end{equation}%
For any $\Lambda \subseteq \mathfrak{L}\doteq \mathbb{Z}^{d}$, $\mathrm{g}%
_{\alpha }(\mathcal{U}_{\Lambda })\subseteq \mathcal{U}_{\Lambda }$ and
thus, $\mathrm{g}_{\alpha }$ canonically defines a $\ast $-automorphism of
the subalgebra $\mathcal{U}_{\Lambda }$. This $\ast $-automorphism
corresponds to a (global) gauge transformation. For $\alpha =\pi $, it
enables us to define the unital $C^{\ast }$-subalgebra of even elements: 
\begin{equation}
\mathcal{U}^{+}\doteq \left\{ A\in \mathcal{U}:A=\mathrm{g}_{\pi }\left(
A\right) \right\} \subseteq \mathcal{U}.
\label{definition of even operators}
\end{equation}%
This fix-point sub-algebra includes all physical observables, taking into
account the local causality of quantum field theory \cite[Section 2.3]%
{BruPedra-MFII}. Elements $A\in \mathcal{U}_{\Lambda }$ satisfying $\mathrm{g%
}_{\alpha }(A)=A$ for any $\alpha \in \mathbb{R}/(2\pi \mathbb{Z)}$ are
called gauge invariant.

Another important family of $\ast $-automorphisms consists of those
implementing spatial translations on the the $d$-dimensional lattice $%
\mathfrak{L}$. These correspond to the group homomorphism $x\mapsto \alpha
_{x}$ from $(\mathbb{Z}^{d},+)$ to the group of $\ast $-automorphisms of $%
\mathcal{U}$, uniquely defined by the action%
\begin{equation}
\alpha _{x}\left( a\left( f\right) \right) =a\left( f_{x}\right) ,\qquad
x\in \mathbb{Z}^{d},\;f\in \mathfrak{h},  \label{transl}
\end{equation}%
with $f_{x}\left( y,\mathrm{s}\right) \doteq f\left( x+y,\mathrm{s}\right) $
for all $x,y\in \mathbb{Z}^{d}$ and $\mathrm{s}\in \mathrm{S}$. This is used
to define translation-invariant fermionic systems.

\subsection{Permutation-Invariant Mean-Field Models\label{Permutation
Invariant Mean-Field Model}}

We study the stability of phase diagrams for a specific class of mean-field
models. Our example strikes a balance by being sufficiently general while
avoiding the more intricate mathematical machinery developed in \cite%
{BruPedra2}. Nevertheless, there is in principle no obstruction to extending
this analysis to the most general case given by \cite{BruPedra2}.

Recall that $\mathcal{P}_{\mathrm{f}}\subseteq 2^{\mathfrak{L}}$ is the set
of all finite subsets of $\mathfrak{L}$. Given three natural numbers $m_{\pm
},N\in \mathbb{N}$, real parameters $\vartheta _{1},\ldots ,\vartheta
_{N}\in \mathbb{R}$, positive couplings $\gamma _{1,\pm },\ldots ,\gamma
_{m_{\pm },\pm }\in \mathbb{R}^{+}$ and a family of on-site even elements $%
A_{1},\ldots ,A_{N}\in \mathcal{U}_{\{0\}}^{\mathbb{R}}\cap \mathcal{U}^{+}$
and $B_{1,\pm },\ldots ,B_{m_{\pm },\pm }\in \mathcal{U}_{\{0\}}\cap 
\mathcal{U}^{+}$, the unperturbed mean-field model $\mathfrak{m}_{0}$ is
defined for any finite subset $\Lambda \in \mathcal{P}_{\mathrm{f}}$ by the
local Hamiltonian%
\begin{equation}
U_{\Lambda }^{\mathfrak{m}_{0}}\doteq \sum_{n=1}^{N}\sum_{x\in \Lambda
}\vartheta _{n}\alpha _{x}\left( A_{n}\right) +\sum_{\kappa \in \left\{
-,+\right\} }\kappa \sum_{n=1}^{m_{\kappa }}\frac{\gamma _{n,\kappa }}{%
\left\vert \Lambda \right\vert }\sum_{x,y\in \Lambda }\alpha _{x}\left(
B_{n,\kappa }^{\ast }\right) \alpha _{y}\left( B_{n,\kappa }\right) .
\label{model unpertubed}
\end{equation}%
The above sum related to $\kappa =+$ encodes $m_{+}$ mean-field repulsions,
while $\kappa =-$ corresponds to $m_{-}$ mean-field attractions. These
mean-field interactions can be directly related in the Kac or van der Waals
limits to short-range interparticle interaction terms. See \cite%
{Kac-limitproceeding,Kac-limit} for more details. An explicit example of
this general class of models is given by the local Hamiltonians (\ref%
{ssssdsdsdbis}) for (possibly negative) parameters $\mu ,h,\lambda ,\gamma
_{1},\gamma _{2}\in \mathbb{R}$, including in particular the situation
described in Section \ref{Mean-field}.

Note that the model (\ref{model unpertubed}) is rather special, as it is
permutation invariant. In particular, it does not include a standard kinetic
energy term. However, as in Section \ref{Section model elem4}, we
investigate below the stability of its phase diagram against weak, highly
general local perturbations, such as the kinetic term (\ref{Kinetic}), which
are modeled via algebraic interactions.

Before proceeding in this direction, we introduce an essential hypothesis on
the unperturbed model (\ref{model unpertubed})\} involving partial gauge
automorphisms.

\begin{assumption}[Partial gauge automorphisms]
\label{Assumption1}\mbox{}\newline
For each index $\kappa \in \left\{ -,+\right\} $ and $p\in \{1,\ldots
,m_{\kappa }\}$, there exists a family $\{\mathrm{g}_{\alpha ,p,\kappa
}\}_{\alpha \in \mathbb{R}/(2\pi \mathbb{Z)}}$ of $\ast $-automorphisms on
the finite-dimensional subalgebra $\mathcal{U}_{\{0\}}$ such that%
\begin{equation*}
\mathrm{g}_{\alpha ,p,\kappa }\left( A_{n}\right) =A_{n}\ ,\qquad n\in
\{1,\ldots ,N\},\ \alpha \in \mathbb{R}/(2\pi \mathbb{Z)},
\end{equation*}%
while, for $\varkappa \in \left\{ -,+\right\} $ and $k\in \{1,\ldots
,m_{\varkappa }\}$, 
\begin{equation*}
\mathrm{g}_{\alpha ,p,\kappa }\left( B_{k,\varkappa }\right) =\left\{ 
\begin{array}{ccccc}
B_{k,\varkappa }^{\sharp } & \text{if} & \left( k,\varkappa \right) \neq
\left( p,\kappa \right) & \text{with} & \sharp \in \{\ast ,\varnothing \},
\\ 
-B_{p,\kappa } & \text{if} & \left( k,\varkappa \right) =\left( p,\kappa
\right) & \text{and} & B_{p,\kappa }\in \mathcal{U}_{\{0\}}^{\mathbb{R}}, \\ 
\mathrm{e}^{i\alpha }B_{p,\kappa } & \text{if} & \left( k,\varkappa \right)
=\left( p,\kappa \right) & \text{and} & B_{p,\kappa }\notin \mathcal{U}%
_{\{0\}}^{\mathbb{R}}.%
\end{array}%
\right.
\end{equation*}
\end{assumption}

Note that, for any parameters $\mu ,h,\lambda ,\gamma _{1},\gamma _{2}\in 
\mathbb{R}$, the model defined by the Hamiltonian (\ref{ssssdsdsdbis})
satisfies Assumption \ref{Assumption1}, where, for any $\alpha \in \mathbb{R}%
/(2\pi \mathbb{Z)}$, $\mathrm{g}_{\alpha ,1,-}$ and $\mathrm{g}_{\alpha
,2,-} $ are the $\ast $-automorphisms of $\mathcal{U}$ defined by 
\begin{equation}
\mathrm{g}_{\alpha ,1,-}(a_{0,\mathrm{s}})=\mathrm{e}^{i\alpha }a_{0,\mathrm{%
s}},\qquad \mathrm{s}\in \left\{ \uparrow ,\downarrow \right\} ,
\label{gauge1-ex}
\end{equation}%
(cf. (\ref{automorphism gauge invariance})) and%
\begin{equation}
\mathrm{g}_{\alpha ,2,-}(a_{0,\uparrow })=\mathrm{e}^{-i\alpha
}a_{0,\uparrow },\qquad \mathrm{g}_{\alpha ,2,-}(a_{0,\downarrow })=\mathrm{e%
}^{i\alpha }a_{0,\downarrow },  \label{gauge2-ex}
\end{equation}%
respectively.

\subsection{Thermodynamic Study\label{Thm study}}

Adopting the sequence $(\Lambda _{L})_{L\in \mathbb{N}}$ of cubic boxes
defined by (\ref{eq:def lambda n}) to construct the thermodynamic limit at a
given inverse temperature $\beta \in \mathbb{R}^{+}$, the infinite-volume
pressure of the model (\ref{model unpertubed}) is given by the well-defined
limit 
\begin{equation*}
\mathrm{P}_{0}\doteq \underset{L\rightarrow \infty }{\lim }\frac{1}{\beta
|\Lambda _{L}|}\ln \mathrm{Trace}\left( \mathrm{e}^{-\beta U_{\Lambda _{L}}^{%
\mathfrak{m}_{0}}}\right) .
\end{equation*}%
By \cite[Theorem 5.8]{BruPedra2}, this pressure can be expressed in terms of
a variational principle over permutation-invariant states. Furthermore, by 
\cite[Theorem 2.36]{BruPedra2}, $\mathrm{P}_{0}$ reduces to the explicit
finite-dimensional variational problem\footnote{%
In Equation (\ref{variational problem1}), the $\sup $ ($\inf $)\ exists only
if $\gamma _{n,+}\neq 0$ ($\gamma _{n,-}\neq 0$) for some natural number $n$.%
}: 
\begin{equation}
\mathrm{P}_{0}=\sup_{c_{-}\in \mathbb{C}^{m_{-}}}\inf_{c_{+}\in \mathbb{C}%
^{m_{+}}}\left\{ \mathrm{P}_{0}\left( c_{-}+c_{+}\right) +\sum_{\kappa \in
\left\{ -,+\right\} }\kappa \sum_{n=1}^{m_{\kappa }}\gamma _{n,\kappa
}\left\vert c_{n,\kappa }\right\vert ^{2}\right\} ,
\label{variational problem1}
\end{equation}%
where we use the notation%
\begin{equation}
c_{-}=(c_{1,-},\ldots ,c_{m_{-},-})\in \mathbb{C}^{m_{-}},\qquad
c_{+}=(c_{1,+},\ldots ,c_{m_{+},+})\in \mathbb{C}^{m_{+}},
\label{dfgdfgddfgdfgd0}
\end{equation}%
as well as 
\begin{equation}
c_{-}+c_{+}\doteq (c_{1,-},\ldots ,c_{m_{-},-},c_{1,+},\ldots
,c_{m_{-},+})\doteq c\in \mathbb{C}^{m_{-}+m_{+}}.  \label{dfgdfgddfgdfgd}
\end{equation}%
Here, for any $c\in \mathbb{C}^{m_{-}+m_{+}}$, the approximating pressure $%
\mathrm{P}_{0}\left( c\right) $ is obtained from an explicit computation on
the finite-dimensional CAR $C^{\ast }$-algebra $\mathcal{U}_{\{0\}}$: 
\begin{equation}
\mathrm{P}_{0}\left( c\right) =\beta ^{-1}\ln \mathrm{Trace}\left( \mathrm{e}%
^{-\beta \mathrm{U}\left( c\right) }\right) ,\qquad c\in \mathbb{C}%
^{m_{-}+m_{+}},  \label{variational problem2}
\end{equation}%
using the notation (\ref{dfgdfgddfgdfgd}) with 
\begin{equation}
\mathrm{U}\left( c\right) \doteq \sum_{n=1}^{N}\vartheta
_{n}A_{n}+2\sum_{\kappa \in \left\{ -,+\right\} }\kappa
\sum_{n=1}^{m_{\kappa }}\gamma _{n,\kappa }\mathrm{Re}\left( c_{n,\kappa
}B_{n,\kappa }\right) \in \mathcal{U}_{\{0\}}^{\mathbb{R}}\cap \mathcal{U}%
^{+}.  \label{variational problem3}
\end{equation}%
Consequently, by combining the variational problem over states \cite[Theorem
2.12]{BruPedra2} (see (\ref{BCS main theorem 1eq})) with (\ref{variational
problem1})--(\ref{variational problem3}), one can determine the complete
phase diagram of the model -- including all its correlation functions -- via
analytic or numerical methods; see \cite{BruPedra2} for further details.

Equations (\ref{variational problem1})--(\ref{variational problem3})
generalize (\ref{Pressure 0})--(\ref{P0-simplebis}) and Assumption \ref%
{Assumption1} is introduced to extend Equation (\ref{P0-simple2}) to the
present class of models:

\begin{lemma}
\label{lemma model1}\mbox{ }\newline
Under Assumption \ref{Assumption1}, for any $c\in \mathbb{C}^{m_{-}+m_{+}}$
as in (\ref{dfgdfgddfgdfgd0})--(\ref{dfgdfgddfgdfgd}), 
\begin{equation*}
\mathrm{P}_{0}\left( c\right) \equiv \mathrm{P}_{0}\left( c_{1,-},\ldots
,c_{m_{-},-},c_{1,+},\ldots ,c_{m_{-},+}\right) =\mathrm{P}_{0}\left(
|c_{1,-}|,\ldots ,|c_{m_{-},-}|,|c_{1,+}|,\ldots ,|c_{m_{-},+}|\right) .
\end{equation*}
\end{lemma}

\begin{proof}
The $\ast $-automorphisms on the finite-dimensional subalgebra $\mathcal{U}%
_{\{0\}}$ given by Assumption \ref{Assumption1} can always be implemented
via some unitary transformation on any faithful representation of $\mathcal{U%
}_{\{0\}}$. Employing such a representation, one arrives at the assertion by
using the cyclicity of the trace together with the identity $V\mathrm{e}%
^{A}V^{\ast }=\mathrm{e}^{VAV^{\ast }}$ for any matrix $A$ and unitary
matrix $V$.
\end{proof}

Note that the $\sup $ and the $\inf $ in the variational problem (\ref%
{variational problem1}) do not commute in general. See for example \cite[p.
42]{BruPedra2}. A sufficient condition for $\sup $ and $\inf $ to commute is
given through Sion's minimax theorem, as explained in \cite[Lemma 4.2]%
{Kac-limit}. In order to use catastrophe theory, we assume the existence of
a saddle point for the function 
\begin{equation}
p_{0}\left( x_{-},x_{+}\right) \doteq F_{0}\left( x_{-};(x_{+},u)\right)
\doteq \mathrm{P}_{0}\left( x_{-}+x_{+}\right) +\sum_{\kappa \in \left\{
-,+\right\} }\kappa \sum_{n=1}^{m_{\kappa }}\gamma _{n,\kappa }x_{n,\kappa
}^{2},\qquad x_{\pm }\in \mathbb{R}^{m_{\pm }},  \label{function p(x)}
\end{equation}%
defined for fixed parameters 
\begin{equation}
u\doteq (\vartheta _{1},\ldots ,\vartheta _{N},\gamma _{1,-},\ldots ,\gamma
_{m_{-},-},\gamma _{1,+},\ldots ,\gamma _{m_{+},+})\in \mathbb{R}^{q}
\label{function p(x)2}
\end{equation}%
with $q\doteq N+m_{-}+m_{+}$, i.e., for the variational problem (\ref%
{variational problem1}) restricted to real numbers only, thanks to Lemma \ref%
{lemma model1}. Note also from Lemma \ref{lemma model1} that the origin $%
0\in \mathbb{R}^{m_{-}}$\ is always a critical point of the function $%
x_{-}\mapsto p_{0}(x_{-},x_{+})$ for any fixed $x_{+}\in \mathbb{R}^{m_{+}}$
and $u\in \mathbb{R}^{q}$.

\begin{assumption}[Existence of a saddle point]
\label{Assumption2}\mbox{}\newline
Given a fixed parameter $u=v\in \mathbb{R}^{N+m_{-}+m_{+}}$, the function
defined by (\ref{function p(x)}) possesses a saddle point at $(0,0)\in 
\mathbb{R}^{m_{-}}\times \mathbb{R}^{m_{+}}$.
\end{assumption}

\noindent Naturally, Assumption \ref{Assumption2} is non-trivial only if $%
\gamma _{n,+}>0$ for at least one index $n\in \{1,\ldots ,m_{+}\}$. If $%
\gamma _{n,+}=0$ for all $n\in \{1,\ldots ,m_{+}\}$, the assumption becomes
vacuous (or trivially satisfied). This occurs, for instance, in purely
attractive mean-field models, such as the local Hamiltonian (\ref%
{ssssdsdsdbis}) with $\lambda ,\mu ,h\in \mathbb{R}$ and $\gamma _{1},\gamma
_{2}\in \mathbb{R}_{0}^{+}$. When $\gamma _{1}\in \mathbb{R}_{0}^{+}$ and $%
\gamma _{2}\in \mathbb{R}^{-}$, the Hamiltonian (\ref{ssssdsdsdbis})
incorporate both attractive and repulsive mean-field interactions (see (\ref%
{dfdf})). In this latter setting, Assumption \ref{Assumption2} is satisfied,
as detailed in Section \ref{Mean-field}.

Analogously to Section \ref{Section model elem3} for our pedagogical
example, we can employ the classification theorem of catastrophe theory to
establish the (local) stability of the phase diagram for this class of
models. To this end, one requires precise information regarding the
degeneracy of the Hessian of the function $p_{0}$, defined by (\ref{function
p(x)})--(\ref{function p(x)2}), at the saddle point.

Recall that, for any $d\in \mathbb{N}$, the Hessian $H[f](x)$ at a point $%
x\in \mathbb{R}^{d}$ of a (locally) convex or concave function $f:\mathbb{R}%
^{d}\rightarrow \mathbb{R}$ is defined via Theorem \ref{th Hess cont conv}.
As the function $p_{0}$ depends on several parameter sets, we denote by $%
H_{x}[f](x,y)$ ($H_{y}[f](x,y)$) the Hessian of a function $f:\mathbb{R}%
^{d_{1}}\times \mathbb{R}^{d_{2}}\rightarrow \mathbb{R}$ with respect to the
variable $x\in \mathbb{R}^{d_{1}}$ ($y\in \mathbb{R}^{d_{2}}$) evaluated at $%
(x,y)\in \mathbb{R}^{d_{1}}\times \mathbb{R}^{d_{2}}$. Analogous notation
applies mutatis mutandis to functions defined on cartesian products $\mathbb{%
R}^{d_{1}}\times \cdots \times \mathbb{R}^{d_{n}}$.

By Lemma \ref{lemma concave strict}, the Hessian $H_{x_{+}}[p_{0}]$ with
respect to $x_{+}\doteq (x_{+,1},\ldots ,x_{+,m_{+}})\in \mathbb{R}^{m_{+}}$
is always non-degenerate. Consequently, as detailed in Section \ref%
{Mean-field}, the splitting lemma for even functions (Lemma \ref{splitting
lemma}) applies, yielding a coordinate transformation -- a diffeomorphism
that leaves the parameters uncoupled from the variables -- under which the
function $p_{0}$ on the \textquotedblleft repulsive\textquotedblright\
variables $x_{+}$ reduces to the pure quadratic form%
\begin{equation*}
-\left( x_{+,1}^{2}+\cdots +x_{+,m_{+}}^{2}\right) .
\end{equation*}%
As a result, any structural instability (catastrophe) is entirely governed
by the \textquotedblleft attractive\textquotedblright\ variables $%
x_{-}\doteq (x_{-,1},\ldots ,x_{-,m_{-}})\in \mathbb{R}^{m_{-}}$. Note that
the negative sign of this quadratic form stems directly from the concavity
of $p_{0}$ with respect to $x_{+}$ (see Lemma \ref{lemma concave strict}).

The next observation concerns the degeneracy of the Hessian $%
H_{x_{-}}[p_{0}] $ with respect to the attractive variables $x_{-}\doteq
(x_{-,1},\ldots ,x_{-,m_{-}})\in \mathbb{R}^{m_{-}}$ at the saddle point $%
(0,0)\in \mathbb{R}^{m_{-}}\times \mathbb{R}^{m_{+}}$, under Assumption \ref%
{Assumption2}. A necessary condition for the existence of a catastrophe is
that%
\begin{equation}
\dim \ker H_{x_{-}}\left[ p_{0}\right] \left( 0,0\right) \geq 1.
\label{conditionsddd}
\end{equation}%
Indeed, if this kernel has dimension $0$, the function $p_{0}$ near the
saddle point can be reduced via a coordinate transformation to a purely
quadratic polynomial of the form%
\begin{equation*}
\pm x_{-,1}^{2}\pm \cdots \pm x_{-,m_{-}}^{2}-\left( x_{+,1}^{2}+\cdots
+x_{+,m_{+}}^{2}\right) ,
\end{equation*}%
which signifies the absence of any catastrophe. The catastrophe arising
under Condition (\ref{conditionsddd}) can be classified via Theorem \ref%
{theofin1bis} when one or two parameters are varied, provided the function $%
F $ is additionally $\mathbb{Z}_{2}^2$-transversal in sense of Definition %
\ref{defstable copy(1)}. This leads us to formulate the following hypothesis:

\begin{assumption}[Local behavior at the saddle point]
\label{Assumption3}\mbox{}\newline
\emph{(i)} The germ of the function $F_{0}(\cdot ;(0,\cdot )):\mathbb{R}%
^{m_{-}+q}\rightarrow \mathbb{R}$ defined by (\ref{function p(x)})--(\ref%
{function p(x)2}) at the saddle point $(0,0)\in \mathbb{R}^{m_{-}}\times 
\mathbb{R}^{m_{+}}$ is $\mathbb{Z}_{2}^{2}$-transversal. See Section \ref%
{Catastrophe Theory} for further details.\newline
\emph{(ii)} The Hessian $H_{x_{-}}\left[ p_{0}\right] \left( 0,0\right) $
with respect to $x_{-}\in \mathbb{R}^{m_{-}}$ at the saddle point $(0,0)\in 
\mathbb{R}^{m_{-}}\times \mathbb{R}^{m_{+}}$ has corank\footnote{%
Note that $r=2$ naturally implies $m_{-}\geq 2$.}%
\begin{equation}
r\doteq \dim \ker H_{x_{-}}\left[ p_{0}\right] \left( 0,0\right) \in \left\{
1,2\right\} .  \label{corank}
\end{equation}
\end{assumption}

\noindent This assumption is consistent with the thermodynamic study of the
local Hamiltonians (\ref{ssssdsdsdbis}) for real parameters $\mu ,h,\lambda
,\gamma _{1},\gamma _{2}\in \mathbb{R}$. See, for instance, Sections \ref%
{Section model elem3}, \ref{Mean-field} and \ref{Elementary Study of the
Concrete Example}, particularly Equations (\ref{Hessian-example-simple})--(%
\ref{corankbis}).

\subsection{Algebraic Perturbations\label{Algebraic Perturbation}}

An (algebraic) interaction is, by definition, a mapping $\Phi :\mathcal{P}_{%
\mathrm{f}}\rightarrow \mathcal{U}^{+}$ from the set $\mathcal{P}_{\mathrm{f}%
}\subseteq 2^{\mathfrak{L}}$ of all finite subsets of $\mathfrak{L}$ to the $%
C^{\ast }$-subalgebra $\mathcal{U}^{+}$ (\ref{definition of even operators})
of even elements such that $\Phi _{\Lambda }\in \mathcal{U}_{\Lambda }$ for
all $\Lambda \in \mathcal{P}_{\mathrm{f}}$. The set $\mathcal{I}$ of all
algebraic interactions is endowed with the structure of a complex vector
space via the usual pointwise vector space operations, as well as with the
antilinear involution $\Phi \mapsto \Phi ^{\ast }\doteq (\Phi _{\Lambda
}^{\ast })_{\Lambda \in \mathcal{P}_{\mathrm{f}}}$. Self-adjoint
interactions $\Phi $ are precisely those satisfying satisfying $\Phi =\Phi
^{\ast }$, and they constitute a real subspace of the space of all (complex)
interactions.

Translation-invariant interactions $\Phi \in \mathcal{I}$ are interactions
satisfying%
\begin{equation}
\Phi _{\Lambda +x}=\alpha _{x}\left( \Phi _{\Lambda }\right) ,\qquad x\in 
\mathbb{Z}^{d},\ \Lambda \in \mathcal{P}_{\mathrm{f}},
\label{translation invariant interactions}
\end{equation}%
with $\{\alpha _{x}\}_{x\in \mathbb{Z}^{d}}$ defined by (\ref{transl}),
while $\Lambda +x\doteq \left\{ y+x\in \mathfrak{L}:y\in \Lambda \right\} $.
The separable (complex) Banach space $\mathcal{W}_{1}$ of short-range,
translation-invariant interactions is defined as the space of all
translation-invariant interactions $\Phi $ with finite norm, which is
defined by 
\begin{equation}
\left\Vert \Phi \right\Vert _{\mathcal{W}_{1}}\doteq \sum_{\Lambda \in 
\mathcal{P}_{\mathrm{f}},\ \Lambda \supseteq \{0\}}\left\vert \Lambda
\right\vert ^{-1}\left\Vert \Phi _{\Lambda }\right\Vert _{\mathcal{U}}.
\label{iteration0}
\end{equation}%
The self-adjoint elements of $\mathcal{W}_{1}$ form a real Banach subspace,
denoted by $\mathcal{W}_{1}^{\mathbb{R}}$.

An algebraic interaction $\Phi $ encodes a net of local energy observables,
which are defined as the even elements%
\begin{equation}
U_{\Lambda }^{\Phi }\doteq \sum\limits_{\mathcal{Z}\subseteq \Lambda }\Phi _{%
\mathcal{Z}}\in \mathcal{U}_{\Lambda }\cap \mathcal{U}^{+},\qquad \Lambda
\in \mathcal{P}_{\mathrm{f}}.  \label{equation fininte vol dynam0}
\end{equation}%
Note that $\Phi \in \mathcal{W}_{1}^{\mathbb{R}}$ yields $U_{\Lambda }^{\Phi
}\in \mathcal{U}_{\Lambda }^{\mathbb{R}}$ for all $\Lambda \in \mathcal{P}_{%
\mathrm{f}}$. Self-adjoint interactions $\Phi $ are used to define perturbed
mean-field models $\mathfrak{m}_{\varepsilon }$ for $\varepsilon \in \mathbb{%
R}_{0}^{+}$ via the local Hamiltonians 
\begin{equation}
U_{\Lambda }^{\mathfrak{m}_{\varepsilon }}\doteq \varepsilon U_{\Lambda
}^{\Phi }+U_{\Lambda }^{\mathfrak{m}_{0}},\qquad \Lambda \in \mathcal{P}_{%
\mathrm{f}},  \label{full model}
\end{equation}%
where $\mathfrak{m}_{0}$ denotes the unperturbed mean-field model
corresponding to the local Hamiltonians (\ref{model unpertubed}).

The analysis of the perturbed system is carried out within the framework of
catastrophe theory. To this end, under Assumption \ref{Assumption1}, we
restrict the algebraic interactions to the symmetry-invariant subspace%
\begin{equation*}
\mathcal{I}_{\mathfrak{m}_{0}}\doteq \bigcap_{\alpha \in \mathbb{R}/(2\pi 
\mathbb{Z)}}\bigcap_{p\in \{1,\ldots ,m_{\kappa }\}}\bigcap_{\kappa \in
\left\{ -,+\right\} }\left\{ \Phi \in \mathcal{W}_{1}^{\mathbb{R}}:\mathrm{g}%
_{\alpha ,p,\kappa }\left( \Phi _{\Lambda }\right) =\Phi _{\Lambda }\quad 
\text{for all }\Lambda \in \mathcal{P}_{\mathrm{f}}\right\} ,
\end{equation*}%
where the family $\{\mathrm{g}_{\alpha ,p,\kappa }\}_{\alpha \in \mathbb{R}%
/(2\pi \mathbb{Z)}}$ of $\ast $-automorphisms of $\mathcal{U}$ is the
(unique) extension of the family introduced in Assumption \ref{Assumption1}.

For the elementary model (\ref{ssssdsdsdbis}), the set $\mathcal{I}_{%
\mathfrak{m}_{0}}$ reduces to 
\begin{equation*}
\mathcal{I}_{0}\doteq \bigcap_{\alpha \in \mathbb{R}/(2\pi \mathbb{Z)}%
}\left\{ \Phi \in \mathcal{W}_{1}^{\mathbb{R}}:\mathrm{g}_{\alpha
,1,-}\left( \Phi _{\Lambda }\right) =\mathrm{g}_{\alpha ,2,-}\left( \Phi
_{\Lambda }\right) =\Phi _{\Lambda }\quad \text{for all }\Lambda \in 
\mathcal{P}_{\mathrm{f}}\right\} ,
\end{equation*}%
where $\{\mathrm{g}_{\alpha ,1,-}\}_{\alpha \in \mathbb{R}/(2\pi \mathbb{Z)}%
} $ and $\{\mathrm{g}_{\alpha ,2,-}\}_{\alpha \in \mathbb{R}/(2\pi \mathbb{Z)%
}} $ are the families of $\ast $-automorphisms of $\mathcal{U}$ obtained by
extending\footnote{%
The extension of $\mathrm{g}_{\alpha ,1,-}$ to $\mathcal{U}$ is precisely
the $\ast $-automorphisms $\mathrm{g}_{\alpha }$ of $\mathcal{U}$ defined by
(\ref{automorphism gauge invariance}).} (\ref{gauge1-ex}) and (\ref%
{gauge2-ex}) to the whole algebra $\mathcal{U}$, respectively. In this
context, an example of an algebraic perturbation is given by adding a
(possibly magnetic) kinetic term to the local Hamiltonians (\ref%
{ssssdsdsdbis}), exactly as done in Section \ref{Section model elem4}: Let $%
j:\mathfrak{L}\rightarrow \mathbb{C}$ be a real-valued function satisfying (%
\ref{hopping j}), and set $\mathrm{S}=\{\uparrow ,\downarrow \}$. We define
the self-adjoint interaction $\Psi $ by%
\begin{equation}
\left( \Psi \right) _{\left\{ x,y\right\} }=\frac{1}{2}\sum\limits_{\mathrm{s%
}\in \{\uparrow ,\downarrow \}}\left( 2-\delta _{x,y}\right) \left( j\left(
x-y\right) a_{x,\mathrm{s}}^{\ast }a_{y,\mathrm{s}}+\overline{j\left(
x-y\right) }a_{y,\mathrm{s}}^{\ast }a_{x,\mathrm{s}}\right) ,\qquad x,y\in 
\mathfrak{L},  \label{ddddd}
\end{equation}%
with $\left( \Psi \right) _{\Lambda }=0$ whenever $|\Lambda |>2$. Then, $%
\Psi \in \mathcal{I}_{0}$ and 
\begin{equation*}
U_{\Lambda }^{\Psi }=T_{\Lambda }\doteq \sum\limits_{x,y\in \Lambda ,\mathrm{%
s}\in \{\uparrow ,\downarrow \}}j\left( x-y\right) a_{x,\mathrm{s}}^{\ast
}a_{y,\mathrm{s}}.
\end{equation*}%
Consequently, the resulting perturbed model is described by the local
Hamiltonians (\ref{Kinetic})--(\ref{perturbed model}).

\subsection{Thermodynamic Study of Perturbed Mean-Field Models}

At any fixed inverse temperature $\beta \in \mathbb{R}^{+}$, the
infinite-volume pressure%
\begin{equation*}
\mathrm{P}_{\varepsilon }\doteq \underset{L\rightarrow \infty }{\lim }\frac{1%
}{\beta |\Lambda _{L}|}\ln \mathrm{Trace}\left( \mathrm{e}^{-\beta
U_{\Lambda _{L}}^{\mathfrak{m}_{\varepsilon }}}\right)
\end{equation*}%
associated with the perturbed model $\mathfrak{m}_{\varepsilon }$
corresponding to local Hamiltonians (\ref{full model}) is well defined for
any $\varepsilon \in \mathbb{R}_{0}^{+}$ and $\Phi \in \mathcal{W}_{1}^{%
\mathbb{R}}$. By \cite[Theorem 2.12]{BruPedra2} (see (\ref{BCS main theorem
1eq})), it is given by a variational problem over translation-invariant
states. Applying \cite[Theorem 2.36]{BruPedra2} again, for any $\varepsilon
\in \mathbb{R}_{0}^{+}$ and $\Phi \in \mathcal{W}_{1}^{\mathbb{R}}$, this
pressure equals\footnote{%
In Equation (\ref{eq pressure pertubed1}), the $\sup $ ($\inf $)\ exists
only if $\gamma _{n,+}\neq 0$ ($\gamma _{n,-}\neq 0$) for some natural
number $n$.} 
\begin{equation}
\mathrm{P}_{\varepsilon }=\sup_{c_{-}\in \mathbb{C}^{m_{-}}}\inf_{c_{+}\in 
\mathbb{C}^{m_{+}}}\left\{ \mathrm{P}_{\varepsilon }\left(
c_{-}+c_{+}\right) +\sum_{\kappa \in \left\{ -,+\right\} }\kappa
\sum_{n=1}^{m_{\kappa }}\gamma _{n,\kappa }\left\vert c_{n,\kappa
}\right\vert ^{2}\right\} ,  \label{eq pressure pertubed1}
\end{equation}%
using the notation from (\ref{dfgdfgddfgdfgd0})--(\ref{dfgdfgddfgdfgd}),
where $\mathrm{P}_{\varepsilon }\left( c\right) $ is a well-defined function
of the variable $c\in \mathbb{C}^{m_{-}+m_{+}}$, defined at fixed $%
\varepsilon \in \mathbb{R}_{0}^{+}$ and $\Phi \in \mathcal{W}_{1}^{\mathbb{R}%
}$ by%
\begin{equation}
\mathrm{P}_{\varepsilon }\left( c\right) \doteq \underset{L\rightarrow
\infty }{\lim }\frac{1}{\beta |\Lambda _{L}|}\ln \mathrm{Trace}\left( 
\mathrm{e}^{-\beta \left( \varepsilon U_{\Lambda }^{\Phi }+U_{\Lambda }^{%
\mathfrak{m}_{0}}(c)\right) }\right) ,\qquad c\in \mathbb{C}^{m_{-}+m_{+}},
\label{eq pressure pertubed2}
\end{equation}%
with 
\begin{equation}
U_{\Lambda }^{\mathfrak{m}_{0}}\left( c\right) =\sum_{x\in \Lambda }\alpha
_{x}\left( \mathrm{U}\left( c\right) \right) \in \mathcal{U}_{\Lambda }^{%
\mathbb{R}}\cap \mathcal{U}^{+}.  \label{eq pressure pertubed3}
\end{equation}%
Recall that $\mathrm{U}\left( c\right) $\ denotes the on-site Hamiltonian
defined by (\ref{variational problem3}).

Setting $\varepsilon =0$ in Equations (\ref{eq pressure pertubed1})--(\ref%
{eq pressure pertubed3}), direct computations recover (\ref{variational
problem1})--(\ref{variational problem3}). Moreover, if Assumption \ref%
{Assumption1} holds and $\Phi \in \mathcal{I}_{\mathfrak{m}_{0}}$, then
Lemma \ref{lemma model1} extends to all $\varepsilon \in \mathbb{R}_{0}^{+}$%
. In fact, for any $\varepsilon \in \mathbb{R}_{0}^{+}$, $\Phi \in \mathcal{I%
}_{\mathfrak{m}_{0}}$, and parameters $u\in \mathbb{R}^{q}$ defined as in (%
\ref{function p(x)2}) for $q\doteq N+m_{-}+m_{+}$, we extend the function (%
\ref{function p(x)}) by introducing the additional parameter $\varepsilon $:%
\begin{equation}
p_{\varepsilon }\left( x_{-},x_{+}\right) \doteq F_{\varepsilon }\left(
x_{-};\left( x_{+},u\right) \right) \doteq \mathrm{P}_{\varepsilon }\left(
x_{-}+x_{+}\right) +\sum_{\kappa \in \left\{ -,+\right\} }\kappa
\sum_{n=1}^{m_{\kappa }}\gamma _{n,\kappa }x_{n,\kappa }^{2},\qquad x_{\pm
}\in \mathbb{R}^{m_{\pm }},  \label{function cata}
\end{equation}%
using again the notation of (\ref{dfgdfgddfgdfgd0})--(\ref{dfgdfgddfgdfgd})
to define the vector $x_{-}+x_{+}\in \mathbb{R}^{m_{-}+m_{+}}$. We then
obtain the following result:

\begin{lemma}
\label{lemma model1 copy(1)}\mbox{ }\newline
Fix $\varepsilon \in \mathbb{R}_{0}^{+}$, $\Phi \in \mathcal{I}_{\mathfrak{m}%
_{0}}$, and the parameter vector $u\in \mathbb{R}^{q}$ defined by (\ref%
{function p(x)2}) for $q\doteq N+m_{-}+m_{+}$. Under Assumption \ref%
{Assumption1},%
\begin{equation*}
\mathrm{P}_{\varepsilon }=\sup_{x_{-}\in \mathbb{R}^{m_{-}}}\inf_{x_{+}\in 
\mathbb{R}^{m_{+}}}p_{\varepsilon }\left( x_{-},x_{+}\right) =\sup_{x_{-}\in 
\mathbb{R}^{m_{-}}}\inf_{x_{+}\in \mathbb{R}^{m_{+}}}F_{\varepsilon }\left(
x_{-};\left( x_{+},u\right) \right)
\end{equation*}%
where the real-valued function $x_{n,\kappa }\mapsto p_{\varepsilon
}(x_{1,-},\ldots ,x_{m_{-},-},x_{1,+},\ldots ,x_{m_{-},+})$ is even with
respect to each coordinate $x_{n,\kappa }$ for all $\kappa \in \{-,+\}$ and $%
n\in \{1,\ldots ,m_{\kappa }\}$.
\end{lemma}

\begin{proof}
This assertion follows directly from the extension of Lemma \ref{lemma
model1} to all $\varepsilon \in \mathbb{R}_{0}^{+}$, owing to the fact that $%
\Phi \in \mathcal{I}_{\mathfrak{m}_{0}}$.\ 
\end{proof}

An explicit expression for the approximating pressures (\ref{eq pressure
pertubed2}) is, in general, no longer available a soon as $\varepsilon \neq
0 $ and $\Phi \neq 0$. As in Section \ref{Section model elem4}, we employ
cluster expansions \cite{Ueltschi} to enable the analysis of the critical
points of the min-max variational problem (\ref{eq pressure pertubed1}) via
catastrophe theory. In this setting, the parameter $\varepsilon $ is
required to be sufficiently small and the interaction $\Phi \in \mathcal{I}_{%
\mathfrak{m}_{0}}$ to have a sufficient short range. This brings us to the
following result:

\begin{theorem}[Analyticity of approximating pressures \protect\cite%
{Ueltschi}]
\label{theocluster copy(1)}\mbox{ }\newline
Let $\Phi \in \mathcal{W}_{1}^{\mathbb{R}}$, $m_{\pm },N\in \mathbb{N}$, $%
A_{1},\ldots ,A_{N}\in \mathcal{U}_{\{0\}}^{\mathbb{R}}\cap \mathcal{U}^{+}$%
, and $B_{1,\pm },\ldots ,B_{m_{\pm },\pm }\in \mathcal{U}_{\{0\}}\cap 
\mathcal{U}^{+}$. There exists $D_{0}\in \mathbb{R}^{+}$ such that, for any $%
D\in \lbrack D_{0},\infty )$, the mapping 
\begin{equation*}
(\vartheta _{1},\ldots ,\vartheta _{N},\gamma _{1,\pm },\ldots ,\gamma
_{m_{\pm },\pm },x_{\pm ,1},\ldots ,x_{\pm ,m_{\pm }},\varepsilon ,\beta
)\mapsto \mathrm{P}_{\varepsilon }\left( x_{-}+x_{+}\right) 
\end{equation*}%
defined by (\ref{eq pressure pertubed2}) is real analytic on the domain
where $\vartheta _{1},\ldots ,\vartheta _{N}\in \mathbb{R}$ and $\gamma
_{1,\pm },\ldots ,\gamma _{m_{\pm },\pm }\in \mathbb{R}^{+}$ are arbitrary
and $\varepsilon \in \mathbb{R}$, $\beta \in \mathbb{R}^{+}$ are such that%
\begin{equation}
\beta \left\vert \varepsilon \right\vert \sum_{\Lambda \in \mathcal{P}%
_{f},\;0\in \Lambda ,\;\left\vert \Lambda \right\vert >1}\left\Vert \Phi
_{\Lambda }\right\Vert _{\mathcal{U}}\mathrm{e}^{D\left\Vert \Lambda
\right\Vert }<1.  \label{condition analyticity}
\end{equation}%
$\Vert \Lambda \Vert $ denotes the cardinality of the smallest connected set 
$\mathcal{G}$ containing $\Lambda \subseteq \mathcal{G}$.
\end{theorem}

\begin{proof}
For $\varepsilon =0$, the assertion holds without restriction on the domain,
by direct computations using Equation (\ref{variational problem2}). For $%
\varepsilon \neq 0$, the claim follows immediately by applying Theorem \ref%
{Analyticity thm}.
\end{proof}

Consequently, one can choose $\varepsilon $ sufficiently small to control
the derivatives of the approximating pressure $\mathrm{P}_{\varepsilon
}(x_{-}+x_{+})$ with respect to the parameters up to any desired order $k$.
Note that the self-adjoint interaction $\Psi $ defined by (\ref{ddddd})
satisfies%
\begin{equation*}
\beta \left\vert \varepsilon \right\vert \sum_{\Lambda \in \mathcal{P}%
_{f},\;0\in \Lambda ,\;\left\vert \Lambda \right\vert >1}\left\Vert \Psi
_{\Lambda }\right\Vert _{\mathcal{U}}\mathrm{e}^{D\left\Vert \Lambda
\right\Vert }\leq 4\beta \left\vert \varepsilon \right\vert
\sum\limits_{z\in \mathfrak{L}\backslash \{0\}}\left\vert j\left( z\right)
\right\vert \mathrm{e}^{C\left\vert z\right\vert },
\end{equation*}%
which yields Inequality (\ref{condition analyticity}) whenever (\ref%
{conditions cluster}) holds.

\subsection{Phase Transitions and Catastrophe Theory\label{Section thm study
general}}

First-order phase transitions play a fundamental role in statistical
mechanics, as exemplified by the Ising model and phenomena such as
spontaneous symmetry breaking. While Pirogov-Sinai theory \cite%
{Pirogov-Sinai1,Pirogov-Sinai2,Sinai,Minlos} addresses classical lattice
systems with finitely many pure phases, this paper develops an alternative
framework based on catastrophe theory, applicable to continuous symmetry
breaking (in particular, the number of pure phases is generally infinite)
and mean-field models. Within this approach, the divergence of quantum
fluctuations serves as a universal signature of all first-order phase
transitions, yielding computable and universal critical exponents. This
mechanism was demonstrated on a pedagogical model in Section \ref{Example of
Mean-Field Models copy(1)}. Provided Assumptions \ref{Assumption1}--\ref%
{Assumption3} hold, all analyses in Section \ref{Example of Mean-Field
Models copy(1)} carry over to the general setting, by virtue of Lemmata \ref%
{lemma model1}--\ref{lemma model1 copy(1)} and Theorem \ref{theocluster
copy(1)}. Ultimately, this analysis follows from broad structural results,
including Lemmata \ref{splitting lemma} and \ref{Frobenius}, Proposition \ref%
{critical exponents}, and Theorems \ref{trasnvertheo}--\ref{theofin1bis} and %
\ref{th Hess cont conv}.

For example, as explained in Section \ref{Thm study} and illustrated in
Section \ref{Mean-field}, applying the coordinate transformation given by
Lemma \ref{splitting lemma} allows us to restrict our analysis of the
thermodynamic behavior solely to the variables $x_{-}\doteq (x_{-,1},\ldots
,x_{-,m_{-}})\in \mathbb{R}^{m_{-}}$ associated with mean-field attractions.
The bifurcation points of the function (\ref{function p(x)}) can then be
obtained by applying Theorem \ref{theofin1bis}, similar to Propositions \ref%
{theofin1 copy(6)} and \ref{theofin1 copy(5)}.

Furthermore, by Theorem \ref{theocluster copy(1)}, the infinite-volume
approximating pressure defines a smooth -- indeed, analytic -- function $%
\mathrm{P}_{\varepsilon }$ of the parameters, provided $\varepsilon $ is
chosen sufficiently small. Consequently, one can control the derivatives of $%
\mathrm{P}_{\varepsilon }$ up to any desired order $k$. The stability
condition expressed by Theorem \ref{trasnvertheo} allows us to recover the
original bifurcation points of the unperturbed pressure, in a manner similar
to Theorem \ref{theofin1-pertubed copy(2)} and Corollary \ref%
{theofin1-pertubed} for our pedagogical example.

The divergence of macroscopic fluctuations at all first-order phase
transitions can likewise be analyzed via Theorem \ref{theocluster copy(1)}
and Proposition \ref{critical exponents}, yielding results analogous to
Theorem \ref{theofin1-pertubed copy(1)}. This demonstrates the \emph{%
universality} of critical exponents: they do not depend on fine physical
details, but only on generic structural characteristics of the system.
Indeed, a result similar to Theorem \ref{theofin1-pertubed copy(1)} holds
for any algebraic interaction $\Phi \in \mathcal{I}_{\mathfrak{m}_{0}}$
satisfying Inequality (\ref{condition analyticity}).

All the preceding arguments can readily be formalized into precise
mathematical statements, as demonstrated in Section \ref{Example of
Mean-Field Models copy(1)}. We refrain from presenting these details here,
as they would introduce cumbersome notation and lengthy statements without
offering further insight or conceptual arguments beyond our introductory
example in Section \ref{Example of Mean-Field Models copy(1)}.

We conclude our discussion by noting that the phase diagram derived from
catastrophe theory refers a priori only to metastable phases, as catastrophe
theory yields strictly local results. To identify genuine equilibrium
(globally stable) phases, an additional global argument must be invoked,
such as the uniqueness of the critical point for the system under
consideration, as is done in Corollary \ref{theofin1 copy(8)}. This
naturally raises the question of the metastability of equilibrium states,
which can be explicitly characterized as functions of the parameters $%
(x_{\pm ,1},\ldots ,x_{\pm ,m_{\pm }})\in \mathbb{R}^{m_{\pm }}$ using \cite[%
Theorems 2.21 and 2.39]{BruPedra2}; see also Theorem \ref{theorem structure
of omega}. This topic is investigated further in the next section. In
particular, we demonstrate below that characterizing the metastability of
equilibrium states can be subtle, and we establish a definitive result only
for purely attractive mean-field models (Theorem \ref{Metastable states prop}%
), which nonetheless represents the main case of interest from the
perspective of catastrophe theory.

\section{Metastability of States in Translation-Invariant Models\label%
{Complementary Results}}

Our main results concern the stability of phase transitions under
perturbation using the catastrophe theory. Specifically, we focus on key
parameters represented by solutions to the min-max variational problem. A
natural question, however, is to understand the corresponding behavior of
equilibrium states, which encode all thermal correlation functions. A
precise and comprehensive characterization of these equilibrium states is
established in \cite{BruPedra2}, and in this section, we investigate their
structural stability under perturbations. This problem is far from trivial
and demands a refined mathematical framework, which we now introduce.

We consider a broad class of mean-field models extending \emph{well beyond}
the permutation%
%TCIMACRO{\TeXButton{\-}{\-}}%
%BeginExpansion
\-%
%EndExpansion
-invariant model (\ref{model unpertubed}). This generality serves two main
purposes. First, it allows us to demonstrate how our main results on the
(meta)stability of phase diagrams can be extended using the framework of 
\cite{BruPedra2}. Second, it shows that our results regarding the
metastability of equilibrium states under perturbation hold in high
generality in the absence of mean-field repulsions. We note that mean-field
attractions are particularly effective in inducing phase transitions,
encompassing, for instance, the pedagogical models (\ref{ssssdsdsdbis}) and (%
\ref{perturbed model}).

\subsection{States and Entropy Density}

For fermionic systems over cubic lattices, the state space is denoted by%
\begin{equation}
E\doteq \bigcap\limits_{A\in \mathcal{U}}\{\rho \in \mathcal{U}^{\ast }:\rho
(\mathfrak{1})=1,\;\rho (|A|^{2})\geq 0\}.  \label{set of states}
\end{equation}%
It is equal to the subset of all positive and normalized linear functionals
over $\mathcal{U}$, by \cite[Proposition 4.58]{BruPedra-textbook}. It is
convex, compact and metrizable in the weak$^{\ast }$ topology, because of
the separability of $\mathcal{U}$.

Various thermodynamic functions, such as the entropy density, may not be not
well defined for general states of $E$. To prevent this issue, we restrict
the thermodynamic framework to translation-invariant states, which form the
set%
\begin{equation}
E_{1}\doteq \bigcap\limits_{x\in \mathbb{Z}^{d},\text{ }A\in \mathcal{U}%
}\{\rho \in \mathcal{U}^{\ast }:\rho (\mathfrak{1})=1,\;\rho (|A|^{2})\geq
0,\;\rho =\rho \circ \alpha _{x}\}\subseteq E.
\label{periodic invariant states}
\end{equation}%
This set is again convex, compact and metrizable with respect to the weak$%
^{\ast }$ topology.

The subset $\mathcal{E}_{1}\equiv \mathcal{E}_{1}\left( E_{1}\right) $
denotes the (well-defined) set of extreme points of $E_{1}$, which are
usually called \emph{ergodic} states, because of \cite[Theorem 5.37]%
{BruPedra-textbook}. In particular, by the Krein-Milman theorem \cite[%
Proposition 7.334]{BruPedra-textbook}, $E_{1}$ is the weak$^{\ast }$-closure
of the convex hull of the (nonempty) set $\mathcal{E}_{1}$ of its extreme
points, which turns out to be a weak$^{\ast }$-dense ($G_{\delta }$) subset 
\cite[Theorem 6.1]{BruPedra-textbook}: 
\begin{equation}
E_{1}=\overline{\mathrm{co}}\left( \mathcal{E}_{1}\right) =\overline{%
\mathcal{E}_{1}},  \label{cov heull l perio}
\end{equation}%
where $\overline{\mathrm{co}}(K)$ denotes the weak$^{\ast }$-closed convex
hull of a set $K$. This is a remarkable property. $E_{1}$ is also a simplex
and, in fact, \emph{the} Poulsen simplex.

Entropy density is a functional defined on $E_{1}$. It plays an important
role in the thermodynamic properties of fermionic systems. It is defined as
a straightforward extension of the von Neumann entropy for matrix densities:
The von Neumann entropy of $\rho \in E$ inside a finite subset $\Lambda \in 
\mathcal{P}_{\mathrm{f}}$ is defined by%
\begin{equation*}
S_{\Lambda }\left( \rho \right) \doteq -\mathrm{Trace}\left( \mathrm{d}%
_{\rho _{\Lambda }}\ln \mathrm{d}_{\rho _{\Lambda }}\right) ,
\end{equation*}%
where $\mathrm{d}_{\rho _{\Lambda }}\in \mathcal{U}_{\Lambda }$ is the
(uniquely defined) density matrix representing the state $\rho _{\Lambda
}\doteq \rho |_{\mathcal{U}_{\Lambda }}$ on $\mathcal{U}_{\Lambda }$ via a
trace\footnote{%
For $\Lambda \in \mathcal{P}_{\mathrm{f}}$, the trace on the
finite-dimensional $C^{\ast }$-algebra $\mathcal{U}_{\Lambda }$ refers to
the standard trace in the fermionic Fock space representation. Indeed, $%
\mathcal{U}_{\Lambda }\equiv \mathrm{Mat}\left( 2^{2|\Lambda |},\mathbb{C}%
\right) $. See \cite[Section 5.3]{BruPedra-textbook} for further details.}: 
\begin{equation*}
\rho _{\Lambda }(\cdot )=\mathrm{Trace}\,\left( \;\cdot \;\mathrm{d}_{\rho
_{\Lambda }}\right) .
\end{equation*}%
Using the cubic boxes (\ref{eq:def lambda n}), we define the entropy density
functional $s:E_{1}\rightarrow \mathbb{R}_{0}^{+}$ to be its von Neumann
entropy per unit volume in the thermodynamic limit, that is, 
\begin{equation}
s\left( \rho \right) \doteq \lim\limits_{L\rightarrow \infty }\left\vert
\Lambda _{L}\right\vert ^{-1}S_{\Lambda _{L}}\left( \rho \right) ,\qquad
\rho \in E_{1}.  \label{entropy density}
\end{equation}%
By \cite[Theorem 5.20 and Lemma 6.7]{BruPedra-textbook}, the entropy density
functional $s$ is a (well-defined) affine, weak$^{\ast }$-upper
semicontinuous functional.

\subsection{Translation-Invariant Mean-field Models\label{Section MF1}}

Translation-invariant mean-field models are defined by a fixed algebraic
interaction (Section \ref{Algebraic Perturbation}) together with a signed
Borel measure of bounded variation on the unit sphere 
\begin{equation}
\mathbb{S}\doteq \left\{ \Phi \in \mathcal{W}_{1}:\left\Vert \Phi
\right\Vert _{\mathcal{W}_{1}}=1\right\}  \label{unit sphere}
\end{equation}%
of the (separable) Banach space $\mathcal{W}_{1}$ of short-range,
translation-invariant interactions. More precisely, we use $\mathcal{S}_{1}$
to denote the real Banach space of signed Borel measures of bounded
variation on $\mathbb{S}$, the norm of which is given by the total variation
of measures 
\begin{equation*}
\left\Vert \mathfrak{a}\right\Vert _{\mathcal{S}_{1}}\doteq \left\vert 
\mathfrak{a}\right\vert \left( \mathbb{S}\right) ,\qquad \mathfrak{a}\in 
\mathcal{S}_{1}.
\end{equation*}%
Then, the real and separable Banach space of translation-invariant,
mean-field -- or long-range -- models is%
\begin{equation}
\mathcal{M}_{1}\doteq \left\{ \mathfrak{m}\in \mathcal{W}_{1}^{\mathbb{R}%
}\times \mathcal{S}_{1}:\left\Vert \mathfrak{m}\right\Vert _{\mathcal{M}%
_{1}}<\infty \right\} ,  \label{def long range1}
\end{equation}%
the norm of which is defined by 
\begin{equation}
\left\Vert \mathfrak{m}\right\Vert _{\mathcal{M}_{1}}\doteq \left\Vert \Phi
\right\Vert _{\mathcal{W}_{1}}+\left\Vert \mathfrak{a}\right\Vert _{\mathcal{%
S}_{1}},\qquad \mathfrak{m}\doteq \left( \Phi ,\mathfrak{a}\right) \in 
\mathcal{M}_{1}.  \label{def long range2}
\end{equation}%
Note that $\mathcal{W}_{1}^{\mathbb{R}}$ and $\mathcal{S}_{1}$ can naturally
be seen as subspaces of $\mathcal{M}_{1}$, via the canonical identifications 
$\Phi \equiv \left( \Phi ,0\right) \in \mathcal{M}_{1}$ for $\Phi \in 
\mathcal{W}_{1}^{\mathbb{R}}$ and $\mathfrak{a}\equiv \left( 0,\mathfrak{a}%
\right) \in \mathcal{M}_{1}$ for $\mathfrak{a}\in \mathcal{S}_{1}$.

By the Hahn decomposition theorem, any signed measure $\mathfrak{a}$ of
bounded variation on the unit sphere $\mathbb{S}$ of the Banach space $%
\mathcal{W}_{1}$ admits a unique canonical representation $\mathfrak{a=a}%
_{+}-\mathfrak{a}_{-}$, where $\mathfrak{a}_{\pm }$ are two mutually
singular, positive finite measures vanishing on disjoint Borel sets,
respectively denoted by $\mathbb{S}_{\mp }\subseteq \mathbb{S}$. This is the
Jordan decomposition of the measure $\mathfrak{a}$, and its total variation
measure is given by $|\mathfrak{a}|=\mathfrak{a}_{+}+\mathfrak{a}_{-}$. In
this context, $\mathfrak{a}_{-}$ represents mean-field attractions, whereas $%
\mathfrak{a}_{+}$ accounts for mean-field repulsions. A mean-field model $%
\mathfrak{m}\doteq \left( \Phi ,\mathfrak{a}\right) \in \mathcal{M}_{1}$ is
said to be \emph{purely attractive} if and only if $\mathfrak{a}_{+}=0$, and 
\emph{purely repulsive} if and only if $\mathfrak{a}_{-}=0$.

Analogously to algebraic interactions (Section \ref{Algebraic Perturbation}%
), any mean-field model $\mathfrak{m}\doteq \left( \Phi ,\mathfrak{a}\right)
\in \mathcal{M}_{1}$ defines a family of local Hamiltonians by%
\begin{equation}
U_{\Lambda }^{\mathfrak{m}}\doteq U_{\Lambda }^{\Phi }+\frac{1}{\left\vert
\Lambda \right\vert }\int_{\mathbb{S}}\left\vert U_{\Lambda }^{\Psi
}\right\vert ^{2}\mathfrak{a}\left( \mathrm{d}\Psi \right) ,\qquad \Lambda
\in \mathcal{P}_{\mathrm{f}},  \label{equation long range energy}
\end{equation}%
where we recall that $|A|^{2}\doteq A^{\ast }A$ for any $A\in \mathcal{U}$
(see (\ref{carre de A})). Note that this definition extends (\ref{equation
fininte vol dynam0}) to all models in $\mathcal{M}_{1}\supseteq \mathcal{W}%
_{1}^{\mathbb{R}}$, since $U_{\Lambda }^{\left( \Phi ,0\right) }=U_{\Lambda
}^{\Phi }$ clearly holds for any self-adjoint interaction $\Phi \in \mathcal{%
W}_{1}^{\mathbb{R}}$.

\subsection{Thermodynamic Pressure and Free Energy Density\label{Section
Pressures Longrange}}

For a given inverse temperature $\beta \in \mathbb{R}^{+}$, the
infinite-volume pressure for mean-field models is, by definition, the
real-valued function $\mathrm{P}$ on the Banach space $\mathcal{M}_{1}$ (see
(\ref{def long range1})), defined by 
\begin{equation}
\mathfrak{m}\mapsto \mathrm{P}_{\mathfrak{m}}\doteq \underset{L\rightarrow
\infty }{\lim }\frac{1}{\beta |\Lambda _{L}|}\ln \mathrm{Trace}\left( 
\mathrm{e}^{-\beta U_{\Lambda _{L}}^{\mathfrak{m}}}\right) .
\label{pressure long range}
\end{equation}%
By \cite[Theorem 2.12]{BruPedra2}, it equals%
\begin{equation}
\mathrm{P}_{\mathfrak{m}}=-\inf f_{\mathfrak{m}}\left( E_{1}\right) \in 
\mathbb{R},\qquad \mathfrak{m}\in \mathcal{M}_{1}.
\label{BCS main theorem 1eq}
\end{equation}%
Here, for each model $\mathfrak{m}=(\Phi ,\mathfrak{\mathfrak{a}})\in 
\mathcal{M}_{1}$, the so-called free energy density $f_{\mathfrak{m}%
}:E_{1}\rightarrow \mathbb{R}$ is an affine (and possibly non-weak$^{\ast }$%
-lower semicontinuous) functional shown in \cite{BruPedra2} to be
well-defined by 
\begin{equation}
f_{\mathfrak{m}}\left( \rho \right) \doteq \rho \left( \mathfrak{e}_{\Phi
}\right) -\beta ^{-1}s\left( \rho \right) +\lim\limits_{L\rightarrow \infty }%
\frac{1}{\left\vert \Lambda _{L}\right\vert }\int_{\mathbb{S}}\rho \left(
\left\vert U_{\Lambda _{L}}^{\Psi }\right\vert ^{2}\right) \mathfrak{a}%
\left( \mathrm{d}\Psi \right) ,\text{\qquad }\rho \in E_{1},  \label{sdsds}
\end{equation}%
where $s$ is the entropy density functional (\ref{entropy density}), while 
\begin{equation}
\mathfrak{e}_{\Phi }\doteq \sum\limits_{\mathcal{Z}\in \mathcal{P}_{\mathrm{f%
}},\;\mathcal{Z}\ni 0}\frac{\Phi _{\mathcal{Z}}}{\left\vert \mathcal{Z}%
\right\vert }\in \mathcal{U}^{+},\text{\qquad }\Phi \in \mathcal{W}_{1}.
\label{eq:enpersite}
\end{equation}%
For ergodic states, the free energy density (\ref{sdsds}) takes the simple
form%
\begin{equation}
f_{\mathfrak{m}}\left( \rho \right) =\rho \left( \mathfrak{e}_{\Phi }\right)
-\beta ^{-1}s\left( \rho \right) +\int_{\mathbb{S}}\left\vert \rho \left( 
\mathfrak{e}_{\Psi }\right) \right\vert ^{2}\mathfrak{a}\left( \mathrm{d}%
\Psi \right) ,\text{\qquad }\rho \in \mathcal{E}_{1}\varsubsetneq E_{1}.
\label{Free-energy density long range}
\end{equation}

\subsection{Equilibrium States\label{Section Pressures Longrange copy(1)}}

In a finite region $\Lambda \in \mathcal{P}_{\mathrm{f}}$, the equilibrium
states of mean-field models are given by the standard Gibbs states
associated with the corresponding local Hamiltonian (\ref{equation long
range energy}). It is well known that these Gibbs states are the unique
minimizers of the finite-volume free energy density (see, e.g., \cite[%
Proposition 3.13 and Definition 5.19]{BruPedra-textbook}). Minimizing this
finite-volume free energy density yields a quantity that, up to a minus
sign, corresponds to the finite-volume grand-canonical pressure.

In the thermodynamic limit, \cite{BruPedra2} establishes the analogous
variational principle for all (possibly mean-field) models, provided the
minimization is performed over translation-invariant states; see Equation (%
\ref{BCS main theorem 1eq}). Therefore, for any fixed translation-invariant
mean-field model $\mathfrak{m}\in \mathcal{M}_{1}$ at inverse temperature $%
\beta \in \mathbb{R}^{+}$, the set of (generalized) equilibrium states is
defined\footnote{%
Since the weak$^{\ast }$-topology on $E_{1}$ is metrizable, it suffices to
consider sequences rather than general nets. Recall also that $E_{1}$ is weak%
$^{\ast }$-compact.} by 
\begin{equation}
\mathit{\Omega }_{\mathfrak{m}}\doteq \left\{ \omega \in E_{1}:\exists
\{\rho _{n}\}_{n=1}^{\infty }\subseteq E_{1}\mathrm{\ }\text{weak}^{\ast }%
\text{ converging to}\ \omega \text{ such\ that\ }\underset{n\rightarrow
\infty }{\lim }f_{\mathfrak{m}}(\rho _{n})=\inf \,f_{\mathfrak{m}%
}(E_{1})\right\} .  \label{definition equilibirum state}
\end{equation}%
By \cite[Lemma 2.16]{BruPedra2}, the set $\mathit{\Omega }_{\mathfrak{m}}$
is always nonempty, convex, and weak$^{\ast }$ compact.

If $\mathfrak{a=}-\mathfrak{a}_{-}$, i.e., $\mathfrak{a}_{+}=0$, then $f_{%
\mathfrak{m}}$ becomes weak$^{\ast }$-lower semicontinuous (see the
discussion following \cite[Lemma 2.8]{BruPedra2}), and $\mathit{\Omega }_{%
\mathfrak{m}}\subseteq E_{1}$\ coincides with the set of all minimizers of
the free energy density functional $f_{\mathfrak{m}}$ over $E_{1}$: 
\begin{equation*}
\mathit{\Omega }_{\mathfrak{m}}=\left\{ \omega \in E_{1}:f_{\mathfrak{m}%
}(\omega )=\inf \,f_{\mathfrak{m}}(E_{1})\right\} .
\end{equation*}%
In this case, $\mathit{\Omega }_{\mathfrak{m}}$ is moreover a (nonempty) weak%
$^{\ast }$-closed face\footnote{%
A face $F$ of a convex set $K$ is a subset of $K$ with the property that, if 
$\rho =\lambda _{1}\rho _{1}+\cdots +\lambda _{n}\rho _{n}\in F$ with $\rho
_{1},\ldots ,\rho _{n}\in K$, $\lambda _{1},\ldots ,\lambda _{n}\in (0,1)$
and $\lambda _{1}+\cdots +\lambda _{n}=1$, then $\rho _{1},\ldots ,\rho
_{n}\in F$.} of $E_{1}$, by the affinity and weak$^{\ast }$-lower
semicontinuity of $f_{\mathfrak{m}}$. (These observations generally fail if $%
\mathfrak{a}_{+}\neq 0$.)

\subsection{Self-Consistency of Equilibrium States\label{Section effective
theories}}

The pressure (\ref{pressure long range}) admits a natural interpretation as
a two-player zero-sum game. Indeed, for any $\mathfrak{m}=(\Phi ,\mathfrak{%
\mathfrak{a}})\in \mathcal{M}_{1}$ and every function $c=(c_{\Psi })_{\Psi
\in \mathbb{S}}\in L^{2}(\mathbb{S};\mathbb{C};|\mathfrak{\mathfrak{a}}|)$,
we define an approximating (self-adjoint, short-range) interaction by 
\begin{equation}
\Phi _{\mathfrak{m}}(c)\doteq \Phi +2\int_{\mathbb{S}}\mathrm{Re}\left\{ 
\overline{c_{\Psi }}\Psi \right\} \mathfrak{a}\left( \mathrm{d}\Psi \right)
\in \mathcal{W}_{1}^{\mathbb{R}}.  \label{approx interaction}
\end{equation}%
The integral in this equation, which defines a self-adjoint interaction,
i.e., an element of the space $\mathcal{W}_{1}^{\mathbb{R}}$, has to be
understood as follows\footnote{%
The integral in the definiens is well-defined because, for each $\Lambda \in 
\mathcal{P}_{\mathrm{f}}$, the integrand is an absolutely integrable
(measurable) function taking values in a finite-dimensional normed space,
which is $\mathcal{U}_{\Lambda }$.}: 
\begin{equation}
\left( \int_{\mathbb{S}}\mathrm{Re}\left\{ \overline{c_{\Psi }}\Psi \right\} 
\mathfrak{a}\left( \mathrm{d}\Psi \right) \right) _{\Lambda }\doteq \int_{%
\mathbb{S}}\mathrm{Re}\left\{ \overline{c_{\Psi }}\Psi _{\Lambda }\right\} 
\mathfrak{a}\left( \mathrm{d}\Psi \right) ,\qquad \Lambda \in \mathcal{P}_{%
\mathrm{f}}.  \label{def integral approx interaction}
\end{equation}%
By Equation (\ref{equation fininte vol dynam0}), the local Hamiltonians
associated with $\Phi _{\mathfrak{m}}(c)$ equal%
\begin{equation}
U_{\Lambda }^{\Phi _{\mathfrak{m}}(c)}=U_{\Lambda }^{\Phi }+\int_{\mathbb{S}%
}2\mathrm{Re}\left\{ \overline{c_{\Psi }}U_{\Lambda }^{\Psi }\right\} 
\mathfrak{a}\left( \mathrm{d}\Psi \right) ,\qquad \Lambda \in \mathcal{P}_{%
\mathrm{f}}.  \label{approx hamil}
\end{equation}%
By Equation (\ref{BCS main theorem 1eq}), its thermodynamic pressure is 
\begin{equation}
\mathrm{P}_{\Phi _{\mathfrak{m}}(c)}=-\inf f_{\Phi _{\mathfrak{m}}(c)}\left(
E_{1}\right) ,\qquad c\in L^{2}(\mathbb{S};\mathbb{C};|\mathfrak{\mathfrak{a}%
}|),  \label{variational problem approx}
\end{equation}%
where, for any translation-invariant state $\rho \in E_{1}$,%
\begin{equation}
f_{\Phi _{\mathfrak{m}}(c)}(\rho )=\rho \left( \mathfrak{e}_{\Phi }\right)
-\beta ^{-1}s\left( \rho \right) +\int_{\mathbb{S}}2\mathrm{Re}\left\{ 
\overline{c_{\Psi }}e_{\Psi }(\rho )\right\} \mathfrak{a}\left( \mathrm{d}%
\Psi \right) .  \label{variational problem approx2}
\end{equation}%
See Equation (\ref{sdsds}) restricted to short-range, self-adjoint
interactions in $\mathcal{W}_{1}^{\mathbb{R}}$.

Using two Hilbert spaces\footnote{%
We canonically have the identification $L^{2}(\mathbb{S};\mathbb{C};|%
\mathfrak{a}|)=L_{+}^{2}(\mathbb{S};\mathbb{C})\oplus L_{-}^{2}(\mathbb{S};%
\mathbb{C})$.}%
\begin{equation}
L_{\pm }^{2}(\mathbb{S};\mathbb{C})\doteq L^{2}(\mathbb{S};\mathbb{C};%
\mathfrak{a}_{\pm }),  \label{definition of positive-negative L2 space}
\end{equation}%
corresponding respectively to the repulsive and attractive components, $%
\mathfrak{a}_{+}$ and $\mathfrak{a}_{-}$, of any mean-field model $\mathfrak{%
m}=(\Phi ,\mathfrak{\mathfrak{a}})\in \mathcal{M}_{1}$, we employ the
approximating free energy density functional $\mathfrak{f}_{\mathfrak{m}}$
from $L_{-}^{2}(\mathbb{S};\mathbb{C})\times L_{+}^{2}(\mathbb{S};\mathbb{C}%
) $ to $\mathbb{R}$ defined by 
\begin{equation}
\mathfrak{f}_{\mathfrak{m}}\left( c_{-},c_{+}\right) \doteq -\left\Vert
c_{+}\right\Vert _{2}^{2}+\left\Vert c_{-}\right\Vert _{2}^{2}-\mathrm{P}%
_{\Phi _{\mathfrak{m}}\left( c_{-}+c_{+}\right) },\qquad c_{\pm }\in L_{\pm
}^{2}(\mathbb{S};\mathbb{C}).
\label{approximating free energy density functional}
\end{equation}%
By \cite[Theorem 2.36]{BruPedra2}, the pressure (\ref{pressure long range})
associated with any mean-field model $\mathfrak{m}\in \mathcal{M}_{1}$ is
equal to 
\begin{equation}
\mathrm{P}_{\mathfrak{m}}=-\inf_{c_{-}\in L_{-}^{2}(\mathbb{S};\mathbb{C}%
)}\sup_{c_{+}\in L_{+}^{2}(\mathbb{S};\mathbb{C})}\mathfrak{f}_{\mathfrak{m}%
}\left( c_{-},c_{+}\right) .  \label{pressures}
\end{equation}%
Compared to the pressure $\mathrm{P}_{\mathfrak{m}}$ of mean-field models $%
\mathfrak{m}\in \mathcal{M}_{1}$, note that $\mathrm{P}_{\Phi _{\mathfrak{m}%
}(c)}$ is, in principle, easier to analyze because it arises from a
short-range interaction $\Phi _{\mathfrak{m}}(c)\in \mathcal{W}_{1}^{\mathbb{%
R}}$. In many cases relevant to condensed matter physics, $\mathrm{P}_{\Phi
_{\mathfrak{m}}(c)}$ is even explicitly known or given by convergent
perturbative expansions around a simple (unperturbed) system, as
demonstrated in this paper. For examples, see Equations (\ref{P0-simple2})--(%
\ref{P0-simple4}), (\ref{Pression varit eps})--(\ref{F eps}) and (\ref%
{ssdsdsdsd}) for the pedagogical example explained in Section \ref{Example
of Mean-Field Models copy(1)} as well as (\ref{variational problem1})--(\ref%
{variational problem3}) and (\ref{eq pressure pertubed1})--(\ref{eq pressure
pertubed3}) for the more general class of models presented in\ Section \ref%
{Example of Mean-Field Models}.

Equation (\ref{pressures}) shows that the pressure (\ref{pressure long range}%
) can be viewed as a two-player zero-sum game, termed the \emph{%
thermodynamic game} in \cite{BruPedra2}. We refer the reader to \cite[%
Section 2.7]{BruPedra2} for further details. Equilibrium states can also be
characterized via this thermodymamic game.

To explain this, observe first that the supremum and infimum in the
variational problem in the variational problem (\ref{pressures}) are
attained, i.e., they are a maximum and a minimum, respectively. For any
mean-field model $\mathfrak{m}\in \mathcal{M}_{1}$, the set 
\begin{equation}
\mathcal{C}_{\mathfrak{m}}\doteq \left\{ d_{-}\in L_{-}^{2}(\mathbb{S};%
\mathbb{C}):\max_{c_{+}\in L_{+}^{2}(\mathbb{S};\mathbb{C})}\mathfrak{f}_{%
\mathfrak{m}}\left( d_{-},c_{+}\right) =-\mathrm{P}_{\mathfrak{m}}\right\}
\label{eq conserve strategy}
\end{equation}%
is nonempty, norm-bounded and weakly compact, thanks to \cite[Lemma 8.4]%
{BruPedra2}. In \cite[Lemma 8.3 ($\sharp $)]{BruPedra2} it is proven that
when $\mathfrak{a}_{+}\neq 0$, for every function $c_{-}\in L_{-}^{2}(%
\mathbb{S};\mathbb{C})$, the set 
\begin{equation}
\left\{ d_{+}\in L_{+}^{2}(\mathbb{S};\mathbb{C}):\max_{c_{+}\in L_{+}^{2}(%
\mathbb{S};\mathbb{C})}\mathfrak{f}_{\mathfrak{m}}\left( c_{-},c_{+}\right) =%
\mathfrak{f}_{\mathfrak{m}}\left( c_{-},d_{+}\right) \right\}
\label{eq conserve strategybis}
\end{equation}%
contains exactly one element, denoted by $\mathrm{r}_{+}(c_{-})$. This is,
in fact, a consequence of \cite[Lemma 8.1 ($+$)]{BruPedra2}, which, among
other things, asserts the following:

\begin{lemma}
\label{lemma concave strict}\mbox{ }\newline
For any $\mathfrak{m}=(\Phi ,\mathfrak{\mathfrak{a}})\in \mathcal{M}_{1}$
with $\mathfrak{a}_{+}\neq 0$ and every fixed $c_{-}\in L_{-}^{2}(\mathbb{S};%
\mathbb{C})$, the functional $c_{+}\mapsto \mathfrak{f}_{\mathfrak{m}%
}(c_{-},c_{+})$ defined on $L_{+}^{2}(\mathbb{S};\mathbb{C})$ is strictly
concave.
\end{lemma}

By \cite[Lemma 8.8]{BruPedra2}, if $\mathfrak{a}_{+}\neq 0$ then the mapping%
\begin{equation}
\mathrm{r}_{+}:c_{-}\mapsto \mathrm{r}_{+}\left( c_{-}\right)
\label{thermodyn decision rule}
\end{equation}%
defines a continuous functional from $L_{-}^{2}(\mathbb{S};\mathbb{C})$ to $%
L_{+}^{2}(\mathbb{S};\mathbb{C})$, where $L_{-}^{2}(\mathbb{S};\mathbb{C})$
is endowed with the weak topology and $L_{+}^{2}(\mathbb{S};\mathbb{C})$
with the norm topology. In the special case of purely attractive mean-field
models (where $\mathfrak{a}_{+}=0$), $\mathfrak{f}_{\mathfrak{m}}$ is
independent of $c_{+}$ and one trivially has $\mathrm{r}_{+}=0$, since $%
L_{+}^{2}(\mathbb{S};\mathbb{C})=\{0\}$. Then, for every pair of functions $%
c_{\pm }\in L_{\pm }^{2}(\mathbb{S};\mathbb{C})$, we define the (possibly
empty) sets 
\begin{equation}
\mathit{\Omega }_{\mathfrak{m}}\left( c_{-},c_{+}\right) \doteq \left\{
\omega \in \mathit{\Omega }_{\Phi _{\mathfrak{m}}(c_{+}+c_{-})}:e_{(\cdot
)}\left( \omega \right) =c_{+}+c_{-}\quad \left\vert \mathfrak{a}\right\vert 
\text{--a.e.}\right\} \subseteq E_{1},  \label{subset of a face}
\end{equation}%
where, for any fixed translation-invariant state $\rho \in E_{1}$, the
continuous and bounded mapping $e_{(\cdot )}\left( \rho \right) :\mathbb{%
S\rightarrow C}$ is defined from (\ref{eq:enpersite}) by%
\begin{equation}
e_{\Psi }\left( \rho \right) \doteq \rho \left( \mathfrak{e}_{\Psi }\right)
,\qquad \Psi \in \mathbb{S}.  \label{ssssssssssssssssssss}
\end{equation}%
Note that $\mathit{\Omega }_{\Phi _{\mathfrak{m}}(c)}$ are (nonempty) weak$%
^{\ast }$-closed faces of $E_{1}$. The condition restricting the equilibrium
states in $\mathit{\Omega }_{\Phi _{\mathfrak{m}}(c)}$ is a (static)
self-consistency condition for (generalized) equilibrium states,
corresponding, in a sense, to Euler-Lagrange equations for the variational
problem defining the thermodynamic game. More precisely, according to \cite[%
Theorems 2.21 and 2.39]{BruPedra2}, the following statements hold:

\begin{theorem}[Self-consistency of equilibrium states]
\label{theorem structure of omega}\mbox{ }\newline
Let $\mathfrak{m}\in \mathcal{M}_{1}$ be any mean-field model. \newline
\emph{(i)} 
\begin{equation*}
\mathit{\Omega }_{\mathfrak{m}}=\overline{\mathrm{co}}\left( \underset{%
d_{-}\in \mathcal{C}_{\mathfrak{m}}}{\cup }\mathit{\Omega }_{\mathfrak{m}%
}\left( d_{-},\mathrm{r}_{+}(d_{-})\right) \right) .
\end{equation*}%
\emph{(ii)} The set $\mathcal{E}(\mathit{\Omega }_{\mathfrak{m}})$ of
extreme points of the weak$^{\ast }$-compact convex set $\mathit{\Omega }_{%
\mathfrak{m}}$ is contained in the union of the sets%
\begin{equation*}
\mathcal{E}\left( \mathit{\Omega }_{\mathfrak{m}}\left( d_{-},\mathrm{r}%
_{+}(d_{-})\right) \right) \text{ },\qquad d_{-}\in \mathcal{C}_{\mathfrak{m}%
}\text{ },
\end{equation*}%
of all extreme points of $\mathit{\Omega }_{\mathfrak{m}}\left( d_{-},%
\mathrm{r}_{+}(d_{-})\right) $ for $d_{-}\in \mathcal{C}_{\mathfrak{m}}$,
which are nonempty, convex, mutually disjoint, weak$^{\ast }$-closed subsets
of $E_{1}$.
\end{theorem}

\subsection{Ergodic Metastable States\label{Section Pressures Longrange2}}

We are now in a position to study the metastability of equilibrium states in
the presence of perturbations. Since the free energy density functional is
affine, studying the metastability of general equilibrium states is
uninformative, as it fails in general. On the other hand, it is highly
relevant to focus on the dense subset of ergodic states (cf. (\ref{cov heull
l perio})). This leads us to the notion of local equilibrium states or \emph{%
metastable} states:

\begin{definition}[Metastable states]
\mbox{ }\newline
Let $\mathfrak{m}\in \mathcal{M}_{1}$ be a mean-field model. Any ergodic
state that is a weak$^{\ast }$-local minimum of the restriction $f_{%
\mathfrak{m}}|_{\mathcal{E}_{1}}$ of the free energy density functional $f_{%
\mathfrak{m}}$ is called an (\textit{ergodic) metastable state} of $%
\mathfrak{m}$.
\end{definition}

Again, this notion is trivial on the full space $E_{1}$ of
translation-invariant states. Indeed, by convexity of $f_{\mathfrak{m}}$,
there are no weak$^{\ast }$-local minima of the free energy density
functional $f_{\mathfrak{m}}$ outside the set of its global minima. However,
this no longer holds when restricting attention to the subset $\mathcal{E}%
_{1}$ of extreme (ergodic) states in $E_{1}$. Note from (\ref{cov heull l
perio}) that $\mathcal{E}_{1}$ is a weak$^{\ast }$-dense ($G_{\delta }$)
subset of $E_{1}$. Furthermore, any non-dissipative dynamics -- namely, any $%
\ast $-automorphism group -- preserves the ergodicity of every initial state
in $\mathcal{E}_{1}$, rendering this notion physically relevant.

If $\mathfrak{a=}-\mathfrak{a}_{-}$ (i.e., $\mathfrak{a}_{+}=0$), we can
compute metastable states via approximating interactions (\ref{approx
interaction}), similar to Theorem \ref{theorem structure of omega} for
global minima (i.e., equilibrium states):

\begin{theorem}[Metastable states for purely attractive mean-field models]
\label{Metastable states prop}\mbox{ }\newline
Let $\mathfrak{m}=(\Phi ,\mathfrak{a})$ be a purely attractive mean-field
model, with $\mathfrak{a=-a}_{-}\neq 0$. Assume that $d\in L^{2}(\mathbb{S},%
\mathbb{C},\mathfrak{a})$ is a local minimum of the approximating free
energy density functional $\mathfrak{f}_{\mathfrak{m}}$ in the norm
topology. Then, $\mathcal{E}_{1}\cap \mathit{\Omega }_{\Phi (d)}$ is a set
of metastable states.
\end{theorem}

\begin{proof}
Fix all conditions of the theorem. We prove the result in several
steps:\medskip

\noindent \underline{Step 1:} By using (\ref{variational problem approx})--(%
\ref{variational problem approx2}) and (\ref{approximating free energy
density functional}) for the purely attractive long-range model $\mathfrak{m}%
=(\Phi ,\mathfrak{a})$, we find that, for any function $c\in L_{-}^{2}(%
\mathbb{S};\mathbb{C})$,%
\begin{eqnarray}
\mathfrak{f}_{\mathfrak{m}}\left( c\right) &\doteq &\left\Vert c\right\Vert
_{2}^{2}+\inf_{\rho \in E_{1}}\left\{ \rho \left( \mathfrak{e}_{\Phi
}\right) -\beta ^{-1}s(\rho )-\int_{\mathbb{S}}2\mathrm{Re}\left\{ \overline{%
c_{\Psi }}\rho \left( \mathfrak{e}_{\Psi }\right) \right\} \mathfrak{a}%
_{-}\left( \mathrm{d}\Psi \right) \right\}  \notag \\
&=&\inf_{\rho \in E_{1}}\left\{ \rho \left( \mathfrak{e}_{\Phi }\right)
-\beta ^{-1}s(\rho )-\int_{\mathbb{S}}\left\vert \rho \left( \mathfrak{e}%
_{\Psi }\right) \right\vert ^{2}\mathfrak{a}_{-}\left( \mathrm{d}\Psi
\right) +\int_{\mathbb{S}}\left\vert \rho \left( \mathfrak{e}_{\Psi }\right)
-c\right\vert ^{2}\mathfrak{a}_{-}\left( \mathrm{d}\Psi \right) \right\} .
\label{eq sup-density1}
\end{eqnarray}%
Let $B_{\varepsilon }(d)\subseteq L^{2}(\mathbb{S},\mathbb{C},\mathfrak{a})$
be the ball of radius $\varepsilon \in \mathbb{R}^{+}$ centered at the local
minimum $d\in L^{2}(\mathbb{S},\mathbb{C},\mathfrak{a})$, where the
parameter $\varepsilon $ is taken such that $d$ minimizes $\mathfrak{f}_{%
\mathfrak{m}}$ on $B_{\varepsilon }(d)$: 
\begin{equation}
\mathfrak{f}_{\mathfrak{m}}\left( d\right) =\inf_{c\in B_{\varepsilon
}\left( d\right) }\mathfrak{f}_{\mathfrak{m}}\left( c\right) .
\label{eq sup-density2}
\end{equation}%
Let $\omega _{d}\in \mathit{\Omega }_{\Phi (d)}$, i.e., a minimizer of the
variational problem (\ref{eq sup-density1}) for $c=d\in L_{-}^{2}(\mathbb{S};%
\mathbb{C})$. By (\ref{eq sup-density1})--(\ref{eq sup-density2}), it
follows that 
\begin{eqnarray*}
\mathfrak{f}_{\mathfrak{m}}\left( d\right) &=&\omega _{d}\left( \mathfrak{e}%
_{\Phi }\right) -\beta ^{-1}s(\omega _{d})-\int_{\mathbb{S}}\left\vert
\omega _{d}\left( \mathfrak{e}_{\Psi }\right) \right\vert ^{2}\mathfrak{a}%
_{-}\left( \mathrm{d}\Psi \right) +\int_{\mathbb{S}}\left\vert \omega
_{d}\left( \mathfrak{e}_{\Psi }\right) -d\right\vert ^{2}\mathfrak{a}%
_{-}\left( \mathrm{d}\Psi \right) \\
&=&\inf_{c\in B_{\varepsilon }\left( d\right) }\inf_{\rho \in E_{1}}\left\{
\rho \left( \mathfrak{e}_{\Phi }\right) -\beta ^{-1}s(\rho )-\int_{\mathbb{S}%
}\left\vert \rho \left( \mathfrak{e}_{\Psi }\right) \right\vert ^{2}%
\mathfrak{a}_{-}\left( \mathrm{d}\Psi \right) +\int_{\mathbb{S}}\left\vert
\rho \left( \mathfrak{e}_{\Psi }\right) -c\right\vert ^{2}\mathfrak{a}%
_{-}\left( \mathrm{d}\Psi \right) \right\} \\
&=&\inf_{\rho \in E_{1}}\inf_{c\in B_{\varepsilon }\left( d\right) }\left\{
\rho \left( \mathfrak{e}_{\Phi }\right) -\beta ^{-1}s(\rho )-\int_{\mathbb{S}%
}\left\vert \rho \left( \mathfrak{e}_{\Psi }\right) \right\vert ^{2}%
\mathfrak{a}_{-}\left( \mathrm{d}\Psi \right) +\int_{\mathbb{S}}\left\vert
\rho \left( \mathfrak{e}_{\Psi }\right) -c\right\vert ^{2}\mathfrak{a}%
_{-}\left( \mathrm{d}\Psi \right) \right\} \\
&\leq &\inf_{c\in B_{\varepsilon }\left( d\right) }\left\{ \omega _{d}\left( 
\mathfrak{e}_{\Phi }\right) -\beta ^{-1}s(\omega _{d})-\int_{\mathbb{S}%
}\left\vert \omega _{d}\left( \mathfrak{e}_{\Psi }\right) \right\vert ^{2}%
\mathfrak{a}_{-}\left( \mathrm{d}\Psi \right) +\int_{\mathbb{S}}\left\vert
\omega _{d}\left( \mathfrak{e}_{\Psi }\right) -c\right\vert ^{2}\mathfrak{a}%
_{-}\left( \mathrm{d}\Psi \right) \right\} \\
&=&\omega _{d}\left( \mathfrak{e}_{\Phi }\right) -\beta ^{-1}s(\omega
_{d})-\int_{\mathbb{S}}\left\vert \omega _{d}\left( \mathfrak{e}_{\Psi
}\right) \right\vert ^{2}\mathfrak{a}_{-}\left( \mathrm{d}\Psi \right) .
\end{eqnarray*}%
We thus arrive at the identity 
\begin{equation}
e_{(\cdot )}\left( \omega _{d}\right) =d\qquad \left\vert \mathfrak{a}%
\right\vert \text{--a.e.}  \label{eq sup2}
\end{equation}%
(We can also assume without loss of generality that $e_{(\cdot )}\left(
\omega _{d}\right) =d$.) \medskip

\noindent \underline{Step 2:} Recall that $\mathit{\Omega }_{\Phi (d)}$ is a
face of $E_{1}$, and therefore $\mathcal{E}_{1}\cap \mathit{\Omega }_{\Phi
(d)}\neq \emptyset $. Take $\omega _{d}\in \mathcal{E}_{1}\cap \mathit{%
\Omega }_{\Phi (d)}$. Then, by combining (\ref{Free-energy density long
range}) with (\ref{eq sup-density1}) and (\ref{eq sup2}), we deduce that,
for any ergodic state $\rho \in \mathcal{E}_{1}$ and any function $c\in
B_{\varepsilon }(d)$,%
\begin{eqnarray*}
f_{\mathfrak{m}}\left( \rho \right) &=&\rho \left( \mathfrak{e}_{\Phi
}\right) -\beta ^{-1}s(\rho )-\int_{\mathbb{S}}\left\vert \rho \left( 
\mathfrak{e}_{\Psi }\right) \right\vert ^{2}\mathfrak{a}_{-}\left( \mathrm{d}%
\Psi \right) \\
&\geq &\rho \left( \mathfrak{e}_{\Phi }\right) -\beta ^{-1}s(\rho )-\int_{%
\mathbb{S}}\left\vert \rho \left( \mathfrak{e}_{\Psi }\right) \right\vert
^{2}\mathfrak{a}_{-}\left( \mathrm{d}\Psi \right) -\int_{\mathbb{S}%
}\left\vert \rho \left( \mathfrak{e}_{\Psi }\right) -c_{\Psi }\right\vert
^{2}\mathfrak{a}_{-}\left( \mathrm{d}\Psi \right) \\
&\geq &f_{\mathfrak{m}}\left( \omega _{d}\right) -\int_{\mathbb{S}%
}\left\vert \rho \left( \mathfrak{e}_{\Psi }\right) -c_{\Psi }\right\vert
^{2}\mathfrak{a}_{-}\left( \mathrm{d}\Psi \right) .
\end{eqnarray*}%
Hence, it suffices to show the existence of a weak$^{\ast }$-neighborhood $%
V=V\cap \mathcal{E}_{1}$ of $\omega _{d}$ in $\mathcal{E}_{1}$ such that $%
(\rho (\mathfrak{e}_{\Psi }))_{\Psi \in \mathbb{S}}\in B_{\varepsilon }(d)$
for all $\rho \in V$, in order to obtain that 
\begin{equation}
f_{\mathfrak{m}}\left( \rho \right) \geq f_{\mathfrak{m}}\left( \omega
_{d}\right) ,\qquad \rho \in V.  \label{final statement}
\end{equation}%
This is established in the next step. \medskip

\noindent \underline{Step 3:} Recall that any finite Borel measure on a
Polish space is regular; see, e.g., \cite[26.2 Lemma]{Bauer}. By assumption, 
$\mathfrak{a=-a}_{-}\neq 0$ and the Borel measure $\mathfrak{a}_{-}$ is
finite and supported on the unit sphere $\mathbb{S}$ of the Banach space $%
\mathcal{W}_{1}$. Since $\mathcal{W}_{1}$ is separable, it is a Polish
space. Consequently, $\mathfrak{a}_{-}$ is regular, and in particular, inner
regular. So, for a given parameter $\varepsilon \in \mathbb{R}^{+}$
satisfying (\ref{eq sup-density2}), let $\mathcal{K}\subseteq \mathbb{S}$ be
a compact set such that $\mathfrak{a}_{-}(\mathbb{S}\backslash \mathcal{K}%
)<\varepsilon /8$. We now cover $\mathcal{K}$ by open sets%
\begin{equation}
\mathcal{O}_{\Psi }\doteq \left\{ \Phi \in \mathcal{K}:\left\Vert \Phi -\Psi
\right\Vert _{\mathcal{W}_{1}}<\frac{1}{3}\sqrt{\frac{\varepsilon }{2%
\mathfrak{a}_{-}\left( \mathbb{S}\right) }}\right\} ,\qquad \Psi \in 
\mathcal{W}_{1}.  \label{compact cover0}
\end{equation}%
Since $\mathcal{K}$ is compact, there exists a finite family $\{\Psi
_{1},\dots ,\Psi _{N}\}$ of short-range interactions ($N\in \mathbb{N}$)
such that 
\begin{equation}
\mathcal{K}\subseteq \bigcup_{i=1}^{N}\mathcal{O}_{\Psi _{i}}.
\label{compact cover}
\end{equation}%
Now, we define the weak$^{\ast }$-neighborhood $V=V\cap \mathcal{E}_{1}$ of $%
\omega _{d}$ in $\mathcal{E}_{1}$ by 
\begin{equation}
V\doteq \left\{ \rho \in \mathcal{E}_{1}:\forall i\in \left\{ 1,\dots
,N\right\} ,\quad \left\vert \rho \left( \mathfrak{e}_{\Psi _{i}}\right)
-\omega _{d}\left( \mathfrak{e}_{\Psi _{i}}\right) \right\vert <\frac{1}{3}%
\sqrt{\frac{\varepsilon }{2\mathfrak{a}_{-}\left( \mathbb{S}\right) }}%
\right\} .  \label{compact cover1}
\end{equation}%
For any short-range interaction $\Psi \in \mathcal{K}$, by (\ref{compact
cover}) there is $i\in \left\{ 1,\dots ,N\right\} $ such that $\Psi \in 
\mathcal{O}_{\Psi _{i}}$. Since for any $\Phi _{1},\Phi _{2}\in \mathcal{W}%
_{1}$ we have 
\begin{equation}
\left\vert \rho \left( \mathfrak{e}_{\Phi _{1}}\right) -\rho \left( 
\mathfrak{e}_{\Phi _{2}}\right) \right\vert \leq \left\Vert \mathfrak{e}%
_{\Phi _{1}}-\mathfrak{e}_{\Phi _{2}}\right\Vert _{\mathcal{U}}\leq
\left\Vert \Phi _{1}-\Phi _{2}\right\Vert _{\mathcal{W}_{1}},\qquad \rho \in
E_{1},  \label{eq sssssss2}
\end{equation}%
we deduce from (\ref{compact cover0}) and (\ref{compact cover1}), together
with the triangle inequality, that%
\begin{equation*}
\left\vert \rho \left( \mathfrak{e}_{\Psi }\right) -\omega _{d}\left( 
\mathfrak{e}_{\Psi }\right) \right\vert \leq \left\vert \rho \left( 
\mathfrak{e}_{\Psi }\right) -\rho \left( \mathfrak{e}_{\Psi _{i}}\right)
\right\vert +\left\vert \rho \left( \mathfrak{e}_{\Psi _{i}}\right) -\omega
_{d}\left( \mathfrak{e}_{\Psi _{i}}\right) \right\vert +\left\vert \omega
_{d}\left( \mathfrak{e}_{\Psi _{i}}\right) -\omega _{d}\left( \mathfrak{e}%
_{\Psi }\right) \right\vert \leq \sqrt{\frac{\varepsilon }{2\mathfrak{a}%
_{-}\left( \mathbb{S}\right) }}
\end{equation*}%
for every ergodic state $\rho \in V$ and $\Psi \in \mathcal{K}$. In
particular, using $\mathfrak{a}_{-}(\mathbb{S}\setminus \mathcal{K}%
)<\varepsilon /8$, Equation (\ref{eq sssssss2}) and the triangle inequality,
we obtain that 
\begin{eqnarray*}
\int_{\mathbb{S}}\left\vert \rho \left( \mathfrak{e}_{\Psi }\right) -\omega
_{d}\left( \mathfrak{e}_{\Psi }\right) \right\vert ^{2}\mathfrak{a}%
_{-}\left( \mathrm{d}\Psi \right) &=&\int_{\mathbb{\mathcal{K}}}\left\vert
\rho \left( \mathfrak{e}_{\Psi }\right) -\omega _{d}\left( \mathfrak{e}%
_{\Psi }\right) \right\vert ^{2}\mathfrak{a}_{-}\left( \mathrm{d}\Psi
\right) +\int_{\mathbb{S\setminus \mathcal{K}}}\left\vert \rho \left( 
\mathfrak{e}_{\Psi }\right) -\omega _{d}\left( \mathfrak{e}_{\Psi }\right)
\right\vert ^{2}\mathfrak{a}_{-}\left( \mathrm{d}\Psi \right) \\
&\leq &\frac{\varepsilon }{2\mathfrak{a}_{-}\left( \mathbb{S}\right) }%
\mathfrak{a}_{-}\left( \mathcal{K}\right) +\frac{\varepsilon }{2}\leq
\varepsilon
\end{eqnarray*}%
for any ergodic state $\rho \in V$. In other words, by invoking (\ref{eq
sup2}), we conclude from the last estimate that $(\rho (\mathfrak{e}_{\Psi
}))_{\Psi \in \mathbb{S}}\in B_{\varepsilon }(d)$ for any ergodic state $%
\rho \in V$ and (\ref{final statement}) holds in the weak$^{\ast }$%
-neighborhood $V\ $in $\mathcal{E}_{1}$ defined by (\ref{compact cover1}).
\end{proof}

\section{Appendix\label{Appendix}}

\subsection{Analyticity of Pressures\label{Cluster Expansions}}

With catastrophe theory in mind, the approximating free energy density
functional (or pressure) must be at least smooth. Here, we present
sufficient conditions for this function to be analytic, enabling the
analysis of its critical points through catastrophe theory. To this end, we
use results from cluster expansions; see, for instance, \cite{xuan2023high}
for a recent account of this method. The framework established by Ueltschi 
\cite{Ueltschi} is particularly well suited to our applications. Below, we
briefly explain the main result from \cite{Ueltschi} used in our work.

Recall that an algebraic interaction is a mapping $\Phi :\mathcal{P}_{%
\mathrm{f}}\rightarrow \mathcal{U}^{+}$ from the set $\mathcal{P}_{\mathrm{f}%
}\subseteq 2^{\mathfrak{L}}$ of all finite subsets of $\mathfrak{L}$ to the $%
C^{\ast }$-subalgebra $\mathcal{U}^{+}$ (\ref{definition of even operators})
of even elements such that $\Phi _{\Lambda }\in \mathcal{U}_{\Lambda }$ for
all $\Lambda \in \mathcal{P}_{\mathrm{f}}$ (Section \ref{Algebraic
Perturbation}). The vector space of all such interactions under pointwise
operations, equipped with the antilinear involution $\Phi \mapsto \Phi
^{\ast }\doteq (\Phi _{\Lambda }^{\ast })_{\Lambda \in \mathcal{P}_{\mathrm{f%
}}}$, is denoted by $\mathcal{I}$. For any algebraic interaction $\Phi \in 
\mathcal{I}$, we define the quantities 
\begin{equation}
\left\Vert \Phi \right\Vert _{D}\doteq \sup_{x\in \mathfrak{L}}\sum_{\Lambda
\in \mathcal{P}_{f},\;x\in \Lambda }\left\Vert \Phi _{\Lambda }\right\Vert _{%
\mathcal{U}}\mathrm{e}^{D\left\Vert \Lambda \right\Vert },\qquad D\in 
\mathbb{R}^{+},  \label{normbis}
\end{equation}%
where $\Vert \Lambda \Vert $ denotes the cardinality of the smallest
connected set $\mathcal{G}$ that contains $\Lambda \subseteq \mathcal{G}$.
For each $D\in \mathbb{R}^{+}$, this defines a norm on the space $\mathcal{I}
$ of algebraic interactions. Families $(\Phi ^{\varsigma })_{\varsigma \in 
\mathbb{R}^{n}}\subseteq \mathcal{I}$ of algebraic interactions ($n\in 
\mathbb{N}$) are said to be analytic when the family $(\Phi _{\Lambda
}^{\varsigma })_{\varsigma \in \mathbb{R}^{n}}\subseteq \mathcal{U}_{\Lambda
}$ is analytic for all $\Lambda \in \mathcal{P}_{\mathrm{f}}$.

Motivated by our applications, we restrict our attention to
translation-invariant interactions $\Phi \in \mathcal{I}$, i.e.,
interactions satisfying%
\begin{equation*}
\Phi _{\Lambda +x}=\alpha _{x}\left( \Phi _{\Lambda }\right) ,\qquad x\in 
\mathbb{Z}^{d},\ \Lambda \in \mathcal{P}_{\mathrm{f}},
\end{equation*}%
with $\{\alpha _{x}\}_{x\in \mathbb{Z}^{d}}$ defined by (\ref{transl}); see (%
\ref{translation invariant interactions}). A special case of
translation-invariant interactions is given by permutation-invariant ones,
which are by definition translation-invariant interactions $\Phi \in 
\mathcal{I}$ such that $\Phi _{\Lambda }\neq 0$ iff $\left\vert \Lambda
\right\vert =1$. Then, Ueltschi shows in \cite[Theorem 2.1]{Ueltschi} the
following results (among other things):

\begin{theorem}[Analyticity of infinite-volume pressures]
\label{Analyticity thm}\mbox{ }\newline
Let $(\Psi ^{\varsigma })_{\varsigma \in \mathbb{R}^{n}}\ $and $(\Phi
^{\varsigma })_{\varsigma \in \mathbb{R}^{n}}$ be two analytic families of
translation-invariant, self-adjoint interactions for some fixed $n\in 
\mathbb{N}$. Assume additionally that $\Psi ^{\varsigma }$ is
permutation-invariant for all $\varsigma \in \mathbb{R}^{n}$. Then, there is 
$D_{0}\in \mathbb{R}^{+}$ such that, for any $D\in \lbrack D_{0},\infty )$,
the $(\varsigma ,\beta )$-dependent pressure 
\begin{equation*}
\left( \varsigma ,\beta \right) \mapsto \mathrm{P}_{\Psi ^{\varsigma }+\Phi
^{\varsigma }}\doteq \underset{L\rightarrow \infty }{\lim }\frac{1}{\beta
|\Lambda _{L}|}\ln \mathrm{Trace}(\mathrm{e}^{-\beta U_{\Lambda _{L}}^{\Psi
^{\varsigma }+\Phi ^{\varsigma }}})
\end{equation*}%
defines an analytic function in the domain%
\begin{equation*}
\mathcal{D}\doteq \left\{ \left( \varsigma ,\beta \right) \in \mathbb{R}%
^{n}\times \mathbb{R}^{+}:\beta \left\Vert \Phi ^{\varsigma }\right\Vert
_{D}<1\right\} .
\end{equation*}
\end{theorem}

\begin{proof}
See \cite[Theorem 2.1 (i)]{Ueltschi}.
\end{proof}

Further results are established in \cite{Ueltschi}. For instance, under the
same hypotheses as in Theorem \ref{Analyticity thm}, Ueltschi provides in 
\cite[Theorem 2.1 (ii)--(v)]{Ueltschi} more detailed properties of Gibbs
states, namely their weak convergence, exponential clustering, and stability
with respect to boundary conditions or external perturbations of finite norm
(\ref{normbis}).

\subsection{Classification Theorem of Catastrophe Theory\label{Catastrophe
Theory}}

By virtue of Theorem \ref{Analyticity thm}, one can establish the
analyticity of the free energy density functionals (or pressures) associated
with a smooth family of short-range, translation invariant, and self-adjoint
interactions. In this subsection, we present key results from catastrophe
theory that facilitate a local analysis of the (smooth) approximating free
energy density functionals (\ref{approximating free energy density
functional}). This framework enables us to derive qualitative insights into
the thermodynamic properties -- such as phase diagrams -- of mean-field
models, in light of Equation (\ref{pressures}) and Theorems \ref{theorem
structure of omega} and \ref{Metastable states prop}.

Note that catastrophe theory is local, in the sense that it gives
information only on a (possibly small) neighborhood of a critical point.
Consequently, it is natural to use the concept of function germs. Two smooth
functions $f,g$ defined on a topological vector space -- taken to be $%
\mathbb{R}^{n}$ for $n\in \mathbb{N}$ for simplicity -- are equivalent at $%
x\in \mathbb{R}^{n}$ if there exists a neighborhood $U\subseteq \mathbb{R}%
^{n}$ of $x$ such that $f|_{U}=g|_{U}$. The resulting equivalence classes of
smooth functions are called the (function) \emph{germs} at $x\in \mathbb{R}%
^{n}$. Parametric families of germs are referred to as \emph{unfoldings} in
catastrophe theory.

One should note, moreover, that the symmetries of the interactions
considered here (Assumption \ref{Assumption1}) induce an invariance on the
thermodynamic pressure of the system (Lemma \ref{lemma model1}). As a
consequence, is not convenient to directly apply the ordinary formalism of
catastrophe theory in this scenario. Instead, an adaptation considering
families of functions invariant under a specific transformation is required.
For more details on singularity and bifurcation theory in the presence of
symmetries, we refer the reader to \cite{kaue1,golubitsky1, golubitsky2}.

Here, we follow \cite{kaue1} and present a version of the theory adapted to
functions that are invariant under the action of the group $\mathbb{Z}%
_{2}^{n}$. This situation arises naturally for thermodynamic pressures
stemming from physical models endowed with specific symmetries. More
precisely, in what follows, we consider the (orthogonal) action of $\mathbb{Z%
}_{2}^{n}\doteq \mathbb{Z}_{2}\times \dots \times \mathbb{Z}_{2}$ on $%
\mathbb{R}^{n}$ ($n\in \mathbb{N}$), where, for $\gamma =(\gamma _{1},\dots
,\gamma _{n})\in \mathbb{Z}_{2}^{n}$ and $x=(x_{1},\dots ,x_{n})\in \mathbb{R%
}^{n}$, $\gamma (x)$ is given by 
\begin{equation*}
\gamma (x)\doteq (\gamma _{1}x_{2},\dots ,\gamma _{n}x_{n}),\qquad \gamma
_{1},\dots ,\gamma _{n}\in \mathbb{Z}_{2}\doteq \left\{ -1,1\right\} .
\end{equation*}%
A germ of a smooth function $f:\mathbb{R}^{n}\rightarrow \mathbb{R}$
satisfying%
\begin{equation*}
f\circ \gamma \left( x\right) =f\left( x\right) ,\qquad \gamma \in \mathbb{Z}%
_{2}^{n},
\end{equation*}%
is called $\mathbb{Z}_{2}^{n}$\emph{-invariant}. Similarly, a germ of a
smooth mapping $f:\mathbb{R}^{n}\rightarrow \mathbb{R}^{n}$ satisfying%
\begin{equation*}
\phi \circ \gamma \left( x\right) =\gamma \left( \phi \left( x\right)
\right) ,\qquad \gamma \in \mathbb{Z}_{2}^{n},
\end{equation*}%
is called $\mathbb{Z}_{2}^{n}$-\emph{equivariant}. The set of all germs of
functions with $n$ variables at $x=0$ is denoted by $\mathcal{E}_{n}$. The
sets of all $\mathbb{Z}_{2}^{n}$-invariant germs at $x=0$ and $\mathbb{Z}%
_{2}^{n}$-equivariant germs at $x=0$ are denoted by $\mathcal{E}_{n}(\mathbb{%
Z}_{2}^{n})$ and $\vec{\mathcal{E}}_{n}(\mathbb{Z}_{2}^{n})$, respectively.
Note that $\vec{\mathcal{E}}_{n}(\mathbb{Z}_{2}^{n})$ is a module over the
ring $\mathcal{E}_{n}(\mathbb{Z}_{2}^{n})$. In this setting, a $\mathbb{Z}%
_{2}^{n}$-invariant $q$-unfolding of a germ $f\in \mathcal{E}_{n}(\mathbb{Z}%
_{2}^{n})$ is a germ $F\in \mathcal{E}_{n+q}$ satisfying $F(x;0)=f(x)$ and
such that there exits a representative $\tilde{F}$ of $F$, for which, for
some neighborhood $U\subseteq \mathbb{R}^{q}$ of the origin, the mapping $%
x\mapsto \tilde{F}(x;u)$ belongs to $\mathcal{E}_{n}(\mathbb{Z}_{2}^{n})$
for every $u\in U$.

For simplicity and without loss of generality, we restrict our attention to
germs at the origin for the remainder of this subsection, while introducing
a finite set of real parameters.

Let $U\subseteq \mathbb{R}^{n}\times \mathbb{R}^{q}$ be a neighborhood of
the origin $0=(0,0)$, where $n,q\in \mathbb{N}$ are fixed throughout this
subsection. Suppose further that $U$ is invariant under $\mathbb{Z}_{2}^{n}$
in the sense that $(\gamma (x),u)\in U$ for all $(x,u)\in U\subseteq \mathbb{%
R}^{n}\times \mathbb{R}^{q}$ and $\gamma \in \mathbb{Z}_{2}^{n}$. We define $%
C_{\mathbb{Z}_{2}^{n}}^{\infty }(U,\mathbb{R})$ as the space of all smooth
functions $F:U\rightarrow \mathbb{R}$ such that $x\mapsto F(x;u)$ is $%
\mathbb{Z}_{2}^{n}$-invariant for every parameter $u$ satisfying $(0,u)\in U$%
. We equip $C_{\mathbb{Z}_{2}^{n}}^{\infty }(U,\mathbb{R})$ with the $%
C^{\infty }$-topology, whose local base at the origin is given by the
collection of sets%
\begin{equation*}
V\left( L,k,\varepsilon \right) \doteq \left\{ F\in C_{\mathbb{Z}%
_{2}^{n}}^{\infty }\left( U,\mathbb{R}\right) :\sum_{\alpha \in \mathbb{N}%
_{0}^{n}:\left\vert \alpha \right\vert \leq k}\frac{1}{\alpha !}\sup_{\left(
x,u\right) \in L}\left\vert \partial _{x}^{\alpha }F\left( x;u\right)
\right\vert <\varepsilon \right\}
\end{equation*}%
where $L\subseteq U$ is compact, $k\in \mathbb{N}$, and $\varepsilon \in 
\mathbb{R}^{+}$. In the expression above, we use the standard multi-index
notation: For $\alpha =\left( \alpha _{1},\ldots ,\alpha _{n}\right) \in 
\mathbb{N}_{0}^{n}$ and $x=\left( x_{1},\ldots ,x_{n}\right) \in \mathbb{R}%
^{n}$,%
\begin{equation*}
\alpha !\doteq \alpha _{1}!\cdots \alpha _{n}!,\qquad \left\vert \alpha
\right\vert \doteq \alpha _{1}+\cdots +\alpha _{n},\qquad \partial
_{x}^{\alpha }\doteq \partial _{x_{1}}^{\alpha _{1}}\cdots \partial
_{x_{n}}^{\alpha _{n}},
\end{equation*}%
with the convention $\partial _{x_{j}}^{0}\doteq \mathbf{1}$ for $j\in
\{1,\ldots ,n\}$.

In the $C^{\infty }$-topology, by definition, for any $k\in \mathbb{N}$,
there exists a neighborhood $\mathcal{V}$ of $0$ such that the derivatives
of all elements in $\mathcal{V}$ up to order $k$ are arbitrarily small. This
property is pivotal in the proof of the stability theorem presented below.
To state this result, we require the following definitions from catastrophe
theory:

\begin{definition}[$\mathbb{Z}_{2}^{n}$-equivalence and induced unfoldings]
\label{defeq2}\mbox{ }\newline
Let $U,V\subseteq \mathbb{R}^{n+q}$ be two neighborhoods of $\mathbb{R}%
^{n}\times \mathbb{R}^{q}$, $F:U\rightarrow \mathbb{R}$ and $G:V\rightarrow 
\mathbb{R}$, two smooth functions. $F$ at $(0,u_{1})\in U$ is said to be $%
\mathbb{Z}_{2}^{n}$-equivalent to $G$ at $(0,u_{2})\in V$ if there exist a
neighborhood $\mathcal{O}\subseteq \mathbb{R}^{n}$ of $0$ and a neighborhood 
$\mathcal{V}\subseteq \mathbb{R}^{q}$ of $0$, with $\mathcal{O}\times 
\mathcal{V}\subseteq V$, together with three smooth mappings:\smallskip 
\newline
\emph{(a)} $\phi :\mathcal{O}\times \mathcal{V}\rightarrow \mathbb{R}^{n}$
satisfying $\phi (0;0)=0$ and such that $x\mapsto \phi (x;u)$ is a $\mathbb{Z%
}_{2}^{n}$-equivariant diffeomorphism for each $u\in \mathcal{V}$,\newline
\emph{(b)} a parameter diffeomorphism $\psi :\mathcal{V}\rightarrow \mathbb{R%
}^{q}$ satisfying $\psi (0)=0$,\newline
\emph{(c)} a parameter-dependent shift $h:\mathcal{V}\rightarrow \mathbb{R}$%
,\smallskip \newline
such that, for all $(x,v)\in \mathcal{O}\times \mathcal{V}$, $(\phi \left(
x;v\right) ,\psi \left( v\right) )\in U$ and 
\begin{equation*}
F\left( \phi \left( x;v\right) ;u_{1}+\psi \left( v\right) \right) +h\left(
v\right) =G\left( x;u_{2}+v\right) .
\end{equation*}%
If $u_{2}=0$, we omit $(0,u_{2})$ and say that $F$ at $(0,u_{1})$ is $%
\mathbb{Z}_{2}^{n}$-equivalent to $G$, and if $u_{1}$ is also $0$, we simply
say that $F$ is $\mathbb{Z}_{2}^{n}$-equivalent to $G$.
\end{definition}

\begin{definition}[$\mathbb{Z}_{2}^{n}$-stable unfoldings]
\label{defstable}\mbox{ }\newline
Let $F$ be a $\mathbb{Z}_{2}^{n}$-invariant unfolding. Then $F$ is said to
be $\mathbb{Z}_{2}^{n}$-stable if, for every neighborhood $U$ of $0=(0,0)\in 
\mathbb{R}^{n+q}$ and every representative $\tilde{F}$ of $F$ defined on $U$%
, there exists a neighborhood $W$ of $\tilde{F}$ in the $C^{\infty }$%
-topology on $C_{\mathbb{Z}_{2}^{n}}^{\infty }(U,\mathbb{R})$ such that for
every $\tilde{F}^{\prime }\in W$, $F$ at $(0,0)$ is $\mathbb{Z}_{2}^{n}$%
-equivalent to $\tilde{F}^{\prime }$ at some point $(0,u^{\prime })$.
\end{definition}

\begin{definition}[$\mathbb{Z}_{2}^{n}$-transversal unfoldings]
\label{defstable copy(1)}\mbox{ }\newline
A $q$-unfolding $F$ of a germ $f\in \mathcal{E}_{n}(\mathbb{Z}_{2}^{n})$ is
said to be $\mathbb{Z}_{2}^{n}$-transversal if the set $\mathcal{E}_{n}(%
\mathbb{Z}_{2}^{n})$ of all $\mathbb{Z}_{2}^{n}$-invariant germs satisfies%
\begin{equation*}
\mathcal{E}_{n}\left( \mathbb{Z}_{2}^{n}\right) =T_{\mathcal{O}_{f}}^{\func{%
ext}}+\left\langle 1,\partial _{u_{1}}F\left( x;0\right) ,\dots ,\partial
_{u_{q}}F\left( x;0\right) \right\rangle _{\mathbb{R}},
\end{equation*}%
where $\left\langle 1,\partial _{u_{1}}F\left( x;0\right) ,\dots ,\partial
_{u_{q}}F\left( x;0\right) \right\rangle _{\mathbb{R}}$ denotes the real
linear span of $1$ together with the initial parameter derivatives $\partial
_{u_{j}}F\left( x;0\right) $ for $j\in \{1,\ldots ,q\}$. Here, using $\vec{%
\nabla}f$ for the gradient of $f$, $T_{\mathcal{O}_{f}}^{\func{ext}}$ is
defined by%
\begin{equation}
T_{\mathcal{O}_{f}}^{\func{ext}}\doteq \left\{ \phi \cdot \vec{\nabla}f:\phi
=\left( \phi _{1},\dots ,\phi _{n}\right) \in \vec{\mathcal{E}}_{n}\left( 
\mathbb{Z}_{2}^{n}\right) \right\} .  \label{tangent space}
\end{equation}
\end{definition}

\begin{remark}[Geometric interpretation]
\mbox{ }\newline
$T_{\mathcal{O}_{f}}^{\func{ext}}$ is associated with the tangent space of
the orbit 
\begin{equation*}
\mathcal{O}_{f}\doteq \left\{ f\circ \phi :\phi \in \vec{\mathcal{E}}%
_{n}\left( \mathbb{Z}_{2}^{n}\right) \text{ is a diffeomorphism with }\phi
\left( 0\right) =0\right\} ,
\end{equation*}%
when considering the space of germs $\mathcal{E}_{n}(\mathbb{Z}_{2}^{n})$ as
a manifold. See \cite{kaue1} for more details.
\end{remark}

These definitions are linked to one another via the following theorem, whose
step-by-step proof can be found in \cite{kaue1}.

\begin{theorem}[Transversality theorem for $\mathbb{Z}_2^n $-invariant
unfoldings]
\label{trasnvertheo}\mbox{ }\newline
Let $F$ be a $\mathbb{Z}_2^n $-invariant $q$-unfolding of a germ of $f\in 
\mathcal{E}_{n}(\mathbb{Z}_2^n )$. Consider the following
assertions:\smallskip \newline
\emph{(i)} $F$ is $\mathbb{Z}_2^n$-equivalent to any $\mathbb{Z}_2^n$%
-transversal $q$-unfolding of $f$. \newline
\emph{(ii)} $F$ is $\mathbb{Z}_2^n $-transversal.\newline
\emph{(iii)} $F$ is $\mathbb{Z}_2^n $-stable.\newline
It follows that \emph{(i)}$\Leftrightarrow $\emph{(ii)} and \emph{(ii)}$%
\Rightarrow $\emph{(iii)}.
\end{theorem}

\begin{proof}
See \cite[Theorems 3.10 and 3.16]{kaue1}.
\end{proof}

A key advantage of the above theorem is that Condition (ii) can be analyzed
explicitly in many of our applications, while the stability condition (iii)
ensures that the qualitative behavior of critical points (of a smooth
function) is preserved under sufficiently small perturbations.

We conclude this review by stating the classification theorem for $\mathbb{Z}%
_{2}^{n}$-invariant unfoldings \cite[Theorem 4.6]{kaue1}, along with an
adapted version of the splitting lemma. First, however, we recall the
definition of the $\mathbb{Z}_{2}^{n}$-codimension of a germ:

\begin{definition}[$\mathbb{Z}_{2}^{n}$-codimension of a germ]
\mbox{ }\newline
Let $\mathcal{M}_{n}(\mathbb{Z}_{2}^{n})\subseteq \mathcal{E}_{n}(\mathbb{Z}%
_{2}^{n})$ be the set of all $\mathbb{Z}_{2}^{n}$-invariant germs $f$ such
that $f(0)=0$. For any $f\in \mathcal{E}_{n}(\mathbb{Z}_{2}^{n})$, its $%
\mathbb{Z}_{2}^{n}$\textit{-codimension} is defined by 
\begin{equation*}
\func{cod}_{\mathbb{Z}_{2}^{n}}(f)\doteq \dim _{\mathbb{R}}\frac{\mathcal{M}%
_{n}(\mathbb{Z}_{2}^{n})}{T_{\mathcal{O}_{f}}^{\func{ext}}},
\end{equation*}%
where $T_{\mathcal{O}_{f}}^{\func{ext}}$ is the the tangent space (\ref%
{tangent space}).
\end{definition}

Heuristically, the $\mathbb{Z}_{2}^{n}$-codimension of a germ $f$ with $\vec{%
\nabla}f(0)=0$ corresponds to the minimal number of parameters required for
an unfolding $F$ of $f$ to capture all possible bifurcations associated with
the critical point at the origin. Note that $\func{cod}_{\mathbb{Z}%
_{2}^{n}}(f)$ may be infinite -- indicating that no finite-parameter
unfolding can capture all possible bifurcations -- or zero, for instance
when the origin is a non-degenerate critical point (i.e., the Hessian $%
H[f](0)$ (\ref{Hessian00}) is non-degenerate). In the latter case, no
unfoldings of $f$ exhibiting bifurcations at $0$ exist.

We are now in a position to state the classification theorem for $\mathbb{Z}%
_{2}^{n}$-invariant unfoldings:

\begin{theorem}[Classification theorem for $\mathbb{Z}_{2}^{n}$-invariant
unfoldings]
\label{theofin1bis}\mbox{ }\newline
Let $F$ be a $\mathbb{Z}_{2}^{n}$-transversal $q$-unfolding of a germ $f\in 
\mathcal{E}_{n}(\mathbb{Z}_{2}^n)$, with $q=\func{cod}_{\mathbb{Z}%
_2^n}(f)<\infty $, such that $\vec{\nabla}f(0)=0$, and with Hessian $H[f]$ (%
\ref{Hessian00}) at $x=0$ of corank%
\begin{equation*}
r\doteq \dim \ker H\left[ f\right] \left( 0\right) \in \left\{ 1,2\right\} .
\end{equation*}%
\emph{(i)} If $r=1$, then $F$ is $\mathbb{Z}_{2}^n$-equivalent to an
unfolding $G$ of the form%
\begin{equation*}
G(x;u)=g(x_{1};u)\;\;\text{for $n=1$,}\quad\text{or}\quad
G(x;u)=g(x_{1};u)\pm x_{2}^{2}\pm \dots \pm x_{n}^{2}\;\;\text{for $n\geq 2$}%
,
\end{equation*}%
where $g(x_{1};u)$ is given by: 
\begin{equation*}
\pm x_{1}^{2q+2}+u_{1}x_{1}^{2}+\cdots +u_{q}x_{1}^{2q}.
\end{equation*}%
\emph{(ii)} If $r=2$, then either $\func{cod}_{\mathbb{Z}_{2}^n}(f)>3$, or $%
\func{cod}_{\mathbb{Z}_{2}^n}(f)=3$ and $F$ is $\mathbb{Z}_{2}^n$-equivalent
to an unfolding $G$ of the form 
\begin{equation*}
G(x,u)=g(x_{1},x_2;u)\;\;\text{for $n=2$,}\quad\text{or}\quad
G(x,u)=g(x_{1},x_2;u)\pm x_{3}^{2}\pm \dots \pm x_{n}^{2}\;\;\text{for $%
n\geq 3$},
\end{equation*}%
where $g(x_{1},x_{2};u)$ is given by 
\begin{equation*}
\pm \left( x_{1}^{4}+\alpha x_{1}^{2}x_{2}^{2}+x_{2}^{4}\right) \
+u_{1}x_{1}^{2}+u_{2}x_{2}^{2}+u_{3}x_{1}^{2}x_{2}^{2},
\end{equation*}%
with $\alpha \in \mathbb{R}\backslash \left\{ -2,2\right\} $ depending on $f$%
.
\end{theorem}

\begin{proof}
See \cite[Theorem 4.6]{kaue1}.
\end{proof}

The proof of Theorem \ref{theofin1bis} relies on the \emph{splitting lemma}
(also known as the parametrized Morse lemma). In the present work, this key
tool allows us to decouple the analysis of mean-field repulsion from that of
mean-field attraction. Specifically, we require the following version of the
splitting lemma for even functions:

\begin{lemma}[Splitting lemma for even germs]
\label{splitting lemma}\mbox{ }\newline
Let $f\in \mathcal{E}_{n}(\mathbb{Z}_{2}^{n})$ be a germ with $\vec{\nabla}%
f(0)=0$ and whose Hessian $H[f](0)$ (\ref{Hessian00}) has corank%
\begin{equation*}
r\doteq \dim \ker H\left[ f\right] \left( 0\right) \in \left\{ 0,1,\ldots
,n-1\right\} .
\end{equation*}%
Then there exists a $\mathbb{Z}_{2}^n$-equivariant germ diffeomorphism $\phi 
$ with $\phi (0)=0$ and $\phi |_{\mathbb{R}^{r}}=\func{id}_{\mathbb{R}^{r}}$%
, such that%
\begin{equation*}
f\circ \phi \left( x\right) =\left\{ 
\begin{array}{lll}
f(0)\pm x_{1}^{2}\pm \cdots \pm x_{n}^{2} & \text{if} & r=0, \\ 
\hat{f}\left( x_{1},\dots ,x_{r}\right) \pm x_{r+1}^{2}\pm \cdots \pm
x_{n}^{2}, & \text{if} & r\in \left\{ 1,\ldots ,n-1\right\} ,%
\end{array}%
\right.
\end{equation*}%
where $\hat{f}(x_{1},\dots ,x_{r})\doteq f(x_{1},\dots ,x_{r},0)$ for $r>0$
defines a germ whose derivatives up to third order vanish at $x=0$.
\end{lemma}

\begin{proof}
We assume all hypotheses of the lemma and restrict our attention to the case 
$r\in \{1,\ldots ,n-1\}$. The case $r=0$ follows by analogous arguments and
is omitted here to avoid notational issues. A representative of $f\in 
\mathcal{E}_{n}(\mathbb{Z}_{2})$ is again denoted by $f$. Observe from (\ref%
{Hessian00}) that, for $x\in \mathbb{R}^{n}$, the Hessian $H[f](x)$ of $f$
is represented by a $n\times n$ matrix with coefficients $\partial
_{x_{i}}\partial _{x_{j}}f\left( x\right) $ for $i,j\in \{1,\ldots ,n\}$.
Since $f\in \mathcal{E}_{n}(\mathbb{Z}_{2})$, any of its representatives is
even with respect to each variable $x_{1},\ldots ,x_{n}$. It follows that 
\begin{equation*}
\partial _{x_{i}}\partial _{x_{j}}f(x,0)=0,\qquad (x,0)\in \mathbb{R}%
^{r}\times \mathbb{R}^{n-r},
\end{equation*}%
for $i,j\in \{1,\ldots ,n\}$ such that $i\neq j$ and $\max \{i,j\}>r$.
Therefore, we can assume that, in a suitable neighborhood $\mathcal{V}%
\subseteq \mathbb{R}^{r}$ of $0\in \mathbb{R}^{r}$, for every $x\in \mathcal{%
V}$ the Hessian $H[f]$ of $f$ at $(x,0)\in \mathbb{R}^{r}\times \mathbb{R}%
^{n-r}$ has a block operator matrix of the form 
\begin{equation*}
H\left[ f\right] \left( x,0\right) =\left( 
\begin{array}{cc}
A\left( x\right) & 0 \\ 
0 & B\left( x\right)%
\end{array}%
\right) ,
\end{equation*}%
with $A(x)\in \mathcal{B}(\mathbb{R}^{r})$ being degenerate at $x=0$, while 
\begin{equation*}
B\left( x\right) \doteq \left( 
\begin{array}{cccc}
\pm a_{1}\left( x\right) & 0 & \cdots & 0 \\ 
0 & \ddots & \ddots & \vdots \\ 
\vdots & \ddots & \ddots & 0 \\ 
0 & \cdots & 0 & \pm a_{n-r}\left( x\right)%
\end{array}%
\right) \in \mathcal{B}\left( \mathbb{R}^{n-r}\right) ,
\end{equation*}%
where, for any $i\in \{1,\ldots ,n-r\}$, $a_{i}:\mathcal{V}\rightarrow 
\mathbb{R}$ is even with respect to each variable $x_{1},\dots ,x_{r}$ and
strictly positive, i.e.,$\ a_{i}(x)>0$ for all $x\in \mathcal{V}$. In
particular, by Taylor's theorem, the germ $f$ can be written (locally) as%
\begin{equation*}
f\left( x,y\right) =f\left( x,0\right) \pm y_{1}^{2}\left( a_{1}\left(
x\right) +g_{1}\left( x,y\right) \right) \pm \cdots \pm y_{n-r}^{2}\left(
a_{n-r}\left( x\right) +g_{n-r}\left( x,y\right) \right)
\end{equation*}%
with $\left( x,y\right) \in \mathbb{R}^{r}\times \mathbb{R}^{n-r}$, where,
for any $i\in \{1,\ldots ,n-r\}$, the germ $g_{i}$ is even with respect to
each variable $x_{1},\dots ,x_{r},y_{1},\dots ,y_{n-r}$ and satisfies $%
g_{i}(0,0)=0$. Therefore, we can define the $\mathbb{Z}_{2}^n$-equivariant
germ diffeomorphism $\psi $ by 
\begin{equation*}
\psi \left( x,y\right) \doteq \left( x,y_{1}\sqrt{a_{1}\left( x\right)
+g_{1}\left( x,y\right) },\dots ,y_{n-r}\sqrt{a_{n-r}\left( x\right)
+g_{n-r}\left( x,y\right) }\right) \in \mathbb{R}^{n}
\end{equation*}%
for all $(x,y)\in \mathbb{R}^{r}\times \mathbb{R}^{n-r}$. Obviously, $\psi
(0)=0$ and $\psi |_{\mathbb{R}^{r}}=\func{id}_{\mathbb{R}^{r}}$. Then,
setting $\phi =\psi ^{-1}$ we conclude that%
\begin{equation*}
f\circ \phi \left( x,y\right) =f\left( x,0\right) \pm y_{1}^{2}\pm \cdots
\pm y_{n-r}^{2},
\end{equation*}%
which leads to the assertion.
\end{proof}

\subsection{Elementary Study of the Concrete Example\label{Elementary Study
of the Concrete Example}}

\subsubsection{Explicit Computation of the Approximating Pressure\label%
{Elementary Study of the Concrete Example copy(1)}}

In this subsection, we study the fermionic system corresponding to the local
Hamiltonians (\ref{ssssdsdsdbis}). In particular, we compute the
approximating pressure appearing in the variational problem (\ref{P0-simple}%
), namely the quantity 
\begin{equation*}
\mathrm{P}_{0}^{SR}(c)=\beta ^{-1}\ln \mathrm{Trace}(\mathrm{e}^{-\beta
H_{\Lambda _{L}}^{SR}(c)}),\qquad c\in \mathbb{C}^{2},
\end{equation*}%
with\ the Hamiltonian $H_{\Lambda _{L}}^{SR}(c) \in \mathcal{U}_{\{0\}}^{%
\mathbb{R}}\cap \mathcal{U}^{+}$ defined by (\ref{P0-simplebis}). To compute
this trace, it suffices to use the\ fermionic Fock representation associated
with the one-particle Hilbert space $\ell ^{2}(\{0\}\times \{\uparrow
,\downarrow \})$. The dimension of this Fock space is $4$, with an
orthonormal basis given by the vacuum state, the single-fermion states with
spin $\uparrow $ and spin $\downarrow $, and the two-fermion state with
opposite spins. In this basis, the Hamiltonian $\mathrm{U}\left( c\right) $
for $c=(c_{1},c_{2})\in \mathbb{C}^{2}$ defined by (\ref{P0-simplebis}) is
represented by the $4\times 4$ matrix%
\begin{equation*}
\left( 
\begin{array}{cccc}
0 & 0 & 0 & -\gamma _{1}c_{1} \\ 
0 & -\mu -h & -\gamma _{2}c_{2} & 0 \\ 
0 & -\gamma _{2}\overline{c_{2}} & -\mu +h & 0 \\ 
-\gamma _{1}\overline{c_{1}} & 0 & 0 & 2\left( \lambda -\mu \right)%
\end{array}%
\right) .
\end{equation*}%
The four eigenvalues are straightforwardly calculated to be 
\begin{equation*}
-\mu \pm \sqrt{h^{2}+\gamma _{2}^{2}\left\vert c_{2}\right\vert ^{2}}\qquad 
\text{and}\qquad \lambda -\mu \pm \sqrt{\left( \lambda -\mu \right)
^{2}+\gamma _{1}^{2}\left\vert c_{1}\right\vert ^{2}}.
\end{equation*}%
Consequently, the approximating pressure takes the form%
\begin{multline*}
\mathrm{P}_{0}\left( c\right) \equiv \mathrm{P}_{0}\left( \left\vert
c_{1}\right\vert ,\left\vert c_{2}\right\vert \right) =\beta ^{-1}\ln 2+\mu
\\
+\beta ^{-1}\ln \left( \cosh \left( \beta \sqrt{h^{2}+\gamma
_{2}^{2}\left\vert c_{2}\right\vert ^{2}}\right) +\mathrm{e}^{-\lambda \beta
}\cosh \left( \beta \sqrt{\left( \lambda -\mu \right) ^{2}+\gamma
_{1}^{2}\left\vert c_{1}\right\vert ^{2}}\right) \right) .
\end{multline*}%
Setting $u_{1}=\mu $, $u_{2}=h$, $u_{3}=\lambda $, $u_{4}=\gamma _{1}$, and $%
u_{5}=\gamma _{2}$, this yields the function $F_{0}$ defined by (\ref%
{P0-simple3})--(\ref{P0-simple4}), that is, for any variable $%
x=(x_{1},x_{2})\in \mathbb{R}^{2}$ and parameter $u=(u_{1},\ldots ,u_{5})\in 
\mathbb{R}^{5}$,%
\begin{equation*}
F_{0}\left( x;u\right) =\beta ^{-1}\ln 2+u_{1}+\beta ^{-1}\ln \left( \cosh
\left( \beta h_{x_{2}}\right) +\mathrm{e}^{-u_{3}\beta }\cosh \left( \beta
g_{x_{1}}\right) \right) -u_{4}x_{1}^{2}-u_{5}x_{2}^{2},
\end{equation*}%
where 
\begin{equation*}
h_{x_{2}}\equiv h_{x_{2}}\left( u_{2},u_{5}\right) \doteq \sqrt{%
u_{2}^{2}+u_{5}^{2}x_{2}^{2}}\qquad \text{and}\qquad g_{x_{1}}\equiv
g_{x_{1}}\left( u_{1},u_{3},u_{4}\right) \doteq \sqrt{%
(u_{1}-u_{3})^{2}+u_{4}^{2}x_{1}^{2}}.
\end{equation*}

\subsubsection{Critical Points of the Approximating Pressure\label{Study of
Critical Points}}

Critical points of the function $F_{0}$ with respect to $x\in \mathbb{R}^{2}$
at a fixed parameter vector $u\in \mathbb{R}^{5}$ are, by definition, points
in $\mathbb{R}^{2}$ where its partial derivatives vanish: 
\begin{equation}
\partial _{x_{1}}F_{0}\left( x;u\right) =\partial _{x_{2}}F_{0}\left(
x;u\right) =0.  \label{critical point}
\end{equation}%
Explicit computation for $x=(x_{1},x_{2})\in \mathbb{R}^{2}$ and $%
u=(u_{1},\ldots ,u_{5})\in \mathbb{R}^{5}$ yields%
\begin{eqnarray}
\partial _{x_{1}}F_{0}\left( x;u\right) &=&2u_{4}x_{1}\left( \zeta \left(
g_{x_{1}},h_{x_{2}},u_{3},u_{4}\right) -1\right) ,  \label{derivative1} \\
\partial _{x_{2}}F_{0}\left( x;u\right) &=&2u_{5}x_{2}\left( \zeta \left(
h_{x_{2}},g_{x_{1}},-u_{3},u_{5}\right) -1\right) ,  \label{derivative1bis}
\end{eqnarray}%
where the auxiliary function $\zeta $ is defined for $\alpha _{1}\in \mathbb{%
R}^{+}$ and $\alpha _{2},\nu _{1},\nu _{2}\in \mathbb{R}$ by 
\begin{equation}
\zeta \left( \alpha _{1},\alpha _{2},\nu _{1},\nu _{2}\right) \doteq \frac{%
\nu _{2}\sinh \left( \beta \alpha _{1}\right) }{2\alpha _{1}\left( \mathrm{e}%
^{\beta \nu _{1}}\cosh \left( \beta \alpha _{2}\right) +\cosh \left( \beta
\alpha _{1}\right) \right) }
\end{equation}%
and extended continuously to $\alpha _{1}=0$ by setting%
\begin{equation}
\zeta \left( 0,\alpha _{2},\nu _{1},\nu _{2}\right) \doteq \frac{\nu
_{2}\beta }{2\left( \mathrm{e}^{\beta \nu _{1}}\cosh \left( \beta \alpha
_{2}\right) +1\right) }.  \label{derivative2}
\end{equation}%
Clearly, the origin $0=(0,0)\in \mathbb{R}^{2}$ is a critical point of $%
F_{0} $. The set of critical points of $F_{0}$ can be explicitly described
as a function of the parameters, following the arguments in \cite[Section 7]%
{BruPedra1}. One can then verify which critical points are minimizers or
maximizers of the function $F_{0}$.

For instance, if $u\in \mathbb{R}^{5}$ with $u_{4}=\gamma _{1}\in \mathbb{R}%
^{+}$ and $u_{5}=\gamma _{2}\in \mathbb{R}^{+}$, we observe that 
\begin{equation}
\sup F_{0}\left( \mathbb{R}^{2};u\right) =\max F_{0}\left( \mathbb{R}%
^{2};u\right) ,  \label{solution variational problem}
\end{equation}%
owing to the continuity of $F_{0}$ together with the coercive behavior 
\begin{equation}
\lim_{x\rightarrow \left( \pm \infty ,\pm \infty \right) }F_{0}\left(
x;u\right) =-\infty .  \label{limitbis}
\end{equation}%
Consequently, one obtains the following set 
\begin{equation}
\mathcal{C}\left( u\right) \doteq \left\{ y\in \mathbb{R}^{2}:\max
F_{0}\left( \mathbb{R}^{2};u\right) =F_{0}\left( y;u\right) \right\} ,\qquad
u\in \mathbb{R}^{5},  \label{C}
\end{equation}%
of maximizers of the even function $F_{0}$. This set is clearly nonempty
whenever $u_{4}=\gamma _{1}\in \mathbb{R}^{+}$ and $u_{5}=\gamma _{2}\in 
\mathbb{R}^{+}$.

\begin{lemma}[Cardinality of the set of maximizers]
\label{lemma cardinality}\mbox{  }\newline
Let $\beta \in \mathbb{R}^{+}$ and $u=(u_{1},\ldots ,u_{5})\in \mathbb{R}%
^{5} $ with $u_{4}=\gamma _{1}\in \mathbb{R}^{+}$ and $u_{5}=\gamma _{2}\in 
\mathbb{R}^{+}$. Then, 
\begin{equation}
\left\vert \mathcal{C}\left( u\right) \cap \mathbb{R}_{+}^{2}\right\vert
\leq \left\{ 
\begin{array}{ccccc}
1 & \qquad \text{if}\qquad & \beta \gamma _{1}\leq 6 & \ \text{and}\  & 
\beta \gamma _{2}\leq 6, \\ 
2 & \qquad \text{if}\qquad & \beta \gamma _{1}\leq 6 & \ \text{and}\  & 
\beta \gamma _{2}>6, \\ 
2 & \qquad \text{if}\qquad & \beta \gamma _{1}>6 & \ \text{and}\  & \beta
\gamma _{2}\leq 6, \\ 
4 & \qquad \text{if}\qquad & \beta \gamma _{1}>6 & \ \text{and}\  & \beta
\gamma _{2}>6.%
\end{array}%
\right.  \label{Card}
\end{equation}%
Additionally, if $\beta \gamma _{1}<2$ and $\beta \gamma _{2}<2$, then $%
\mathcal{C}\left( u\right) =\{0\}$.
\end{lemma}

\begin{proof}
The proof follows that of \cite[Lemma 7.1]{BruPedra1}, modulo a
straightforward adaptation to the present setting. We include it here for
the sake of completeness. Throughout the proof, we fix a real parameter $%
v\in \mathbb{R}$ together with $\alpha \in \mathbb{R}_{0}^{+}$ and $\beta
,\gamma \in \mathbb{R}^{+}$. Keeping (\ref{derivative1})--(\ref{derivative2}%
) in mind, we first analyze the solutions to the equation%
\begin{equation}
\mathfrak{g}\left( x\right) \doteq \frac{\gamma }{2x}\sinh \left( \beta
x\right) -\mathrm{e}^{v\beta }\cosh \left( \beta \alpha \right) -\cosh
\left( \beta x\right) =0,\qquad x\in \mathbb{R}^{+}.
\label{BCS gap equationbis}
\end{equation}%
For any $x\in \mathbb{R}^{+}$, we observe that%
\begin{equation}
\partial _{x}\mathfrak{g}\left( x\right) =\frac{\beta \gamma }{2x}\cosh
\left( x\beta \right) -\left( \frac{\gamma }{2x^{2}}+\beta \right) \sinh
\left( x\beta \right) =0  \label{newequation 1}
\end{equation}%
if and only if%
\begin{equation}
(2\beta ^{-1}\gamma ^{-1})^{1/2}y=\sqrt{\frac{y}{\tanh (y)}-1}\doteq
C(y),\qquad y=\beta x>0.  \label{newequation 2}
\end{equation}%
The mapping $y\mapsto C(y)$ from $\mathbb{R}^{+}$ to $\mathbb{R}$ is
strictly concave. It satisfies $C(0)=0$ and $\partial _{y}C(0)=(2/6)^{1/2}$.
Therefore, if $\beta \gamma >6$, there is a unique strictly positive
solution $\tilde{y}=\beta \tilde{x}\in \mathbb{R}^{+}$ to (\ref{newequation
2}), whereas no strictly positive solution exists when $\beta \gamma <6$.
Since $\mathfrak{g}(0)$ could be negative in some cases and $\mathfrak{g}%
\left( x\right) $ diverges exponentially to $-\infty $ as $x\rightarrow
\infty $, the cardinality of the set of strictly positive solutions to (\ref%
{BCS gap equationbis}) is at most two if $\beta \gamma >6$, and at most one
if $\beta \gamma \leq 6$. By (\ref{derivative1})--(\ref{C}), Inequality (\ref%
{Card}) follows. Finally, note that $\beta \gamma _{1}<2$ and $\beta \gamma
_{2}<2$ yield $\partial _{x_{1}}F_{0}\left( x;u\right) <0$ and $\partial
_{x_{2}}F_{0}\left( x;u\right) <0$ for any non-zero $x\in \mathbb{R}^{2}$
and $u\in \mathbb{R}^{5}$. In this case, the origin $0=(0,0)\in \mathbb{R}%
^{2}$ is the unique maximizer of the even function $F_{0}$.
\end{proof}

Note that further derivatives of $F_{0}\equiv F_{0}\left( \cdot ;u\right) $
are useful to compute its Hessian (\ref{Hessian-example}) at the critical
point $0\in \mathbb{R}^{2}$, which equals 
\begin{equation}
H\left[ F_{0}\right] \left( 0;u\right) =\left( 
\begin{array}{cc}
\partial _{x_{1}}^{2}F_{0}\left( 0;u\right) & 0 \\ 
0 & \partial _{x_{2}}^{2}F_{0}\left( 0;u\right)%
\end{array}%
\right)  \label{Hessian-example-simple}
\end{equation}%
for any $u\in \mathbb{R}^{5}$, where direct evaluation yields 
\begin{eqnarray}
\partial _{x_{1}}^{2}F_{0}\left( 0;u\right) &=&2u_{4}\left( \zeta \left(
\left\vert u_{1}-u_{3}\right\vert ,\left\vert u_{2}\right\vert
,u_{3},u_{4}\right) -1\right) ,  \label{derivativesecond1} \\
\partial _{x_{2}}^{2}F_{0}\left( 0;u\right) &=&2u_{5}\left( \zeta \left(
\left\vert u_{2}\right\vert ,\left\vert u_{1}-u_{3}\right\vert
,-u_{3},u_{5}\right) -1\right) .  \label{derivativesecond2}
\end{eqnarray}
Comparing these equalities with (\ref{derivative1})--(\ref{derivative2}), we
observe that by choosing the parameter(s)%
\begin{equation}
u_{4}=\gamma _{1}=\frac{2\left\vert u_{1}-u_{3}\right\vert }{\sinh \left(
\beta \left\vert u_{1}-u_{3}\right\vert \right) }\left( \mathrm{e}^{\beta
u_{3}}\cosh \left( \beta \left\vert u_{2}\right\vert \right) +\cosh \left(
\beta \left\vert u_{1}-u_{3}\right\vert \right) \right) >0  \label{eq u4}
\end{equation}%
and/or 
\begin{equation}
u_{5}=\gamma _{2}=\frac{2\left\vert u_{2}\right\vert }{\sinh \left( \beta
\left\vert u_{2}\right\vert \right) }\left( \mathrm{e}^{-\beta u_{3}}\cosh
\left( \beta \left\vert u_{1}-u_{3}\right\vert \right) +\cosh \left( \beta
\left\vert u_{2}\right\vert \right) \right) >0  \label{eq u5}
\end{equation}%
one readily establishes the existence of parameters $u\in \mathbb{R}^{5}$
such that one or both of the second derivatives (\ref{derivativesecond1})
and (\ref{derivativesecond2}) vanish. This implies that the corank of the
Hessian of $F_{0}$ at the critical point $0\in \mathbb{R}^{2}$ can take any
value in $\left\{ 0,1,2\right\} $, depending on the choice of the parameter
vector $u\in \mathbb{R}^{5}$, i.e., 
\begin{equation}
r\doteq \dim \ker H\left[ F_{0}\right] \left( 0;u\right) \in \left\{
0,1,2\right\} .  \label{corankbis}
\end{equation}

To apply the catastrophe theory reviewed in Section \ref{Catastrophe Theory}%
, the function $F_{0}$ must be $\mathbb{Z}_{2}$-transversal (see Definition %
\ref{defstable copy(1)}). We need in particular the following derivatives,
given here explicitly:%
\begin{eqnarray}
\partial _{u_{1}}F_{0}\left( x;u\right) &=&1+2\zeta \left(
g_{x_{1}},h_{x_{2}},u_{3},u_{1}-u_{3}\right)  \label{transversal1} \\
\partial _{u_{2}}F_{0}\left( x;u\right) &=&2\zeta \left(
h_{x_{2}},g_{x_{1}},-u_{3},u_{2}\right)  \label{transversal2} \\
\partial _{u_{3}}F_{0}\left( x;u\right) &=&2\zeta \left(
g_{x_{1}},h_{x_{2}},u_{3},u_{3}-u_{1}\right) -\frac{\cosh \left( \beta
g_{x_{1}}\right) }{\left( \mathrm{e}^{\beta u_{3}}\cosh \left( \beta
h_{x_{2}}\right) +\cosh \left( \beta g_{x_{1}}\right) \right) }
\label{transversal3} \\
\partial _{u_{4}}F_{0}\left( x;u\right) &=&x_{1}^{2}\left( 2\zeta \left(
g_{x_{1}},h_{x_{2}},u_{3},u_{4}\right) -1\right)  \label{transversal4} \\
\partial _{u_{5}}F_{0}\left( x;u\right) &=&x_{2}^{2}\left( 2\zeta \left(
h_{x_{2}},g_{x_{1}},-u_{3},u_{5}\right) -1\right)  \label{transversal5}
\end{eqnarray}%
with the function $\zeta $ defined by (\ref{derivative2}). In particular,
the Taylor expansions of all these derivatives with respect to $x_{1}$ and $%
x_{2}$ can be computed to arbitrary order. For instance, we have the
following result:

\begin{lemma}
\label{lemma cardinality copy(1)}\mbox{  }\newline
Let $u\in \mathbb{R}^{5}$ be such that the Hessian of $F_{0}$ at the
critical point $0\in \mathbb{R}^{2}$ has corank $r=2$ (see (\ref{corankbis}%
)). Then, 
\begin{eqnarray*}
\partial _{u_{4}}F_{0}\left( x;u\right) &=&x_{1}^{2}-C_{1}x_{1}^{2}x_{2}^{2}+%
\mathcal{O}\left( x_{1}^{4}+x_{1}^{2}x_{2}^{4}\right) , \\
\partial _{u_{5}}F_{0}\left( x;u\right) &=&x_{2}^{2}-C_{2}x_{1}^{2}x_{2}^{2}+%
\mathcal{O}\left( x_{2}^{4}+x_{2}^{2}x_{1}^{4}\right) ,
\end{eqnarray*}%
for some explicitly computable, strictly positive constants $C_{1},C_{2}\in 
\mathbb{R}^{+}$.
\end{lemma}

\begin{proof}
Combining Equations (\ref{derivativesecond1})--(\ref{derivativesecond2}), (%
\ref{transversal4})--(\ref{transversal5}) and the corank condition $r=2$
together with Taylor expansions and the parity of the functions, we compute
that 
\begin{eqnarray*}
\partial _{u_{4}}F_{0}\left( x;u\right)
&=&x_{1}^{2}+x_{1}^{2}x_{2}^{2}\left( \partial _{x_{2}}^{2}\left\{ \zeta
\left( g_{x_{1}},h_{x_{2}},u_{3},u_{4}\right) \right\}
|_{x_{1},x_{2}=0}\right) +\mathcal{O}\left(
x_{1}^{4}+x_{1}^{2}x_{2}^{4}\right) , \\
\partial _{u_{5}}F_{0}\left( x;u\right)
&=&x_{2}^{2}+x_{1}^{2}x_{2}^{2}\left( \partial _{x_{1}}^{2}\left\{ \zeta
\left( h_{x_{2}},g_{x_{1}},-u_{3},u_{5}\right) \right\}
|_{x_{1},x_{2}=0}\right) +\mathcal{O}\left(
x_{2}^{4}+x_{2}^{2}x_{1}^{4}\right) .
\end{eqnarray*}%
Explicit computations shows that, for any constants $D,C,\beta \in \mathbb{R}%
^{+}$ and $\alpha _{1},\alpha _{2}\in \mathbb{R}$, 
\begin{multline*}
\left. \partial _{x}^{2}\left\{ \left( D\cosh \left( \beta \sqrt{\alpha
_{1}^{2}+\alpha _{2}^{2}x^{2}}\right) +C\right) ^{-1}\right\} \right\vert
_{x=0} \\
=-\frac{2\beta \alpha _{2}^{2}D\left\vert \alpha _{1}\right\vert ^{-1}\left(
2C\sinh \left( \beta \left\vert \alpha _{1}\right\vert \right) +D\sinh
\left( 2\beta \left\vert \alpha _{1}\right\vert \right) \right) }{2C\left(
3D^{2}+2C^{2}\right) +3D\left( D^{2}+4C^{2}\right) \cosh \left( \beta
\left\vert \alpha _{1}\right\vert \right) +6CD^{2}\cosh \left( 2\beta
\left\vert \alpha _{1}\right\vert \right) +D^{3}\cosh \left( 3\beta
\left\vert \alpha _{1}\right\vert \right) },
\end{multline*}%
which implies that 
\begin{equation*}
C_{1}\doteq \partial _{x_{2}}^{2}\left\{ \zeta \left(
g_{x_{1}},h_{x_{2}},u_{3},u_{4}\right) \right\} |_{x_{1},x_{2}=0}<0\quad 
\text{and}\quad C_{2}\doteq \partial _{x_{1}}^{2}\left\{ \zeta \left(
h_{x_{2}},g_{x_{1}},-u_{3},u_{5}\right) \right\} |_{x_{1},x_{2}=0}<0.
\end{equation*}
\end{proof}

On the one hand, this last lemma implies that, in the case of corank $r=2$,
the functions $1$, $\partial _{u_{4}}F_{0}(x;u)$, and $\partial
_{u_{5}}F_{0}(x;u)$ are linearly independent in a neighborhood of the
critical point $0\in \mathbb{R}^{2}$. On the other hand, when $r=2$, the
expansion of $F_{0}(x;u)$ is given by%
\begin{multline*}
F_{0}(x;u)=\sum\limits_{n=0}^{\infty }\sum\limits_{m=0}^{\infty
}a_{n,m}\left( u\right) x_{1}^{2n}x_{2}^{2m}=a_{2,0}\left( u\right)
x_{1}^{4}+a_{0,2}\left( u\right) x_{2}^{4}+a_{1,1}\left( u\right)
x_{1}^{2}x_{2}^{2} \\
+\sum\limits_{m=3}^{\infty }a_{0,m}\left( u\right)
x_{2}^{2m}+\sum\limits_{n=3}^{\infty }a_{n,0}\left( u\right)
x_{1}^{2n}+\sum\limits_{\left( n,m\right) \in \mathbb{N}^{2}\backslash
\{1,1\}}^{\infty }a_{n,m}\left( u\right) x_{1}^{2n}x_{2}^{2m}.
\end{multline*}%
If the non-degeneracy conditions $a_{2,0}\left( u\right) ,a_{0,2}\left(
u\right) \neq 0$ and $4a_{2,0}\left( u\right) a_{0,2}\left( u\right) \neq
a_{1,1}\left( u\right) ^{2}$ are for instance satisfied, then the
codimension of $F_{0}(x;u)$ is $3$. As a consequence, under the
non-degeneracy conditions, we conclude from Lemma \ref{lemma cardinality
copy(1)} that $F_{0}\left( x;u\right) $ is $\mathbb{Z}_{2}$-transversal germ
at the origin $0\in \mathbb{R}^{2}$. Note that explicit computations for all
parameters $u\in \mathbb{R}^{5}$ yield the following expressions: 
\begin{eqnarray*}
a_{0,2}\left( u\right) &=&\frac{\beta u_{2}^{-2}u_{5}^{4}\cosh \left( \beta
\left\vert u_{2}\right\vert \right) -\left\vert u_{2}\right\vert
^{-3}u_{5}^{4}\sinh \left( \beta \left\vert u_{2}\right\vert \right) }{%
8\left( \cosh \left( \beta \left\vert u_{2}\right\vert \right) +\mathrm{e}%
^{-\beta u_{3}}\cosh \left( \beta \left\vert u_{1}-u_{3}\right\vert \right)
\right) } \\
&&\qquad \qquad \qquad \qquad \qquad -\frac{\beta u_{5}^{4}u_{2}^{-2}\sinh
^{2}\left( \beta \left\vert u_{2}\right\vert \right) }{8\left( \cosh \left(
\beta \left\vert u_{2}\right\vert \right) +\mathrm{e}^{-\beta u_{3}}\cosh
\left( \beta \left\vert u_{1}-u_{3}\right\vert \right) \right) ^{2}}, \\
a_{2,0}\left( u\right) &=&\frac{\mathrm{e}^{-2\beta u_{3}}\beta
u_{4}^{4}\left( u_{1}-u_{3}\right) ^{-2}\left( \sinh ^{2}\left( \beta
\left\vert u_{1}-u_{3}\right\vert \right) \right) }{8\left( \cosh \left(
\beta \left\vert u_{2}\right\vert \right) +\mathrm{e}^{-\beta u_{3}}\cosh
\left( \beta \left\vert u_{1}-u_{3}\right\vert \right) \right) ^{2}} \\
&&\qquad -\frac{\mathrm{e}^{-\beta u_{3}}\left( \beta u_{4}^{4}\left(
u_{1}-u_{3}\right) ^{-2}\cosh \left( \beta \left\vert u_{1}-u_{3}\right\vert
\right) -u_{4}^{4}\left\vert u_{1}-u_{3}\right\vert ^{-3}\sinh \left( \beta
\left\vert u_{1}-u_{3}\right\vert \right) \right) }{8\left( \cosh \left(
\beta \left\vert u_{2}\right\vert \right) +\mathrm{e}^{-\beta u_{3}}\cosh
\left( \beta \left\vert u_{1}-u_{3}\right\vert \right) \right) }, \\
a_{1,1}\left( u\right) &=&\frac{1}{4}\frac{\beta
u_{4}^{2}u_{5}^{2}\left\vert u_{2}\right\vert ^{-1}\left\vert
u_{1}-u_{3}\right\vert ^{-1}\mathrm{e}^{-\beta u_{3}}\sinh \left( \beta
\left\vert u_{2}\right\vert \right) \sinh \left( \beta \left\vert
u_{1}-u_{3}\right\vert \right) }{\left( \cosh \left( \beta \left\vert
u_{2}\right\vert \right) +\mathrm{e}^{-\beta u_{3}}\cosh \left( \beta
\left\vert u_{1}-u_{3}\right\vert \right) \right) ^{2}}.
\end{eqnarray*}

Writing explicit asymptotics for the three derivatives (\ref{transversal1}%
)--(\ref{transversal3}) under arbitrary parameters is computationally
tedious and offers little additional insight for our present purpose. Rather
than providing an exhaustive analysis of this specific model, our aim is to
illustrate the application of catastrophe theory in a pedagogical manner. We
therefore present two concrete examples with explicit parameter choices:
first, a case of corank $r=1$, followed by a case of corank $r=2$, which
represents the more singular and intricate scenario.

\begin{example}[corank $r=1$]
\label{example r=1}\mbox{  }\newline
Let $\beta =1$, $u_{1}=u_{2}=0$, and $u_{5}=0.1$. Analytical and numerical
computations show that there exists a unique parameter pair $u_{3}\simeq
0.749$ and $u_{4}\simeq 6.221$ satisfying 
\begin{equation*}
\partial _{x_{1}}^{2}F_{0}\left( 0;u\right) =0\qquad \text{and}\qquad
\partial _{x_{1}}^{4}F_{0}\left( 0;u\right) =0.
\end{equation*}%
Additionally, for $\beta \leq 1$, the variational problem (\ref{solution
variational problem}) admits $(0,0)$ as its unique solution, whereas for $%
\beta >1$ in a neighborhood of $1$, a non-trivial solution $(y,0)$ exists
for some $y\neq 0$. Note that the corank is $r=1$ with $\partial
_{x_{2}}^{2}F_{0}(0;u)<0$ (see (\ref{corankbis})), and%
\begin{equation*}
F_{0}\left( x_{1},0;u\right) -F_{0}\left( 0,0;u\right) =\kappa x_{1}^{6}+%
\mathcal{O}\left( x_{1}^{8}\right)
\end{equation*}%
with $\kappa \simeq -15.56<0$. Compare with Theorem \ref{theofin1bis} (here, 
$k=3$). Furthermore,%
\begin{eqnarray*}
\partial _{u_{1}}F_{0}\left( x_{1},0;u\right) &\simeq
&0.759+1.807\,x_{1}^{4}+\mathcal{O}\left( x_{1}^{6}\right) , \\
\partial _{u_{3}}F_{0}\left( x_{1},0;u\right) &\simeq
&-0.139-3.860x_{1}^{2}+10.200x_{1}^{4}+\mathcal{O}\left( x_{1}^{6}\right) ,
\\
\partial _{u_{4}}F_{0}\left( x_{1},0;u\right) &=&x_{1}^{2}+\mathcal{O}\left(
x_{1}^{6}\right) , \\
\partial _{u_{5}}F_{0}\left( x_{1},0;u\right) &=&\partial
_{u_{2}}F_{0}\left( x_{1},0;u\right) =0.
\end{eqnarray*}%
In particular, the constant germ $1$ and $\partial _{u_{4}}F_{0}(x;u)$,
together with either $\partial _{u_{1}}F_{0}\left( x;u\right) $ or $\partial
_{u_{3}}F_{0}\left( x;u\right) $, project onto a linear basis of the local
algebra $\mathcal{E}_{1}(\mathbb{Z}_{2})/T_{\mathcal{O}_{F_{0}}}^{\func{ext}%
}\equiv \mathrm{span}_{\mathbb{R}}\{1,x_{1}^{2},x_{1}^{4}\}$. Consequently, $%
F_{0}$ constitutes a $\mathbb{Z}_{2}$-transversal unfolding at $0\in \mathbb{%
R}^{2}$ in the sense of Definition \ref{defstable copy(1)}.
\end{example}

\begin{example}[corank $r=2$]
\label{example r=2}\mbox{  }\newline
Let $\beta =1$, $u_{1}=u_{2}=0$, and $u_{3}=0.5$, with $u_{4}\simeq 5.328$
and $u_{5}\simeq 3.368$ being the solutions to (\ref{eq u4}) and (\ref{eq u5}%
) at $\beta =1$. The Taylor expansion of $F_{0}(x;u)$ around $%
x=(x_{1},x_{2})=(0,0)$ yields%
\begin{equation}
F_{0}\left( x;u\right) -F_{0}\left( 0;u\right) =-(\kappa
_{1}x_{1}^{4}+\kappa _{2}x_{1}^{2}x_{2}^{2}+\kappa _{3}x_{2}^{4})+\mathcal{O}%
\left( x_{1}^{2}x_{2}^{2}\left(
x_{1}^{2}+x_{2}^{2}+x_{1}^{2}x_{2}^{2}\right) +x_{1}^{6}+x_{2}^{6}\right)
\label{order4}
\end{equation}%
with $\kappa _{1}\simeq 1.795$, $\kappa _{2}\simeq 17.944$ and $\kappa
_{3}\simeq 2.488$. Compare with Theorem \ref{theofin1bis}. Furthermore,%
\begin{eqnarray*}
\partial _{u_{1}}F_{0}\left( x;u\right) &\simeq
&0.812+0.126x_{1}^{2}+0.632x_{2}^{2}-3.794x_{1}^{2}x_{2}^{2}+\mathcal{O}%
\left( x_{1}^{4}+x_{2}^{4}\right) \\
\partial _{u_{2}}F_{0}\left( x;u\right) &=&0 \\
\partial _{u_{3}}F_{0}\left( x;u\right) &\simeq
&-0.218-3.290x_{1}^{2}+0.736x_{2}^{2}+7.162\,x_{1}^{2}x_{2}^{2}+\mathcal{O}%
\left( x_{1}^{4}+x_{2}^{4}\right) , \\
\partial _{u_{4}}F_{0}\left( x;u\right) &\simeq
&x_{1}^{2}-6.736x_{1}^{2}x_{2}^{2}+\mathcal{O}\left(
x_{1}^{4}+x_{1}^{2}x_{2}^{4}\right) , \\
\partial _{u_{5}}F_{0}\left( x;u\right) &\simeq
&x_{2}^{2}-10.656x_{1}^{2}x_{2}^{2}+\mathcal{O}\left(
x_{1}^{4}+x_{1}^{2}x_{2}^{4}\right) ,
\end{eqnarray*}
Since $4\kappa _{1}\kappa _{3}-\kappa _{2}^{2}\simeq -304.123\neq 0$, the $%
4^{\text{ th}}$-order term $g(x)=-(\kappa _{1}x_{1}^{4}+\kappa
_{2}x_{1}^{2}x_{2}^{2}+\kappa _{3}x_{2}^{4})$ in (\ref{order4}) is
non-degenerate, in the sense that it can be transformed via a $\mathbb{Z}%
_{2}^{2}$-invariant diffeomorphism into a polynomial normal form $%
-(x_{1}^{4}+\alpha x_{1}^{2}x_{2}^{2}+x^{4})$ with $\alpha \in \mathbb{R}%
\backslash \{-2,2\}$. See Theorem \ref{theofin1bis}. Moreover, by direct
calculations, for any mutually distinct $i,j,k\in \{1,3,4,5\}$, 
\begin{equation*}
\mathcal{E}_{2}(\mathbb{Z}_{2}^{2})=T_{\mathcal{O}_{F_{0}}}^{\func{ext}%
}+\langle 1,\partial _{u_{i}}F_{0}(x;u),\partial _{u_{j}}F_{0}(x;u),\partial
_{u_{k}}F_{0}(x;u)\rangle _{\mathbb{R}}.
\end{equation*}
\end{example}

\subsubsection{Example of Local Maximizers for Perturbed Systems and Corank $%
2$\label{Section calcul}}

Having Corollaries \ref{theofin1 copy(4)}, \ref{theofin1-pertubed} and
Example \ref{example r=2} in mind, we investigate the local maximizers of
the unfolding%
\begin{equation}
G\left( x;v\right) \doteq -\left( x_{1}^{4}+\left( v_{3}+\alpha \right)
x_{1}^{2}x_{2}^{2}+x_{2}^{4}+v_{1}x_{1}^{2}+v_{2}x_{2}^{2}\right)
\label{function G}
\end{equation}%
defined for small $x=(x_{1},x_{2})\in \left[ -1,1\right] ^{2}$, small
parameter vectors $v=(v_{1},v_{2},v_{3})\in \mathbb{R}^{3}$ and fixed $%
\alpha \in (2,\infty )$. Note that $\alpha \simeq 8.491$ in Corollary \ref%
{theofin1 copy(4)}, and restricting the domain to $x\in \left[ -1,1\right]
^{2}$ is fully justified by (\ref{selfconsistency eq simple}). Assume that $%
v_{3}$ is sufficiently small such that $a\doteq (v_{3}+\alpha )\in (2,\infty
)$. Note that%
\begin{eqnarray*}
\partial _{x_{1}}G\left( x;v\right) &=&-2x_{1}\left(
v_{1}+ax_{2}^{2}+2x_{1}^{2}\right) , \\
\partial _{x_{2}}G\left( x;v\right) &=&-2x_{2}\left(
v_{2}+ax_{1}^{2}+2x_{2}^{2}\right) .
\end{eqnarray*}%
A straightforward analysis of these functions reveals up to nine possible
critical points $(x_{1},x_{2})$ depending on the parameters $v_{1},v_{2}\in 
\mathbb{R}$: the trivial solution $(0,0)$, the four off-axis solutions
satisfying%
\begin{equation}
x_{1}^{2}=\frac{2v_{1}-av_{2}}{\left( a^{2}-4\right) }\qquad \text{and}%
\qquad x_{2}^{2}=\frac{2v_{2}-av_{1}}{\left( a^{2}-4\right) }
\label{sdsdsdsssdd}
\end{equation}%
and the two axial pairs given by either 
\begin{equation*}
x_{1}^{2}=-v_{1}/2,\ x_{2}=0\quad \text{or}\quad x_{1}=0,\
x_{2}^{2}=-v_{2}/2.
\end{equation*}%
A direct analysis of the Hessian (\ref{Hessian00}) of $G$ (when $a^{2}>4$)
shows that, when they exist, the possible critical points solution to (\ref%
{sdsdsdsssdd}) are always saddle points. So, we can discard them for
simplicity. The study of the other possible critical points as local
maximizers of the unfolding (\ref{function G}) for sufficiently small real
parameters $v_{1},v_{2},v_{3}$ is given below:

\begin{description}
\item[Case 1:] $v_{1}>0$ and $v_{2}>0$. Then, $(0,0)$ is the unique critical
point of (\ref{function G}), and the unique global maximizer.

\item[Case 2:] $v_{1}<0$ and $v_{2}\geq 0$. Then, $(0,0)$ and $(\pm \sqrt{%
-v_{1}/2},0)$ are critical points. $(0,0)$ is not a local maximizer of (\ref%
{function G}), while $(\pm \sqrt{-v_{1}/2},0)$ are the global maximizers of (%
\ref{function G}).

\item[Case 3:] $v_{1}\geq 0$ and $v_{2}<0$. Then $(0,0)$ and $(0,\pm \sqrt{%
-v_{2}/2})$ are critical points. $(0,0)$ is not a local maximizer of (\ref%
{function G}), while $(0,\pm \sqrt{-v_{2}/2})$ are the global maximizers of (%
\ref{function G}).

\item[Case 4:] If $v_{1}<0$ and $v_{2}<0$, then $(0,0)$, $(\pm \sqrt{-v_{1}/2%
},0)$ and $(0,\pm \sqrt{-v_{2}/2})$ are critical points. If $|v_{1}|>|v_{2}|$%
, $(\pm \sqrt{-v_{1}/2},0)$ are the global maxima of (\ref{function G}).
Mutatis mutandis when $|v_{1}|<|v_{2}|$. If $|v_{1}|=|v_{2}|$, then $(\pm 
\sqrt{-v_{1}/2},0)$ and $(0,\pm \sqrt{-v_{2}/2})$ are the global maxima of (%
\ref{function G}).
\end{description}

In view of Corollary \ref{theofin1 copy(4)}, Case 1 corresponds to a normal
(non-superconducting and non-supermagnetic) phase, whereas Cases 2 and 3
represent superconducting and supermagnetic phases, respectively. Case 4
allows for the coexistence of superconducting and/or supermagnetic phases;
in particular, the symmetric condition $|v_{1}|=|v_{2}|$ defines the
critical point where both phases simultaneously exist.

\subsection{General Technical Results\label{Technical}}

In this subsection, we focus primarily on technical results regarding
real-valued functions on $\mathbb{R}^{d}$. Only Theorem \ref{th Rudin legal}
departs from this setting, addressing instead a property of positive Borel
measures on $\mathbb{R}^{d}$.

\subsubsection{Gradients, Jacobian matrices and Hessians}

For any fixed dimension $d\in \mathbb{N}$, $\mathbb{R}^{d}$ is canonically
viewed here as a real Hilbert space, the scalar product of which is the
euclidean one. In particular, $\mathbb{R}^{d}$ is identified with its dual.
Given $d\in \mathbb{N}$ and $x\in \mathbb{R}^{d}$, for any function $f:%
\mathbb{R}^{d}\rightarrow \mathbb{R}$ of class $C^{2}$, 
\begin{equation}
\vec{\nabla}f\left( x\right) \doteq \left( 
\begin{array}{c}
\partial _{x_{1}}f\left( x\right) \\ 
\vdots \\ 
\partial _{x_{d}}f\left( x\right)%
\end{array}%
\right) \in \mathbb{R}^{d}  \label{gradiant}
\end{equation}%
denotes its gradient, while its Hessian is given by 
\begin{equation}
H\left[ f\right] \left( x\right) \doteq \left( 
\begin{array}{cccc}
\partial _{x_{1}}^{2}f\left( x\right) & \partial _{x_{1}}\partial
_{x_{2}}f\left( x\right) & \cdots & \partial _{x_{1}}\partial
_{x_{d}}f\left( x\right) \\ 
\partial _{x_{2}}\partial _{x_{1}}f\left( x\right) & \partial
_{x_{2}}^{2}f\left( x\right) & \cdots & \partial _{x_{2}}\partial
_{x_{d}}f\left( x\right) \\ 
\vdots & \vdots & \ddots & \vdots \\ 
\partial _{x_{d}}\partial _{x_{1}}f\left( x\right) & \partial
_{x_{d}}\partial _{x_{2}}f\left( x\right) & \cdots & \partial
_{x_{d}}^{2}f\left( x\right)%
\end{array}%
\right) \in \mathcal{B}\left( \mathbb{R}^{d}\right) .  \label{Hessian00}
\end{equation}%
For a differentiable vector-valued function $\phi =(\phi _{1},\ldots ,\phi
_{d}):\mathbb{R}^{d}\rightarrow \mathbb{R}^{d}$, its Jacobian matrix at $%
x\in \mathbb{R}^{d}$ is denoted by%
\begin{equation}
J_{\phi }\left( x\right) \doteq \left( 
\begin{array}{ccc}
\partial _{x_{1}}\phi _{1}\left( x\right) & \cdots & \partial _{x_{d}}\phi
_{1}\left( x\right) \\ 
\vdots & \ddots & \vdots \\ 
\partial _{x_{1}}\phi _{d}\left( x\right) & \cdots & \partial _{x_{d}}\phi
_{d}\left( x\right)%
\end{array}%
\right) \in \mathcal{B}\left( \mathbb{R}^{d}\right) .  \label{Jacobian}
\end{equation}%
From (\ref{Hessian00})--(\ref{Jacobian}) combined with Clairaut's theorem,
for any function $f:\mathbb{R}^{d}\rightarrow \mathbb{R}$ of class $C^{2}$
at some point $x\in \mathbb{R}^{d}$ ($d\in \mathbb{N}$),%
\begin{equation}
H\left[ f\right] \left( x\right) =J_{\vec{\nabla}f}\left( x\right) ,\qquad
x\in \mathbb{R}^{d}.  \label{sdsdsdsdsds}
\end{equation}%
Furthermore, for $f:\mathbb{R}^{d}\rightarrow \mathbb{R}$ and $\phi =(\phi
_{1},\ldots ,\phi _{d}):\mathbb{R}^{d}\rightarrow \mathbb{R}^{d}$, both of
class $C^{2}$ at their respective arguments, the chain rule gives 
\begin{equation}
H\left[ f\circ \phi \right] \left( x\right) =J_{\phi }\left( x\right) ^{\top
}H\left[ f\right] \left( \phi \left( x\right) \right) J_{\phi }\left(
x\right) +\sum_{i=1}^{d}\left. \partial _{x_{i}}f\right\vert _{\phi \left(
x\right) }H\left[ \phi _{i}\right] \left( x\right) ,  \label{chain rule}
\end{equation}%
where $A^{\top }$ denotes the transpose of a matrix $A$.

\subsubsection{The Hessian of Convex Functions\label{Hessian}}

For convex $C^{2}$ functions $f$, the Hessian $H[f](x)$ at any $x\in \mathbb{%
R}^{d}$ is positive semi-definite, i.e., $H[f](x)\in \mathcal{B}(\mathbb{R}%
^{d})^{+}$. If $f$ is the pressure of some thermodynamic system depending on 
$d$ external parameters, then $H[f](x)$ refers to the so-called normal
fluctuations of the extensive quantities associated with the parameter
vector $x\in \mathbb{R}^{d}$.

In general, the pressure of finite-volume systems are smooth functions, but
at infinite volume they are only continuous functions of external
parameters. However, even in this case, it is possible to give a precise
mathematical sense of Hessians of such functions. Indeed, in statistical
physics, infinite-volume pressures are usually pointwise limits of smooth
and convex finite-volume ones. More generally, every convex function $%
f:U\rightarrow \mathbb{R}$ defined on an open convex domain $U\subseteq 
\mathbb{R}^{d}$ is the pointwise limit of a sequence of smooth convex
functions. This property can be shown via convolution with a smooth,
compactly supported, non-negative, radially symmetric and normalized
mollifier $\eta :\mathbb{R}^{d}\rightarrow \mathbb{R}$. Define indeed $\eta
_{\varepsilon }(x)\doteq \varepsilon ^{-d}\eta (\varepsilon ^{-1}x)$ for $%
x\in \mathbb{R}^{d}$ and $\varepsilon \in \mathbb{R}^{+}$ as well as the
smooth convex function $f_{\varepsilon }\doteq f\ast \eta _{\varepsilon }$.
Then, $f$ is the pointwise limit of $f_{\varepsilon }$ as $\varepsilon
\rightarrow 0^{+}$; see Step 2 in the proof of Proposition \ref{prop op-val
convex}.

Using such a property, one can define Lebesgue-almost everywhere (a.e.) the
Hessian of any convex real-valued functions on $\mathbb{R}^{d}$. Below, $%
B_{r}(x)\subseteq \mathbb{R}^{d}$ is the open ball of radius $r\in \mathbb{R}%
^{+}$ centered at $x\in \mathbb{R}^{d}$ and $|B_{r}(x)|$ denotes its volume.

\begin{theorem}[Hessian of convex functions]
\label{th Hess cont conv}\mbox{ }\newline
Let $d\in \mathbb{N}$. Take a sequence $(f_{n})_{n\in \mathbb{N}}$ of convex
and smooth functions $f_{n}:\mathbb{R}^{d}\rightarrow \mathbb{R}$ converging
pointwise to a (convex) function $f:\mathbb{R}^{d}\rightarrow \mathbb{R}$.
Pick some continuous cutoff function $\chi :\mathbb{R}\rightarrow \mathbb{[}%
0,1\mathbb{]}$ and any function $a:\mathbb{R}^{+}\rightarrow \mathbb{R}^{+}$
satisfying 
\begin{equation}
\chi \left( \left( -\infty ,-1\right) \right) =\left\{ 1\right\} ,\qquad
\chi \left( \left( 1,\infty \right) \right) =\left\{ 0\right\} \qquad \text{%
and}\quad \lim_{r\rightarrow 0^{+}}ra\left( r\right) =\infty .
\label{conditions}
\end{equation}%
Then, for $x\in \mathbb{R}^{d}$ Lebesgue-a.e., the following double limit
exists and only depends\footnote{%
I.e., it does not dependent upon the particular choice of the sequence $%
(f_{n})_{n\in \mathbb{R}}$ and the functions $\chi :\mathbb{R}\rightarrow 
\mathbb{[}0,1\mathbb{]}$ and $a:\mathbb{R}^{+}\rightarrow \mathbb{R}^{+}$
satisfying (\ref{conditions}).} upon $f$:%
\begin{equation}
\lim_{r\rightarrow 0^{+}}\lim_{n\rightarrow \infty }\left\vert B_{r}\left(
x\right) \right\vert ^{-1}\int_{\mathbb{R}^{d}}\chi \left( a\left( r\right)
\left( \left\Vert y-x\right\Vert _{\mathbb{R}^{d}}-r\right) \right) H\left[
f_{n}\right] \left( y\right) \mathrm{d}^{d}y\doteq H\left[ f\right] \left(
x\right) \in \mathcal{B}\left( \mathbb{R}^{d}\right) ^{+}.
\label{def hessian}
\end{equation}%
In particular, the above limit defines a Borel measurable function $H[f]:%
\mathbb{R}^{d}\rightarrow \mathcal{B}(\mathbb{R}^{d})^{+}$ Lebesgue-a.e,
named the Hessian of the convex function $f$.
\end{theorem}

Under assumptions of this theorem, remark that, when the limit function $f$
is of class $C^{2}$ at $x\in \mathbb{R}^{d}$ and 
\begin{equation}
\lim_{n\rightarrow \infty }H\left[ f_{n}\right] \left( x+y\right) =H\left[ f%
\right] \left( x+y\right) \ ,\qquad y\in \left( -\delta ,\delta \right) ^{d},
\label{property}
\end{equation}%
for some strictly positive parameter $\delta \in \mathbb{R}^{+}$, the
Hessian $H\left[ f\right] $ being well-defined by (\ref{Hessian00}), one
verifies that 
\begin{equation*}
\lim_{r\rightarrow 0^{+}}\lim_{n\rightarrow \infty }\left\vert B_{r}\left(
x\right) \right\vert ^{-1}\int_{\mathbb{R}^{d}}\chi \left( a\left( r\right)
\left( \left\Vert y-x\right\Vert _{\mathbb{R}^{d}}-r\right) \right) H\left[
f_{n}\right] \left( y\right) \mathrm{d}^{d}y=H\left[ f\right] \left(
x\right) \in \mathcal{B}\left( \mathbb{R}^{d}\right) ^{+},
\end{equation*}%
which is not only a definition like in Equation (\ref{def hessian}). This
equality is a consequence of the mean value theorem and Lebesgue's dominated
convergence theorem. Condition (\ref{property}) is always satisfied if $%
f_{n} $ is the mollified function $f_{\varepsilon _{n}}\doteq f\ast \eta
_{\varepsilon _{n}}$ with $\varepsilon _{n}\rightarrow 0^{+}$ as $%
n\rightarrow \infty $, because $H[f_{\varepsilon _{n}}]=H[f]\ast \eta
_{\varepsilon _{n}}$.

The Alexandrov theorem states that every convex function $f:U\rightarrow 
\mathbb{R}$ defined on an open convex domain $U\subseteq \mathbb{R}^{d}$ has
a second derivative Lebesgue-a.e. and one can then check that the Hessian of 
$f$ is a Borel measurable function $H[f]:\mathbb{R}^{d}\rightarrow \mathcal{B%
}(\mathbb{R}^{d})^{+}$. As a consequence, Theorem \ref{th Hess cont conv}
can be viewed as a modified version of the Alexandrov theorem, which gives
an explicit way to compute the Hessian of convex functions. Its proof is
given at the end of this section. We first need preliminary observations as
well as some technical results. We start with the following elementary
definition:

\begin{definition}[Positive operator-valued measures]
\mbox{ }\newline
Let $(M,\mathfrak{A)}$ be any measurable space\footnote{%
I.e., $\mathfrak{A}$ is a $\sigma $-algebra over the nonempty set $M$.}.
Take a (real or complex) Hilbert space $\mathcal{X}$. The mapping $\mathbf{%
\mu }:\mathfrak{A}\rightarrow \mathcal{B}(\mathcal{X})$ is a positive
operator-valued measure\ if, for all $x\in \mathcal{X}$, the mapping $%
\mathbf{\mu }_{x}\doteq \left\langle x,\mathbf{\mu }(\cdot )x\right\rangle _{%
\mathcal{X}}$ from $\mathfrak{A}$\ to $\mathbb{R}$ is a positive measure.
\end{definition}

Any positive operator-valued measure $\mathbf{\mu }:\mathfrak{A}\rightarrow 
\mathcal{B}(\mathcal{X})$ obviously ranges over positive operators, i.e., $%
\mathbf{\mu }(\Omega )\in \mathcal{B}(\mathcal{X})^{+}$ for every Borel set $%
\Omega \in \mathfrak{A}$. Moreover, $\mathbf{\mu }$ is additive and
monotonically increasing. Observe also that, for any fixed positive
operator-valued measure $\mathbf{\mu }:\mathfrak{A}\rightarrow \mathcal{B}(%
\mathcal{X})$, the family of finite positive measures $\{\mathbf{\mu }%
_{x}\}_{x\in \mathcal{X}}$ has the following three elementary properties:

\begin{enumerate}
\item[i.)] For all $x\in \mathcal{X}$ and $\alpha \in \mathbb{C}$, $\mathbf{%
\mu }_{\alpha x}=|\alpha |^{2}\mathbf{\mu }_{x}$.

\item[ii.)] For any Borel set $\Omega \in \mathfrak{A}$, there is some
positive constant $C\in (0,\infty )$ such that, for all $x\in \mathcal{X}$, $%
\mathbf{\mu }_{x}(\Omega )\leq C\left\Vert x\right\Vert _{\mathcal{X}}^{2}$.

\item[iii.)] For all $x,y\in \mathcal{X}$ and all $\Omega \in \mathfrak{A}$,
the so-called parallelogram identity holds:%
\begin{equation*}
\mathbf{\mu }_{x+y}\left( \Omega \right) +\mathbf{\mu }_{x-y}\left( \Omega
\right) =2\mathbf{\mu }_{x}\left( \Omega \right) +2\mathbf{\mu }_{y}\left(
\Omega \right) .
\end{equation*}

\item[iv.)] For all $\Omega \in \mathfrak{A}$, the mapping $\mathbf{\mu }%
_{(\cdot )}(\Omega ):\mathcal{X}\rightarrow \mathbb{R}$ is continuous.
\end{enumerate}

\noindent It turns out that a family of positive measures on a measurable
space satisfying these four properties uniquely determines a positive
operator-valued measure:

\begin{lemma}[Characterization of positive operator-valued measures]
\label{lema op-val meas I}\mbox{ }\newline
Let $(M,\mathfrak{A)}$ be any measurable space and $\mathcal{X}$ a (real or
complex) Hilbert space. If $\{\mathbf{\mu }_{x}\}_{x\in \mathcal{X}}$ \ is a
family of positive measures on $(M,\mathfrak{A)}$ satisfying the properties
(i)--(iv) above, then there is a unique positive operator-valued measure $%
\mathbf{\mu }:\mathfrak{A}\rightarrow \mathcal{B}(\mathcal{X})$ such that%
\begin{equation*}
\left\langle x,\mathbf{\mu }\left( \Omega \right) x\right\rangle _{\mathcal{X%
}}=\mathbf{\mu }_{x}\left( \Omega \right) ,\qquad x\in \mathcal{X},\ \Omega
\in \mathfrak{A}.
\end{equation*}
\end{lemma}

\begin{proof}
The proof is presented for complex Hilbert spaces. The real case follows by
identical arguments. Fix a Borel set $\Omega \in \mathfrak{A}$ and define
the mapping $p:\mathcal{X}\rightarrow \mathbb{R}$ by 
\begin{equation*}
p\left( x\right) =\mathbf{\mu }_{x}\left( \Omega \right) ^{1/2},\qquad x\in 
\mathcal{X}.
\end{equation*}%
By the property (iv), $p$ is continuous. By (i), it satisfies the equality 
\begin{equation*}
p\left( \alpha x\right) =\left\vert \alpha \right\vert p\left( x\right)
,\qquad x\in \mathcal{X},\;\alpha \in \mathbb{C},
\end{equation*}%
while one obviously infers from (iii) that 
\begin{equation*}
p\left( x+y\right) ^{2}+p\left( x-y\right) ^{2}=2p\left( x\right)
^{2}+2p\left( y\right) ^{2},\qquad x,y\in \mathcal{X}.
\end{equation*}%
Hence, by the Jordan-von Neumann theorem \cite[Theorem 7.204]%
{BruPedra-textbook}\footnote{\cite[Theorem 7.204]{BruPedra-textbook} is done
for norms, but it can be extended to the seminorm case by taking quotients.}%
, there exists a positive Hermitian bilinear form $B$ on $\mathcal{X}\times 
\mathcal{X}$, i.e., a scalar semiproduct, such that $p(x)=B(x,x)^{1/2}$ for
all $x\in \mathcal{X}$. From the Cauchy-Schwarz inequality together with the
property (ii), one also has 
\begin{equation*}
\left\vert B\left( x,y\right) \right\vert ^{2}\leq B\left( x,x\right)
B\left( y,y\right) =\mathbf{\mu }_{x}\left( \Omega \right) \mathbf{\mu }%
_{y}\left( \Omega \right) \leq C^{2}\left\Vert x\right\Vert _{\mathcal{X}%
}\left\Vert y\right\Vert _{\mathcal{X}},\qquad x,y\in \mathcal{X},
\end{equation*}%
for some positive constant $C\in (0,\infty )$. In other words, $B$ is
bounded. By the Riesz theorem for bounded symmetric bilinear forms \cite[%
Corollary 7.216]{BruPedra-textbook}, there is a unique operator $\mathbf{%
\tilde{\mu}}(\Omega )\in \mathcal{B}(\mathcal{X})$ such that 
\begin{equation*}
B\left( x,y\right) =\left\langle x,\mathbf{\tilde{\mu}}\left( \Omega \right)
y\right\rangle _{\mathcal{X}},\qquad x,y\in \mathcal{X}.
\end{equation*}%
Since $B$ is Hermitian, 
\begin{equation*}
B\left( x,y\right) =\left\langle x,\mathbf{\tilde{\mu}}\left( \Omega \right)
y\right\rangle _{\mathcal{X}}=\left\langle \mathbf{\tilde{\mu}}\left( \Omega
\right) x,y\right\rangle _{\mathcal{X}}=\overline{\left\langle y,\mathbf{%
\tilde{\mu}}\left( \Omega \right) x\right\rangle _{\mathcal{X}}}=\overline{%
B\left( y,x\right) },\qquad x,y\in \mathcal{X},
\end{equation*}%
which implies that $\mathbf{\tilde{\mu}}(\Omega )\in \mathcal{B}(\mathcal{X}%
) $ is a self-adjoint operator. In fact, 
\begin{equation*}
\mathbf{\mu }_{x}(\Omega )=\left\langle x,\mathbf{\tilde{\mu}}(\Omega
)(x\right\rangle \geq 0,\qquad x\in \mathcal{X},
\end{equation*}%
and hence, there is a positive operator-valued measure $\mathbf{\tilde{\mu}}$
such that $\mathbf{\tilde{\mu}}_{x}=\mathbf{\mu }_{x}$ for every $x\in 
\mathcal{X}$. Finally, as $B$ is a scalar semiproduct, observe from the
polarization identity on $B$ that, for all $x,y\in \mathcal{X}$ and $\Omega
\in \mathfrak{A}$,%
\begin{equation*}
\left\langle x,\mathbf{\tilde{\mu}}\left( \Omega \right) y\right\rangle _{%
\mathcal{X}}=\frac{1}{4}\sum\limits_{n=1}^{4}(-i)^{n}\left\langle x+i^{n}y,%
\mathbf{\tilde{\mu}}\left( \Omega \right) (x+i^{n}y)\right\rangle _{\mathcal{%
X}}=\frac{1}{4}\sum\limits_{n=1}^{4}(-i)^{n}\mathbf{\mu }_{x+i^{n}y}\left(
\Omega \right) .
\end{equation*}%
The positive operator-valued measure $\mathbf{\tilde{\mu}}$ is thus clearly
unique.
\end{proof}

\begin{corollary}[Integration of operator-valued measures]
\label{corrollary simple}\mbox{ }\newline
Let $(M,\mathfrak{A)}$ be any measurable space, $\mathcal{X}$ any (real or
complex) Hilbert space and $\mathbf{\mu }:\mathfrak{A}\rightarrow \mathcal{B}%
(\mathcal{X})$ a positive operator-valued measure. Then, for any $\mathfrak{A%
}$-measurable bounded function $g:M\rightarrow \mathbb{C}$, there is a
unique bounded operator denoted by $\int_{M}g(p)\mathbf{\mu }(\mathrm{d}%
p)\in \mathcal{B}(\mathcal{X})$ such that%
\begin{equation*}
\left\langle x,\int_{M}g\left( p\right) \mathbf{\mu }\left( \mathrm{d}%
p\right) x\right\rangle _{\mathcal{X}}=\int_{M}g\left( p\right) \mathbf{\mu }%
_{x}\left( \mathrm{d}p\right) ,\qquad x\in \mathcal{X}.
\end{equation*}
\end{corollary}

\begin{proof}
Fix any $\mathfrak{A}$-measurable bounded function $g:M\rightarrow \mathbb{C}
$. Clearly, $\int_{M}g(p)\mathbf{\mu }(\mathrm{d}p)$ is unique\footnote{%
Use, e.g., the polarization identity.} whenever it exists. Since any $%
\mathfrak{A}$-measurable bounded function $g:M\rightarrow \mathbb{C}$ can be
expressed as a linear combinations of $\mathfrak{A}$-measurable bounded and
positive functions, by linearity, we can assume without loss of generality
that $g$ is itself positive. Define the family $\{\mathbf{\tilde{\mu}}%
_{x}\}_{x\in \mathcal{X}}$ of positive measures on $(M,\mathfrak{A)}$ by 
\begin{equation*}
\mathbf{\tilde{\mu}}_{x}\doteq g\cdot \mathbf{\mu }_{x},\qquad x\in \mathcal{%
X}.
\end{equation*}%
This family inherits the properties (i)--(iv) of $\{\mathbf{\mu }%
_{x}\}_{x\in \mathcal{X}}$. Therefore, by Lemma \ref{lema op-val meas I},
there is a positive operator-valued measure $g\cdot \mathbf{\mu }:\mathfrak{A%
}\rightarrow \mathcal{B}(\mathcal{X})$ satisfying%
\begin{equation*}
\left\langle x,\left( g\cdot \mathbf{\mu }\right) \left( \Omega \right)
x\right\rangle _{\mathcal{X}}=\mathbf{\tilde{\mu}}_{x}\left( \Omega \right)
,\qquad x\in \mathcal{X},\ \Omega \in \mathfrak{A}.
\end{equation*}
In particular, for all $x\in \mathcal{X}$,%
\begin{equation*}
\int_{M}g\left( p\right) \mathbf{\mu }_{x}\left( \mathrm{d}p\right) =\mathbf{%
\tilde{\mu}}_{x}\left( M\right) =\left\langle x,\left( g\cdot \mathbf{\mu }%
\right) \left( M\right) x\right\rangle _{\mathcal{X}},
\end{equation*}%
which means that 
\begin{equation*}
\int_{M}g(p)\mathbf{\mu }(\mathrm{d}p)=(g\cdot \mathbf{\mu })(M).
\end{equation*}
\end{proof}

\noindent Clearly, the mapping $g\mapsto \int_{M}g(p)\mathbf{\mu }(\mathrm{d}%
p)$ in the above corollary is a positive linear transformation.

\begin{proposition}
\label{prop op-val convex}\mbox{ }\newline
Fix $d\in \mathbb{N}$ and a bounded open subset $U\subseteq \mathbb{R}^{d}$.
Let $\mathfrak{U}_{U}$ be the Borel $\sigma $-algebra of $U$. Then, for any
convex function $f:\mathbb{R}^{d}\rightarrow \mathbb{R}$, there is a unique
positive operator-valued measure $\mathbf{\mu }^{f}:\mathfrak{U}%
_{U}\rightarrow \mathcal{B}(\mathbb{R}^{d})$ such that, for all smooth and
compactly supported functions\footnote{%
Any compactly supported function of $g:U\rightarrow \mathbb{R}$ is extended
by $0$ to $\mathbb{R}^{d}$.} $g\in C_{c}^{\infty }(U;\mathbb{R})$,%
\begin{equation}
\int_{\mathbb{R}^{d}}f\left( y\right) \left\langle x,H\left[ g\right] \left(
y\right) x\right\rangle _{\mathbb{R}^{d}}\mathrm{d}^{d}y=\int_{\mathbb{R}%
^{d}}g\left( y\right) \mathbf{\mu }_{x}^{f}\left( \mathrm{d}y\right) ,\qquad
x\in \mathbb{R}^{d}.  \label{dgdfg}
\end{equation}
\end{proposition}

\begin{proof}
Fix once and for all $d\in \mathbb{N}$, a bounded open subset $U\subseteq 
\mathbb{R}^{d}$ and a convex function $f:\mathbb{R}^{d}\rightarrow \mathbb{R}
$. The proof is organized into several steps:\medskip

\noindent \underline{Step 1:} The space $C_{c}^{\infty }(U;\mathbb{R})$ of
smooth functions $U\rightarrow \mathbb{R}$ having a compact support is dense
in the Banach space $(C_{0}(U;\mathbb{R}),\left\Vert \cdot \right\Vert
_{\infty })$ of continuous functions $g:U\rightarrow \mathbb{R}$ satisfying%
\begin{equation*}
\inf_{K\subseteq U\text{, }K\text{ compact}}\sup_{x\in U\backslash
K}\left\vert g\left( x\right) \right\vert =0.
\end{equation*}%
Recall again that any finite Borel measure (like $\mathbf{\mu }_{x}^{f}$) on
a Polish space (like $\mathbb{R}^{d}$) is regular. Therefore, the equality
in the proposition can be satisfied by at most one finite measure $\mathbf{%
\mu }_{x}^{f}$ for each fixed $x\in \mathbb{R}^{d}$. Note additionally that
the family $\{\mathbf{\mu }_{x}^{f}\}_{x\in \mathbb{R}^{d}}$ of positive
measures uniquely determines the positive operator-valued measure $\mathbf{%
\mu }^{f}:\mathfrak{U}_{U}\rightarrow \mathcal{B}(\mathbb{R}^{d})$, thanks
to Lemma \ref{lema op-val meas I}. Therefore, there is at most one positive
operator-valued measure $\mathbf{\mu }^{f}:\mathfrak{U}_{U}\rightarrow 
\mathcal{B}(\mathbb{R}^{d})$ satisfying (\ref{dgdfg}). \medskip

\noindent \underline{Step 2:} As is very standard, we first use a
mollification of $f$: Take a smooth, compactly supported, non-negative,
radially symmetric and normalized mollifier $\eta :\mathbb{R}^{d}\rightarrow 
\mathbb{R}$. Define $\eta _{\varepsilon }(x)\doteq \varepsilon ^{-d}\eta
(\varepsilon ^{-1}x)$ for $x\in \mathbb{R}^{d}$ and $\varepsilon \in \mathbb{%
R}^{+}$ as well as the mollified function $f_{\varepsilon }\doteq f\ast \eta
_{\varepsilon }$, i.e.,%
\begin{equation*}
f_{\varepsilon }\left( x\right) \doteq \varepsilon ^{-d}\int_{\mathbb{R}%
^{d}}\eta \left( \varepsilon ^{-1}y\right) f\left( x-y\right) \mathrm{d}%
^{d}y,\qquad x\in \mathbb{R}^{d}.
\end{equation*}%
Note that the above integral is well-defined for all $x\in \mathbb{R}^{d}$
and $\varepsilon \in \mathbb{R}^{+}$, because the function $f$ is
continuous, thanks to Lemma \ref{lemma conv cont}. The function $%
f_{\varepsilon }$ is smooth and convex for every $\varepsilon \in \mathbb{R}%
^{+}$. By Lemma \ref{lemma conv cont}, $f$ is even Lipschitz continuous on
bounded subsets (like $U$). By the Heine-Cantor theorem, it follows that $%
f_{\varepsilon }$ uniformly converges to $f$ on compacta, as $\varepsilon
\rightarrow 0^{+}$.\medskip

\noindent \underline{Step 3:} Using Step 2 and partial integrations we now
observe that, for all $g\in C_{c}^{\infty }(U;\mathbb{R})$ and $x\in \mathbb{%
R}^{d}$,%
\begin{eqnarray*}
\int_{\mathbb{R}^{d}}f\left( y\right) \left\langle x,H\left[ g\right] \left(
y\right) x\right\rangle _{\mathbb{R}^{d}}\mathrm{d}^{d}y
&=&\lim_{\varepsilon \rightarrow 0^{+}}\int_{\mathbb{R}^{d}}f_{\varepsilon
}(y)\left\langle x,H\left[ g\right] \left( y\right) x\right\rangle _{\mathbb{%
R}^{d}}\mathrm{d}^{d}y \\
&=&\lim_{\varepsilon \rightarrow 0^{+}}\int_{\mathbb{R}^{d}}g\left( y\right)
\left\langle x,H\left[ f_{\varepsilon }\right] \left( y\right)
x\right\rangle _{\mathbb{R}^{d}}\mathrm{d}^{d}y.
\end{eqnarray*}%
As $f_{\varepsilon }$ is convex for every $\varepsilon \in \mathbb{R}^{+}$, $%
H[f_{\varepsilon }](y)\in \mathcal{B}(\mathbb{R}^{d})^{+}$ for all $y\in 
\mathbb{R}^{d}$ and $\varepsilon \in \mathbb{R}^{+}$, and thus, 
\begin{equation*}
\int_{\mathbb{R}^{d}}f\left( y\right) \left\langle x,H\left[ g\right] \left(
y\right) x\right\rangle _{\mathbb{R}^{d}}\mathrm{d}^{d}y\geq 0
\end{equation*}%
for every positive function $g\in C_{c}^{\infty }(U;\mathbb{R})$.\medskip

\noindent \underline{Step 4:} Fix a compactly supported, smooth function $%
\xi :$ $\mathbb{R}^{d}\rightarrow \mathbb{R}_{0}^{+}$ satisfying $\xi
(U)=\{1\}$. Then, we infer from Steps 2 and 3 together with partial
integrations and the triangle inequality that, for all functions $g\in
C_{c}^{\infty }(U;\mathbb{R})$ and vectors $x\in \mathbb{R}^{d}$,%
\begin{eqnarray*}
\left\vert \int_{\mathbb{R}^{d}}f\left( y\right) \left\langle x,H\left[ g%
\right] \left( y\right) x\right\rangle _{\mathbb{R}^{d}}\mathrm{d}%
^{d}y\right\vert &=&\lim_{\varepsilon \rightarrow 0^{+}}\left\vert \int_{%
\mathbb{R}^{d}}g\left( y\right) \left\langle x,H\left[ f_{\varepsilon }%
\right] \left( y\right) x\right\rangle _{\mathbb{R}^{d}}\mathrm{d}%
^{d}y\right\vert \\
&\leq &\left\Vert g\right\Vert _{\infty }\lim_{\varepsilon \rightarrow
0^{+}}\int_{\mathbb{R}^{d}}\xi \left( y\right) \left\langle x,H\left[
f_{\varepsilon }\right] \left( y\right) x\right\rangle _{\mathbb{R}^{d}}%
\mathrm{d}^{d}y \\
&=&\left\Vert g\right\Vert _{\infty }\lim_{\varepsilon \rightarrow
0^{+}}\int_{\mathbb{R}^{d}}f_{\varepsilon }\left( y\right) \left\langle x,H%
\left[ \xi \right] \left( y\right) x\right\rangle _{\mathbb{R}^{d}}\mathrm{d}%
^{d}y \\
&=&\left\Vert g\right\Vert _{\infty }\int_{\mathbb{R}^{d}}f\left( y\right)
\left\langle x,H\left[ \xi \right] \left( y\right) x\right\rangle _{\mathbb{R%
}^{d}}\mathrm{d}^{d}y \\
&\leq &\left\Vert x\right\Vert _{\mathbb{R}^{d}}^{2}\left\Vert g\right\Vert
_{\infty }\int_{\mathbb{R}^{d}}\left\vert f\left( y\right) \right\vert
\left\Vert H\left[ \xi \right] \left( y\right) \right\Vert _{\mathcal{B}(%
\mathbb{R}^{d})}\mathrm{d}^{d}y.
\end{eqnarray*}%
Note that 
\begin{equation*}
D\doteq \int_{\mathbb{R}^{d}}\left\vert f\left( y\right) \right\vert
\left\Vert H\left[ \xi \right] \left( y\right) \right\Vert _{\mathcal{B}(%
\mathbb{R}^{d})}\mathrm{d}^{d}y<\infty ,
\end{equation*}%
because $\xi $ is by assumption a compactly supported and smooth function.
\medskip

\noindent \underline{Step 5:} Using again Steps 2 and 3, one gets that, for
all functions $g\in C_{c}^{\infty }(U;\mathbb{R})$ and vectors $x,y\in 
\mathbb{R}^{d}$,%
\begin{eqnarray*}
&&\int_{\mathbb{R}^{d}}f\left( z\right) \left\langle x,H\left[ g\right]
\left( z\right) x\right\rangle _{\mathbb{R}^{d}}\mathrm{d}^{d}z-\int_{%
\mathbb{R}^{d}}f\left( z\right) \left\langle y,H\left[ g\right] \left(
z\right) y\right\rangle _{\mathbb{R}^{d}}\mathrm{d}^{d}z \\
&=&\lim_{\varepsilon \rightarrow 0^{+}}\left( \int_{\mathbb{R}^{d}}g\left(
z\right) \left\langle x,H\left[ f_{\varepsilon }\right] \left( z\right)
x\right\rangle _{\mathbb{R}^{d}}\mathrm{d}^{d}z-\int_{\mathbb{R}^{d}}g\left(
z\right) \left\langle y,H\left[ f_{\varepsilon }\right] \left( z\right)
y\right\rangle _{\mathbb{R}^{d}}\mathrm{d}^{d}z\right) \\
&=&\lim_{\varepsilon \rightarrow 0^{+}}\left( \int_{\mathbb{R}^{d}}g\left(
z\right) \left\langle x-y,H\left[ f_{\varepsilon }\right] \left( z\right)
x\right\rangle _{\mathbb{R}^{d}}\mathrm{d}^{d}z+\int_{\mathbb{R}^{d}}g\left(
z\right) \left\langle y,H\left[ f_{\varepsilon }\right] \left( z\right)
\left( x-y\right) \right\rangle _{\mathbb{R}^{d}}\mathrm{d}^{d}z\right) .
\end{eqnarray*}%
Now, keeping in mind that $H[f_{\varepsilon }](z)\in \mathcal{B}(\mathbb{R}%
^{d})^{+}$ for all $z\in \mathbb{R}^{d}$ and again Steps 2--3, we use
partial integrations and the Cauchy-Schwarz and triangle inequalities to
obtain the following bounds: For all functions $g\in C_{c}^{\infty }(U;%
\mathbb{R})$ and vectors $x,y\in \mathbb{R}^{d}$,%
\begin{eqnarray*}
&&\limsup_{\varepsilon \rightarrow 0^{+}}\left\vert \int_{\mathbb{R}%
^{d}}g\left( z\right) \left\langle x-y,H\left[ f_{\varepsilon }\right]
\left( z\right) x\right\rangle _{\mathbb{R}^{d}}\mathrm{d}^{d}z\right\vert \\
&\leq &\left\Vert g\right\Vert _{\infty }\limsup_{\varepsilon \rightarrow
0^{+}}\int_{\mathbb{R}^{d}}\xi \left( z\right) \sqrt{\left\langle x-y,H\left[
f_{\varepsilon }\right] \left( z\right) \left( x-y\right) \right\rangle _{%
\mathbb{R}^{d}}}\sqrt{\left\langle x,H\left[ f_{\varepsilon }\right] \left(
z\right) x\right\rangle _{\mathbb{R}^{d}}}\mathrm{d}^{d}z \\
&\leq &\left\Vert g\right\Vert _{\infty }\limsup_{\varepsilon \rightarrow
0^{+}}\sqrt{\int_{\mathbb{R}^{d}}\xi \left( z\right) \left\langle x,H\left[
f_{\varepsilon }\right] \left( z\right) x\right\rangle _{\mathbb{R}^{d}}%
\mathrm{d}^{d}z} \\
&&\qquad \qquad \qquad \qquad \qquad \qquad \quad \times \sqrt{\int_{\mathbb{%
R}^{d}}\xi \left( z\right) \left\langle x-y,H\left[ f_{\varepsilon }\right]
\left( z\right) \left( x-y\right) \right\rangle _{\mathbb{R}^{d}}\mathrm{d}%
^{d}z} \\
&=&\left\Vert g\right\Vert _{\infty }\sqrt{\int_{\mathbb{R}^{d}}f\left(
z\right) \left\langle x,H\left[ \xi \right] \left( z\right) x\right\rangle _{%
\mathbb{R}^{d}}\mathrm{d}^{d}z\int_{\mathbb{R}^{d}}f\left( z\right)
\left\langle x-y,H\left[ \xi \right] \left( z\right) \left( x-y\right)
\right\rangle _{\mathbb{R}^{d}}\mathrm{d}^{d}z},
\end{eqnarray*}%
which, combined with Step 4, in turn implies that%
\begin{equation*}
\limsup_{\varepsilon \rightarrow 0^{+}}\left\vert \int_{\mathbb{R}%
^{d}}g\left( z\right) \left\langle x-y,H\left[ f_{\varepsilon }\right]
\left( z\right) x\right\rangle _{\mathbb{R}^{d}}\mathrm{d}^{d}z\right\vert
\leq D\left\Vert g\right\Vert _{\infty }\left\Vert x\right\Vert _{\mathbb{R}%
^{d}}\left\Vert x-y\right\Vert _{\mathbb{R}^{d}}.
\end{equation*}%
Analogously, 
\begin{equation*}
\limsup_{\varepsilon \rightarrow 0^{+}}\left\vert \int_{\mathbb{R}%
^{d}}g\left( z\right) \left\langle y,H\left[ f_{\varepsilon }\right] \left(
z\right) \left( x-y\right) \right\rangle _{\mathbb{R}^{d}}\mathrm{d}%
^{d}z\right\vert \leq D\left\Vert g\right\Vert _{\infty }\left\Vert
y\right\Vert _{\mathbb{R}^{d}}\left\Vert x-y\right\Vert _{\mathbb{R}^{d}}.
\end{equation*}%
As a consequence, we arrive at the inequality%
\begin{multline*}
\left\vert \int_{\mathbb{R}^{d}}f\left( z\right) \left\langle x,H\left[ g%
\right] \left( z\right) x\right\rangle _{\mathbb{R}^{d}}\mathrm{d}%
^{d}z-\int_{\mathbb{R}^{d}}f\left( z\right) \left\langle y,H\left[ g\right]
\left( z\right) y\right\rangle _{\mathbb{R}^{d}}\mathrm{d}^{d}z\right\vert \\
\leq D\left\Vert g\right\Vert _{\infty }\left( \left\Vert x\right\Vert _{%
\mathbb{R}^{d}}+\left\Vert y\right\Vert _{\mathbb{R}^{d}}\right) \left\Vert
x-y\right\Vert _{\mathbb{R}^{d}}
\end{multline*}%
for all functions $g\in C_{c}^{\infty }(U;\mathbb{R})$ and vectors $x,y\in 
\mathbb{R}^{d}$. \medskip

\noindent \underline{Step 6:} By Step 3 (positivity)\ together with the
density of $C_{c}^{\infty }(U;\mathbb{R})$ in $(C_{c}(U;\mathbb{R}%
),\left\Vert \cdot \right\Vert _{\infty })$, there is a unique positive
continuous linear functional $\varphi _{x}$ on $(C_{c}(U;\mathbb{R}%
),\left\Vert \cdot \right\Vert _{\infty })$ such that%
\begin{equation*}
\varphi _{x}\left( g\right) =\int_{\mathbb{R}^{d}}f\left( z\right)
\left\langle x,H\left[ g\right] \left( z\right) x\right\rangle _{\mathbb{R}%
^{d}}\mathrm{d}^{d}z,\qquad g\in C_{c}^{\infty }\left( U;\mathbb{R}\right) .
\end{equation*}%
Thus, by the Riesz-Markov-Kakutani representation theorem (see, e.g., \cite[%
Theorem 4.68]{BruPedra-textbook} extended to functions on locally compact
spaces), one can infer the existence of a unique finite and positive Borel
measure $\mathbf{\tilde{\mu}}_{x}:\mathfrak{U}_{U}\rightarrow \mathbb{R}%
_{0}^{+}$ such that 
\begin{equation*}
\varphi _{x}\left( g\right) =\int_{\mathbb{R}^{d}}g\left( y\right) \mathbf{%
\tilde{\mu}}_{x}\left( \mathrm{d}y\right) ,\qquad g\in C_{c}\left( U;\mathbb{%
R}\right) .
\end{equation*}%
We verify next the properties (i)--(iv) used in Lemma \ref{lema op-val meas
I} for the family $\{\mathbf{\tilde{\mu}}_{x}\}_{x\in \mathbb{R}^{d}}$ of
positive and regular measures. \medskip

\noindent \underline{Step 7:} It is straightforward to verify that, for all $%
\alpha \in \mathbb{C}$ and $x\in \mathbb{R}^{d}$, $\varphi _{\alpha
x}=|\alpha |^{2}\varphi _{x}$, which implies $\mathbf{\tilde{\mu}}_{\alpha
x}=|\alpha |^{2}\mathbf{\tilde{\mu}}_{x}$ (Property (i)). Note that the
operator norm of any positive linear functional on $(C_{c}(U;\mathbb{R}%
),\left\Vert \cdot \right\Vert _{\infty })$ is the supremum over
non-negative functions bounded by $1$ (see, e.g., \cite[Proof of Proposition
4.52]{BruPedra-textbook}). Therefore, by Step 4, $\varphi _{x}$ has operator
norm bounded by $D\left\Vert x\right\Vert _{\mathbb{R}^{d}}^{2}$ for any $%
x\in \mathbb{R}^{d}$ and, consequently, for any Borel set $\Omega \in 
\mathfrak{U}_{U}$, $\mathbf{\tilde{\mu}}_{x}(\Omega )\leq D\left\Vert
x\right\Vert _{\mathcal{X}}^{2}$ (Property (ii)). Observe that 
\begin{equation*}
\varphi _{x+y}+\varphi _{x-y}=2\varphi _{x}+2\varphi _{y},\qquad x,y\in 
\mathbb{R}^{d},
\end{equation*}%
which yields the parallelogram identity%
\begin{equation*}
\mathbf{\tilde{\mu}}_{x+y}\left( \Omega \right) +\mathbf{\tilde{\mu}}%
_{x-y}\left( \Omega \right) =2\mathbf{\tilde{\mu}}_{x}\left( \Omega \right)
+2\mathbf{\tilde{\mu}}_{y}\left( \Omega \right)
\end{equation*}%
for all $x,y\in \mathbb{R}^{d}$ and all $\Omega \in \mathfrak{U}_{U}$
(Property (iii)). By Step 5, 
\begin{equation*}
\left\Vert \varphi _{y}-\varphi _{x}\right\Vert _{\mathcal{B}\left( C_{c}(U;%
\mathbb{R})\right) }\leq D\left( \left\Vert x\right\Vert _{\mathbb{R}%
^{d}}+\left\Vert y\right\Vert _{\mathbb{R}^{d}}\right) \left\Vert
x-y\right\Vert _{\mathbb{R}^{d}},\qquad x,y\in \mathbb{R}^{d},
\end{equation*}%
which leads to 
\begin{equation*}
\sup_{\Omega \in \mathfrak{U}_{U}}\left\vert \mathbf{\tilde{\mu}}_{y}\left(
\Omega \right) -\mathbf{\tilde{\mu}}_{x}\left( \Omega \right) \right\vert
\leq D\left( \left\Vert x\right\Vert _{\mathbb{R}^{d}}+\left\Vert
y\right\Vert _{\mathbb{R}^{d}}\right) \left\Vert x-y\right\Vert _{\mathbb{R}%
^{d}},\qquad x,y\in \mathbb{R}^{d}.
\end{equation*}%
In particular, the mapping $\mathbf{\tilde{\mu}}_{(\cdot )}(\Omega ):\mathbb{%
R}^{d}\rightarrow \mathbb{R}$ is continuous (Property (iv)). By Lemma \ref%
{lema op-val meas I}, there is a unique positive operator-valued measure $%
\mathbf{\mu }^{f}:\mathfrak{A}\rightarrow \mathcal{B}(\mathcal{X})$ such
that 
\begin{equation*}
\left\langle x,\mathbf{\mu }^{f}\left( \Omega \right) x\right\rangle _{%
\mathcal{X}}=\mathbf{\tilde{\mu}}_{x}\left( \Omega \right) ,\qquad x\in 
\mathbb{R}^{d},\ \Omega \in \mathfrak{A}.
\end{equation*}%
In particular, for all smooth and compactly supported functions $g\in
C_{c}^{\infty }(U;\mathbb{R})$ and vectors $x\in \mathbb{R}^{d}$, 
\begin{equation*}
\left\langle x,\int_{M}g\left( p\right) \mathbf{\mu }^{f}\left( \mathrm{d}%
p\right) x\right\rangle _{\mathcal{X}}=\int_{\mathbb{R}^{d}}g\left( y\right) 
\mathbf{\mu }_{x}^{f}\left( \mathrm{d}y\right) =\int_{\mathbb{R}^{d}}f\left(
z\right) \left\langle x,H\left[ g\right] \left( z\right) x\right\rangle _{%
\mathbb{R}^{d}}\mathrm{d}^{d}z,
\end{equation*}%
using Corollary \ref{corrollary simple}.
\end{proof}

\begin{proposition}
\label{prop weak conv}\mbox{ }\newline
Let $d\in \mathbb{N}$ and $f_{n}:\mathbb{R}^{d}\rightarrow \mathbb{R}$, $%
n\in \mathbb{N}$, be any sequence of convex functions pointwise converging
to a (convex) function $f:\mathbb{R}^{d}\rightarrow \mathbb{R}$. Then, for
every bounded open subset $U\subseteq \mathbb{R}^{d}$, 
\begin{equation*}
\lim_{n\rightarrow \infty }\int_{\mathbb{R}^{d}}g(y)\mathbf{\mu }%
^{f_{n}}\left( \mathrm{d}y\right) =\int_{\mathbb{R}^{d}}g(y)\mathbf{\mu }%
^{f}\left( \mathrm{d}y\right) \in \mathcal{B}(\mathbb{R}^{d}),\qquad g\in
C_{c}\left( U;\mathbb{R}\right) ,
\end{equation*}%
where $\mathbf{\mu }^{f}$ and $\mathbf{\mu }^{f_{n}}$ for $n\in \mathbb{N}$
are given by Proposition \ref{prop op-val convex}.
\end{proposition}

\begin{proof}
The (Hilbert) space $\mathbb{R}^{d}$ has finite dimension and, by the
polarization identity for the scalar product, it suffices to prove that for
all $g\in C_{c}(U;\mathbb{R})$ and $x\in \mathbb{R}^{d}$,%
\begin{equation*}
\lim_{n\rightarrow \infty }\int_{\mathbb{R}^{d}}g(y)\mathbf{\mu }%
_{x}^{f_{n}}\left( \mathrm{d}y\right) =\int_{\mathbb{R}^{d}}g(y)\mathbf{\mu }%
_{x}^{f}\left( \mathrm{d}y\right) .
\end{equation*}%
By using arguments of Step 4 in the proof of Proposition \ref{prop op-val
convex}, we obtain that, for all $x\in \mathbb{R}^{d}$ and $n\in \mathbb{N}$,%
\begin{equation*}
\mathbf{\mu }_{x}^{f_{n}}\left( U\right) \leq \int_{\mathbb{R}%
^{d}}f_{n}\left( y\right) \left\langle x,H\left[ \xi \right] \left( y\right)
x\right\rangle _{\mathbb{R}^{d}}\mathrm{d}^{d}y\text{ },
\end{equation*}%
where $\xi $ is a compactly supported, smooth function $\xi :$ $\mathbb{R}%
^{d}\rightarrow \mathbb{R}_{0}^{+}$ satisfying $\xi (U)=\{1\}$. The same
bound holds for $f$. Thus, by Proposition \ref{prop convex equicont}, for
any fixed $x\in \mathbb{R}^{d}$, the sequence of positive numbers $\mathbf{%
\mu }_{x}^{f_{n}}(U)$, $n\in \mathbb{N}$, is bounded.\ As a consequence,
since $C_{c}^{\infty }(U;\mathbb{R})$ is dense in $(C_{c}(U;\mathbb{R}%
),\left\Vert \cdot \right\Vert _{\infty })$, it suffices to consider the
case $g\in C_{c}^{\infty }(U;\mathbb{R})$. So, fix $x\in \mathbb{R}^{d}$ and 
$g\in C_{c}^{\infty }(U;\mathbb{R})$. Then, by Lebesgue's dominated
convergence theorem and Proposition \ref{prop op-val convex},%
\begin{multline*}
\lim_{n\rightarrow \infty }\int_{\mathbb{R}^{d}}g(y)\mathbf{\mu }%
_{x}^{f_{n}}\left( \mathrm{d}y\right) =\lim_{n\rightarrow \infty }\int_{%
\mathbb{R}^{d}}f_{n}\left( y\right) \left\langle x,H\left[ g\right] \left(
y\right) x\right\rangle _{\mathbb{R}^{d}}\mathrm{d}^{d}y \\
=\int_{\mathbb{R}^{d}}f\left( y\right) \left\langle x,H\left[ g\right]
\left( y\right) x\right\rangle _{\mathbb{R}^{d}}\mathrm{d}^{d}y=\int_{%
\mathbb{R}^{d}}g(y)\mathbf{\mu }_{x}^{f}\left( \mathrm{d}y\right) .
\end{multline*}
\end{proof}

\noindent We eventually give the proof of Theorem \ref{th Hess cont conv}%
:\bigskip

\begin{proof}
Let $d\in \mathbb{N}$. Take a sequence $(f_{n})_{n\in \mathbb{N}}$ of convex
and smooth functions $f_{n}:\mathbb{R}^{d}\rightarrow \mathbb{R}$ converging
pointwise to a (convex) function $f:\mathbb{R}^{d}\rightarrow \mathbb{R}$.
Pick some continuous cutoff function $\chi :\mathbb{R}\rightarrow \mathbb{[}%
0,1\mathbb{]}$ and any function $a:\mathbb{R}^{+}\rightarrow \mathbb{R}^{+}$
satisfying (\ref{conditions}), that is,%
\begin{equation}
\chi \left( \left( -\infty ,-1\right) \right) =\left\{ 1\right\} ,\qquad
\chi \left( \left( 1,\infty \right) \right) =\left\{ 0\right\} \qquad \text{%
and}\quad \lim_{r\rightarrow 0^{+}}ra\left( r\right) =\infty .
\label{conditions2}
\end{equation}%
Let $\mathbf{\mu }^{f}:\mathfrak{U}_{U}\rightarrow \mathcal{B}(\mathbb{R}%
^{d})$ be the positive operator-valued measure given by Proposition \ref%
{prop op-val convex} for some arbitrary fixed bounded open subset $%
U\subseteq \mathbb{R}^{d}$. In particular, for all smooth and compactly
supported functions $g\in C_{c}^{\infty }(U;\mathbb{R})$,%
\begin{equation}
\int_{\mathbb{R}^{d}}f\left( y\right) \left\langle x,H\left[ g\right] \left(
y\right) x\right\rangle _{\mathbb{R}^{d}}\mathrm{d}^{d}y=\int_{\mathbb{R}%
^{d}}g\left( y\right) \mathbf{\mu }_{x}^{f}\left( \mathrm{d}y\right) ,\qquad
x\in \mathbb{R}^{d}.  \label{condition muf}
\end{equation}%
Fix now an orthonormal basis $\{\mathrm{e}_{1},\ldots ,\mathrm{e}_{d}\}$ of $%
\mathbb{R}^{d}$. Recall that $B_{r}(x)\subseteq \mathbb{R}^{d}$ is the open
ball of radius $r\in \mathbb{R}^{+}$ centered at $x\in \mathbb{R}^{d}$ and $%
|B_{r}(x)|$ denotes its volume. Then, by Theorem \ref{th Rudin legal}, there
are positive functions $h_{k,l}^{\pm }:\mathbb{R}^{d}\rightarrow \mathbb{R}$%
, $k,l\in \{1,\ldots ,d\}$, such that, for $x\in U\subseteq \mathbb{R}^{d}$
Lebesgue-a.e. and all $k\in \{1,\ldots ,d\}$, 
\begin{equation*}
\lim_{r\rightarrow 0^{+}}\frac{\mathbf{\mu }_{\mathrm{e}_{k}\pm \mathrm{e}%
_{l}}^{f}\left( B_{r}\left( x\right) \right) }{\left\vert B_{r}\left(
x\right) \right\vert }=h_{k,l}^{\pm }\left( x\right) .
\end{equation*}%
In particular, by (\ref{conditions2}), for $x\in U\subseteq \mathbb{R}^{d}$
Lebesgue-a.e. and all $k,l\in \{1,\ldots ,d\}$, 
\begin{equation*}
\lim_{r\rightarrow 0^{+}}\frac{\mathbf{\mu }_{\mathrm{e}_{k}\pm \mathrm{e}%
_{l}}^{f}\left( B_{r-1/a\left( r\right) }\left( x\right) \right) }{%
\left\vert B_{r}\left( x\right) \right\vert }=\lim_{r\rightarrow 0^{+}}\frac{%
\mathbf{\mu }_{\mathrm{e}_{k}\pm \mathrm{e}_{l}}^{f}\left( B_{r}\left(
x\right) \right) }{\left\vert B_{r}\left( x\right) \right\vert }%
=\lim_{r\rightarrow 0^{+}}\frac{\mathbf{\mu }_{\mathrm{e}_{k}\pm \mathrm{e}%
_{l}}^{f}\left( B_{r+1/a\left( r\right) }\left( x\right) \right) }{%
\left\vert B_{r}\left( x\right) \right\vert }.
\end{equation*}%
Observing that 
\begin{equation*}
\frac{\mathbf{\mu }_{\mathrm{e}_{k}\pm \mathrm{e}_{l}}^{f}(B_{r-1/a(r)}(x))}{%
|B_{r}(x)|}\leq |B_{r}(x)|^{-1}\int_{\mathbb{R}^{d}}\chi (a(r)(\left\Vert
y-x\right\Vert _{\mathbb{R}^{d}}-r))\mathbf{\mu }_{\mathrm{e}_{k}\pm \mathrm{%
e}_{l}}^{f}\left( \mathrm{d}y\right) \leq \frac{\mathbf{\mu }_{\mathrm{e}%
_{k}\pm \mathrm{e}_{l}}^{f}(B_{r+1/a(r)}(x))}{|B_{r}(x)|}\text{ },
\end{equation*}%
we conclude that, for $x\in U\subseteq \mathbb{R}^{d}$ and all $k,l\in
\{1,\ldots ,d\}$,%
\begin{equation}
\lim_{r\rightarrow 0^{+}}\left\vert B_{r}\left( x\right) \right\vert
^{-1}\int_{\mathbb{R}^{d}}\chi \left( a\left( r\right) \left( \left\Vert
y-x\right\Vert _{\mathbb{R}^{d}}-r\right) \right) \mathbf{\mu }_{\mathrm{e}%
_{k}\pm \mathrm{e}_{l}}^{f}\left( \mathrm{d}y\right) =h_{k,l}^{\pm }\left(
x\right) .  \label{tototot}
\end{equation}%
Since, by convexity of $f_{n}$,\ the Hessians $H[f_{n}](x)$ is positive
semi-definite -- in particular symmetric -- for all $x\in \mathbb{R}^{d}$
and $n\in \mathbb{N}$, and the standard Euclidean inner product on $\mathbb{R%
}^{d}$ is symmetric (i.e., $\mathbb{R}^{d}$ is a real Hilbert space), we
infer from Propositions \ref{prop op-val convex}--\ref{prop weak conv} and
Equation (\ref{tototot}) together with partial integrations and the
polarization identity that, for $x\in U\subseteq \mathbb{R}^{d}$
Lebesgue-a.e. and all $k,l\in \{1,\ldots ,d\}$,%
\begin{eqnarray*}
&&\lim_{r\rightarrow 0^{+}}\lim_{n\rightarrow \infty }\left\langle \mathrm{e}%
_{k},\left[ \left\vert B_{r}\left( x\right) \right\vert ^{-1}\int_{\mathbb{R}%
^{d}}\chi \left( a\left( r\right) \left( \left\Vert y-x\right\Vert _{\mathbb{%
R}^{d}}-r\right) \right) \left\langle x,H\left[ f_{n}\right] \left( y\right)
x\right\rangle _{\mathbb{R}^{d}}\mathrm{d}^{d}y\right] \mathrm{e}%
_{l}\right\rangle _{\mathbb{R}^{d}} \\
&=&\frac{1}{4}\lim_{r\rightarrow 0^{+}}\left\vert B_{r}\left( x\right)
\right\vert ^{-1}\lim_{n\rightarrow \infty }\int_{\mathbb{R}^{d}}\chi \left(
a\left( r\right) \left( \left\Vert y-x\right\Vert _{\mathbb{R}^{d}}-r\right)
\right) \mathbf{\mu }_{\mathrm{e}_{k}+\mathrm{e}_{l}}^{f_{n}}\left( \mathrm{d%
}y\right) \\
&&-\frac{1}{4}\lim_{r\rightarrow 0^{+}}\left\vert B_{r}\left( x\right)
\right\vert ^{-1}\lim_{n\rightarrow \infty }\int_{\mathbb{R}^{d}}\chi \left(
a\left( r\right) \left( \left\Vert y-x\right\Vert _{\mathbb{R}^{d}}-r\right)
\right) \mathbf{\mu }_{\mathrm{e}_{k}-\mathrm{e}_{l}}^{f_{n}}\left( \mathrm{d%
}y\right) \\
&=&\frac{1}{4}\lim_{r\rightarrow 0^{+}}\left\vert B_{r}\left( x\right)
\right\vert ^{-1}\int_{\mathbb{R}^{d}}\chi \left( a\left( r\right) \left(
\left\Vert y-x\right\Vert _{\mathbb{R}^{d}}-r\right) \right) \mathbf{\mu }_{%
\mathrm{e}_{k}+\mathrm{e}_{l}}^{f}\left( \mathrm{d}y\right) \\
&&-\frac{1}{4}\lim_{r\rightarrow 0^{+}}\left\vert B_{r}\left( x\right)
\right\vert ^{-1}\int_{\mathbb{R}^{d}}\chi \left( a\left( r\right) \left(
\left\Vert y-x\right\Vert _{\mathbb{R}^{d}}-r\right) \right) \mathbf{\mu }_{%
\mathrm{e}_{k}-\mathrm{e}_{l}}^{f}\left( \mathrm{d}y\right) \\
&=&\frac{1}{4}\left( h_{k,l}^{+}\left( x\right) -h_{k,l}^{-}\left( x\right)
\right) .
\end{eqnarray*}%
Therefore, since $U\subseteq \mathbb{R}^{d}$ is arbitrary, for $x\in \mathbb{%
R}^{d}$ Lebesgue-a.e., the following double limit exists and only depends
upon $f$:%
\begin{equation*}
\lim_{r\rightarrow 0^{+}}\lim_{n\rightarrow \infty }\left\vert B_{r}\left(
x\right) \right\vert ^{-1}\int_{\mathbb{R}^{d}}\chi \left( a\left( r\right)
\left( \left\Vert y-x\right\Vert _{\mathbb{R}^{d}}-r\right) \right) H\left[
f_{n}\right] \left( y\right) \mathrm{d}^{d}y\doteq H\left[ f\right] \left(
x\right) \in \mathcal{B}\left( \mathbb{R}^{d}\right) .
\end{equation*}%
Because of the positivity of $\chi $ and since $H[f_{n}](y)\in \mathcal{B}(%
\mathbb{R}^{d})^{+}$ for all $n\in \mathbb{N}$ and $y\in \mathbb{R}^{d}$ (by
convexity of $f_{n}$), 
\begin{equation*}
\left[ \int_{\mathbb{R}^{d}}\chi \left( a\left( r\right) \left( \left\Vert
y-x\right\Vert _{\mathbb{R}^{d}}-r\right) \right) H\left[ f_{n}\right]
\left( y\right) \mathrm{d}^{d}y\right] \in \mathcal{B}\left( \mathbb{R}%
^{d}\right) ^{+},\qquad n\in \mathbb{N},
\end{equation*}%
while the (positive) cone $\mathcal{B}(\mathbb{R}^{d})^{+}$ is closed in $%
\mathcal{B}(\mathbb{R}^{d})$. As a consequence, for all $x\in \mathbb{R}^{d}$
Lebesgue-a.e., $H[f](x)\in \mathcal{B}(\mathbb{R}^{d})^{+}$.
\end{proof}

\subsubsection{Hessians, Legendre-Fenchel\ Transforms and Specific
Variational Problems}

The thermodynamic behavior, and in particular the phase diagram, of the
fermionic systems studied in this paper depend upon a variational problem
which can always be formulated as follows: 
\begin{equation}
\sup_{x\in \mathbb{R}^{d}}\left\{ -h\left( x\right) \right\} =-\inf h\left( 
\mathbb{R}^{d}\right) \qquad \text{with}\qquad h\left( x\right) \doteq
\left\Vert x\right\Vert _{\mathbb{R}^{d}}^{2}-f\left( x\right) ,\quad x\in 
\mathbb{R}^{d},  \label{function h}
\end{equation}%
for some function $f:\mathbb{R}^{d}\rightarrow \mathbb{R}$, $d\in \mathbb{N}$%
. This is in particular used to compute the (infinite-volume) pressure of
fermionic systems with purely attractive mean-field interaction. See for
instance (\ref{P0-simple}) and (\ref{variational problem1}).

The existence of a phase transition depends on the critical points of the
function $h$ to be minimized. We show here that it corresponds to divergent
Hessians for the Legendre-Fenchel transform of $f$. This is used to show
that phase transitions resulting from catastrophe points are related to
infinite fluctuations. See Theorem \ref{theofin1-pertubed copy(1)}.

To this end, recall that the so-called Legendre-Fenchel\ transform of $h:%
\mathbb{R}^{d}\rightarrow \mathbb{R}$ for $d\in \mathbb{N}$ is the convex
lower semi-continuous functional $h^{\ast }:\mathbb{R}^{d}\rightarrow \left(
-\infty ,\infty \right] $ defined by%
\begin{equation}
h^{\ast }(y)\doteq \sup_{x\in \mathbb{R}^{d}}\left\{ \left\langle
y,x\right\rangle _{\mathbb{R}^{d}}-h\left( x\right) \right\} ,\text{\qquad }%
y\in \mathbb{R}^{d}.  \label{legendre}
\end{equation}%
The function $h^{\ast }$ is also called the convex conjugate function of $h$%
. For any function $h:\mathbb{R}^{d}\rightarrow \mathbb{R}$ satisfying for
instance the inequality 
\begin{equation}
h\left( x\right) >D_{1}+D_{2}\left\Vert x\right\Vert _{\mathbb{R}^{d}}^{2},%
\text{\qquad }x\in \mathbb{R}^{d},  \label{inequality stupide}
\end{equation}%
for some constants $D_{1}\in \mathbb{R}$ and $D_{2}\in \mathbb{R}^{+}$, note
that $h^{\ast }:\mathbb{R}^{d}\rightarrow \mathbb{R}$. A concise exposition
of the Legendre-Fenchel transform can be found in, e.g., \cite[Section 10.6]%
{BruPedra2}.

The Legendre transform $h^{\ast }$ has the following properties with respect
to gradients (\ref{gradiant}), Hessians (\ref{Hessian00}) and Jacobian
matrices (\ref{Jacobian}): Let $\func{Im}(\vec{\nabla}h)$ denote the image
(or range) of the gradient mapping $\vec{\nabla}h:\mathbb{R}^{d}\rightarrow 
\mathbb{R}^{d}\cup \{\pm \infty \}$. Let $y_{0}\in \func{Im}(\vec{\nabla}%
h)\cap \mathbb{R}^{d}$ be a vector such that the following assertions hold:

\begin{enumerate}
\item[(i)] There exists $x_{0}\in \mathbb{R}^{d}$ satisfying 
\begin{equation*}
\sup_{x\in \mathbb{R}^{d}}\left\{ \left\langle y_{0},x\right\rangle _{%
\mathbb{R}^{d}}-h\left( x\right) \right\} =\left\langle
y_{0},x_{0}\right\rangle _{\mathbb{R}^{d}}-h\left( x_{0}\right) .
\end{equation*}%
In this case, note that $\vec{\nabla}h(x_{0})=y_{0}$.

\item[(ii)] The function $h$ is of $C^{2}$-regular in an open neighborhood
of $x_{0}\in \mathbb{R}^{d}$, and the Hessian $H[h](x_{0})$ is non-singular
(i.e., its corank is zero).
\end{enumerate}

For such a $y_{0}\in \mathbb{R}^{d}$, by the inverse function theorem, there
exist open neighborhood $U$ of $x_{0}$ and $V$ of $y_{0}$ such that $\vec{%
\nabla}h:U\rightarrow V$ is a $C^{1}$-diffeomorphism with $C^{1}$ inverse
mapping $(\vec{\nabla}h)^{-1}:V\rightarrow U$. Furthermore, for any vector $%
y\in V\subseteq \mathbb{R}^{d}$, 
\begin{equation*}
h^{\ast }\left( y\right) \doteq \sup_{x\in \mathbb{R}^{d}}\left\{
\left\langle y,x\right\rangle _{\mathbb{R}^{d}}-h\left( x\right) \right\}
=\langle y,(\vec{\nabla}h)^{-1}(y)\rangle _{\mathbb{R}^{d}}-h((\vec{\nabla}%
h)^{-1}(y)).
\end{equation*}

\noindent In this case, if $h\in C^{2}(\mathbb{R}^{d},\mathbb{R})$ satisfies
(\ref{inequality stupide}), then the function $h^{\ast }:\mathbb{R}%
^{d}\rightarrow \mathbb{R}$ is of class $C^{2}$ at $y_{0}\in \mathbb{R}^{d}$
with $\vec{\nabla}h^{\ast }\left( y_{0}\right) =x_{0}$ and%
\begin{equation}
H\left[ h^{\ast }\right] \left( y_{0}\right) =J_{(\vec{\nabla}h)^{-1}}\left(
y_{0}\right) =\left( J_{\vec{\nabla}h}\left( x_{0}\right) \right)
^{-1}=\left( H\left[ h\right] \left( x_{0}\right) \right) ^{-1},
\label{ssdfsdfsdf0}
\end{equation}%
using Equality (\ref{sdsdsdsdsds}).

\begin{proposition}
\label{critical exponents}\mbox{ }\newline
Take $d\in \mathbb{N}$ and $f\in C^{2}(\mathbb{R}^{d},\mathbb{R})$. Let $g,h:%
\mathbb{R}^{d}\rightarrow \left( -\infty ,\infty \right] $ be respectively
defined by%
\begin{equation*}
g\left( y\right) \doteq \sup_{x\in \mathbb{R}^{d}}\left\{ f\left( x+y\right)
-\left\Vert x\right\Vert _{\mathbb{R}^{d}}^{2}\right\} ,\qquad y\in \mathbb{R%
}^{d},
\end{equation*}%
and Equation (\ref{function h}). If (\ref{inequality stupide}) is true, then 
$g:\mathbb{R}^{d}\rightarrow \mathbb{R}$ and if, moreover, there exists $%
x_{0}$ and $y_{0}$ satisfying Conditions (i)--(ii) above, then%
\begin{equation*}
H\left[ g\right] \left( y_{0}\right) +2\mathrm{I}_{d}=\left( H\left[ h\right]
\left( x_{0}\right) \right) ^{-1},
\end{equation*}%
$\mathrm{I}_{d}\in \mathcal{B}\left( \mathbb{R}^{d}\right) $ being the
identity matrix.
\end{proposition}

\begin{proof}
Under the conditions of the proposition, it is clear that (\ref{inequality
stupide}) implies $g(y)<\infty $ for any $y\in \mathbb{R}^{d}$. The same is
true for the Legendre-Fenchel\ transform $h^{\ast }:\mathbb{R}%
^{d}\rightarrow \mathbb{R}$ of $h$, defined by (\ref{legendre}). In fact,
for any $y\in \mathbb{R}^{d}$, 
\begin{equation*}
g\left( y\right) =\sup_{x\in \mathbb{R}^{d}}\left\{ f\left( x\right)
-\left\Vert x-y\right\Vert _{\mathbb{R}^{d}}^{2}\right\} =-\left\Vert
y\right\Vert _{\mathbb{R}^{d}}^{2}+\sup_{x\in \mathbb{R}^{d}}\left\{
\left\langle 2y,x\right\rangle _{\mathbb{R}^{d}}+f\left( x\right)
-\left\Vert x\right\Vert _{\mathbb{R}^{d}}^{2}\right\} .
\end{equation*}%
In other words, by (\ref{function h})--(\ref{legendre}), 
\begin{equation}
g\left( y\right) =-\left\Vert y\right\Vert _{\mathbb{R}^{d}}^{2}+h^{\ast
}\left( 2y\right) ,\text{\qquad }y\in \mathbb{R}^{d}.  \label{ssdfsdfsdf}
\end{equation}%
Now take $x_{0},y_{0}\in \mathbb{R}^{d}$ satisfying Conditions (i)--(ii). In
particular, $\vec{\nabla}(h)(x_{0})=y_{0}$, with $\vec{\nabla}(h)$ being
locally invertible at $x_{0}$. Then, by combining (\ref{Hessian00}) and (\ref%
{ssdfsdfsdf}) with the relations given by (\ref{ssdfsdfsdf0}) we get that%
\begin{equation*}
H\left[ g\right] \left( y_{0}\right) +2\mathrm{I}_{d}=4H\left[ h^{\ast }%
\right] \left( 0\right) =\left( H\left[ h\right] \left( x_{0}\right) \right)
^{-1},
\end{equation*}%
where $\mathrm{I}_{d}\in \mathcal{B}\left( \mathbb{R}^{d}\right) $ is the
identity (matrix).
\end{proof}

\subsubsection{Submanifold of Minimizers}

\paragraph{Application of Frobenius' theorem.}

Fix $d,k\in \mathbb{N}$, any smooth function $f:\mathbb{R}^{d}\times \mathbb{%
R}^{k}\rightarrow \mathbb{R}$ and some open set $V\subseteq \mathbb{R}^{d}$
such that, for any fixed $u\in \mathbb{R}^{k}$,%
\begin{equation}
\left\{ x\in \mathbb{R}^{d}:f\left( x,u\right) =\inf f\left( V,u\right)
\right\} =\left\{ x^{(1)},\dots ,x^{(n)}\right\}  \label{sdsdssdsd}
\end{equation}%
is a finite (nonempty) set of cardinality $n\in \mathbb{N}$. In this case we
observe that, for any $i,j\in \{1,\ldots ,n\}$ and $p\in \{1,\ldots ,d\}$, 
\begin{equation}
f\left( x^{(i)},u\right) =f\left( x^{(j)},u\right) \qquad \text{and}\qquad
\partial _{x_{p}}f\left( x^{(i)},u\right) =0.  \label{relation}
\end{equation}%
Both the cardinality $n\in \mathbb{N}$ and the elements $x^{(1)},\dots
,x^{(n)}$ depend implicitly on the parameter $u$. Utilizing Frobenius'
theorem, this subsection investigates the local dependence of $n$ and these
critical points as $u$ varies. We emphasize that (\ref{relation}) suffices
for this purpose; (\ref{sdsdssdsd}) is not needed.

Equation (\ref{relation}) can be expressed on $V^{n}\times \mathbb{R}%
^{k}\subseteq \mathbb{R}^{dn+k}$ by the (smooth) manifold 
\begin{equation*}
M\doteq \bigcap_{i=1}^{n}\left\{ x\in V^{n}\times \mathbb{R}^{k}:f\circ
\left( \pi _{i}-\pi _{1}\right) \left( x\right) =0,\quad \partial
_{x_{1}}f\circ \pi _{i}\left( x\right) =\cdots =\partial _{x_{d}}f\circ \pi
_{i}\left( x\right) =0\right\} ,
\end{equation*}%
where $\pi _{i}:V^{n}\times \mathbb{R}^{k}\rightarrow V\times \mathbb{R}^{k}$
is the projection defined by 
\begin{equation*}
\pi _{i}\left( x^{(1)},\dots ,x^{(n)},u\right) =\left( x^{(i)},u\right)
,\qquad x^{(1)},\dots ,x^{(n)}\in V,\ u\in \mathbb{R}^{k}.
\end{equation*}%
Here, we use the notation 
\begin{equation*}
(x^{(1)},\dots ,x^{(n)},u)\equiv (x_{1}^{(1)},\dots ,x_{d}^{(1)},\dots
,x_{1}^{(n)},\dots ,x_{d}^{(n)},u_{1},\dots ,u_{k})\quad \text{and}\quad
u=(u_{1},\dots ,u_{k}).
\end{equation*}%
We define the following differential one-forms on $V^{n}\times \mathbb{R}%
^{k} $ associated with the tangent spaces of $M$ (see, e.g., \cite[Section
3.2, Theorem 5]{Agricola}): For each $i\in \{1,\ldots ,n\}$,%
\begin{multline*}
\omega _{i}\doteq \mathrm{d}(f\circ \pi _{i}-f\circ \pi
_{1})=\sum_{q=1}^{d}\left\{ \partial _{x_{q}}f\left( x^{(i)},u\right) 
\mathrm{d}x_{q}^{(i)}-\partial _{x_{q}}f\left( x^{(1)},u\right) \mathrm{d}%
x_{q}^{(1)}\right\} \\
+\sum_{q=1}^{k}\partial _{u_{q}}\left\{ f\left( x^{(i)},u\right) -f\left(
x^{(1)},u\right) \right\} \mathrm{d}u_{q},
\end{multline*}%
and, for each $i\in \{1,\ldots ,n\}$ and $p\in \{1,\ldots ,d\}$,%
\begin{equation*}
\alpha _{i,p}\doteq \mathrm{d}\left( \partial _{x_{p}}f\circ \pi _{i}\right)
=\sum_{q=1}^{d}\partial _{x_{q}}\partial _{x_{p}}f\left( x^{(i)},u\right) 
\mathrm{d}x_{q}^{(i)}+\sum_{q=1}^{k}\partial _{u_{q}}\partial
_{x_{p}}f\left( x^{(i)},u\right) \mathrm{d}u_{q}.
\end{equation*}%
(Note that $\omega _{1}\equiv 0$ identically and $\partial _{x_{q}}$ always
denotes the differentiation with respect to the $q$-th coordinate of the
domain $V$.) Then, Frobenius' theorem directly implies the following lemma:

\begin{lemma}[Frobenius]
\label{Frobenius}\mbox{ }\newline
Given $d,k\in \mathbb{N}$, fix a smooth function $f:\mathbb{R}^{d}\times 
\mathbb{R}^{k}\rightarrow \mathbb{R}$ and some open set $V\subseteq \mathbb{R%
}^{d}$. Let $n\in \mathbb{N}$ and $x^{(1)},\dots ,x^{(n)}\in V$ satisfying (%
\ref{relation}) for some fixed $u\in \mathbb{R}^{k}$. Take an open set $%
U\subseteq V^{n}\times \mathbb{R}^{k}$ containing $\mathbf{z}_{n}\doteq
(x^{(1)},\dots ,x^{(n)},u)$. Assume that the one-forms $\omega _{2},\ldots
,\omega _{n}$ (when $n\geq 2$) and $\alpha _{1,1},\ldots ,\alpha
_{1,d},\ldots ,\alpha _{n,1},\ldots ,\alpha _{n,d}$ are linearly independent
in $U$. Then, there is a unique connected local integral submanifold $%
N\subseteq U$ of dimension $(k-n+1)$ passing through $\mathbf{z}_{n}$ such
that any vector field $v$ on $N$ satisfy 
\begin{equation*}
\omega _{i}\left( v\right) =0=\alpha _{i,p}\left( v\right) ,\qquad i\in
\{1,\ldots ,n\},\;p\in \{1,\ldots ,d\}.
\end{equation*}
\end{lemma}

\begin{proof}
Note from \cite[Section 2.1, Theorem 2]{Agricola} that $\mathrm{d}\omega
_{i}=0$ and $\mathrm{d}\alpha _{i,p}=0$ for any $i\in \{1,\ldots ,n\}$ and $%
p\in \{1,\ldots ,d\}$, because $f$ is a smooth function. Therefore,
Frobenius' theorem (see, e.g., \cite[Section 4.1, Theorem 1]{Agricola} or 
\cite[Chapter II\ Theorem 1.1]{frob})\ implies the assertion.
\end{proof}

Lemma \ref{Frobenius} means that there exist an open neighborhood $%
W\subseteq \mathbb{R}^{k-n+1}$ containing $0$ and smooth mappings 
\begin{equation*}
y^{(i)}:W\rightarrow V,\qquad i\in \left\{ 1,\ldots ,n\right\} ,\qquad \text{%
and}\qquad v:W\rightarrow \mathbb{R}^{k}
\end{equation*}%
such that the mapping $\Xi :W\rightarrow N$ defined by $\Xi (s)\doteq
(y^{(1)}(s),\dots ,y^{(n)}(s),v(s))$ is a smooth local parametrization of $N$
satisfying:%
\begin{equation*}
y^{(i)}\left( 0\right) =x^{(i)},\quad v\left( 0\right) =u,\quad f\left(
y^{(i)}\left( s\right) ,v\left( s\right) \right) =f\left( y^{(j)}\left(
s\right) ,v\left( s\right) \right) ,\quad \partial _{x_{p}}f\left(
y^{(i)}\left( s\right) ,v\left( s\right) \right) =0
\end{equation*}%
for all $i,j\in \{1,\ldots ,n\}$, $s\in W$ and $p\in \{1,\ldots ,d\}$.\
Compare this with Equation (\ref{relation}). We can now apply the Frobenius
theorem as described above to the problem of proving the existence of a
submanifold of minimizers of the variational problem (\ref{ssdsdsdsd0}) for
the specific cases discussed in Examples \ref{example r=1} and \ref{example
r=2}.

\paragraph{Example \protect\ref{example r=1}.}

One has $d=1$ and $k=2$. Moreover, the variational problem (\ref{ssdsdsdsd0}%
) can be converted to the one in (\ref{sdsdssdsd}) with $f$ taken to be the
function 
\begin{equation*}
f(x,u)=x^{6}+u_{1}x^{2}+u_{2}x^{4}.
\end{equation*}%
(Recall from Example \ref{example r=1} that $F_{0}$ is $\mathbb{Z}_{2}$%
-transversal, and hence, by means of Corollary \ref{theofin1 copy(7)}, it
follows that $F_{0}$ is $\mathbb{Z}_{2}$-equivalent -- up to a minus sign --
to the above function $f$.)

Now, by taking any parameters $\bar{u}=(\bar{u}_{1},\bar{u}_{2})$ such that $%
\bar{u}_{1}>0$ and $\bar{u}_{2}=-2\sqrt{\bar{u}_{1}}$, it follows from
straightforward calculations that $f(x,\bar{u})$ has three global minima
located at $x=0$ and $x=\pm \bar{u}_{1}^{1/4}$. We take the interval%
\footnote{%
One cannot take $V=\mathbb{R}$ because, by the symmetry of our function $f$,
the minima in $u_{1}^{1/4}$ and $-u_{1}^{1/4}$ produce linearly dependent $1$%
-forms $\omega _{i}$ and $\alpha _{i,j}$. Hence, we must restrict to a set $%
V $ that contains only one of the non-zero minima (here, the positive one).
The excluded minimum can always be recovered using the parity symmetry of $f$%
.} 
\begin{equation*}
V=(-0.5\bar{u}_{1}^{1/4},+\infty ).
\end{equation*}%
Then, the set (\ref{sdsdssdsd}) has cardinality $n=2$, with $\bar{x}^{(1)}=0$
and $\bar{x}^{(2)}=\bar{u}_{1}^{1/4}$ as the minimizers. The relevant $1$%
-forms are given by%
\begin{eqnarray*}
\omega _{2} &=&(6(x^{(2)})^{5}+4u_{2}(x^{(2)})^{3}+2u_{1}x^{(2)})\mathrm{d}%
x^{(2)}-(6(x^{(1)})^{5}+4u_{2}(x^{(1)})^{3}+2u_{1}x^{(1)})\mathrm{d}x^{(1)}
\\
&&\qquad +((x^{(2)})^{2}-(x^{(1)})^{2})\mathrm{d}%
u_{1}+((x^{(2)})^{4}-(x^{(1)})^{4})\mathrm{d}u_{2}, \\
\alpha _{i,1} &=&(30(x^{(i)})^{4}+12u_{2}(x^{(i)})^{2}+2u_{1})\mathrm{d}%
x^{(i)}+2x^{(i)}\mathrm{d}u_{1}+4(x^{(i)})^{3}\mathrm{d}u_{2},\qquad i\in
\{1,2\}.
\end{eqnarray*}%
These forms are linearly independent at the point $\mathbf{z}_{2}\doteq (%
\bar{x}^{(1)},\bar{x}^{(2)},\bar{u}_{1},\bar{u}_{2})\in V^{2}\times \mathbb{R%
}^{2}$. Consequently, they are also linearly independent in an open
neighborhood of $(\bar{x}^{(1)},\bar{x}^{(2)},\bar{u}_{1},\bar{u}_{2})\in
V^{2}\times \mathbb{R}^{2}$. Therefore, by applying Lemma \ref{Frobenius},
there exists a $1$-dimensional connected local integral submanifold $%
N\subseteq V^{2}\times \mathbb{R}^{2}$ passing through $\mathbf{z}_{2}$,
where the cardinality of the set (\ref{sdsdssdsd}) is locally preserved.

\paragraph{Example \protect\ref{example r=2}.}

We now analyze the second example. The corresponding variational problem (%
\ref{sdsdssdsd}) is associated with the following function: 
\begin{equation*}
f(x,u)=x_{1}^{4}+x_{2}^{4}+(u_{3}+\alpha
)x_{1}^{2}x_{2}^{2}+u_{1}x_{1}^{2}+u_{2}x_{2}^{2},
\end{equation*}%
with $\alpha >2$ as in Example \ref{example r=2}, and $d=2$, $k=3$. To
simplify notation we define $a\doteq u_{3}+\alpha $. Taking parameters $\bar{%
u}=(\bar{u}_{1},\bar{u}_{2},\bar{u}_{3})$ such that $\bar{u}_{1}<0$, $\bar{u}%
_{2}=\bar{u}_{1}$ and $\bar{a}>2$ (where $\bar{a}=\bar{u}_{3}+\alpha $), the
function $f(x,\bar{u})$ exhibits four global minima located at $x=(\pm \sqrt{%
-\bar{u}_{1}/2},0)$ and $x=(0,\pm \sqrt{-\bar{u}_{2}/2})$. We take 
\begin{equation*}
V=\left( -0.5\sqrt{-\bar{u}_{1}/2},+\infty \right) \times \left( -0.5\sqrt{-%
\bar{u}_{2}/2},+\infty \right) \subseteq \mathbb{R}^{2}.
\end{equation*}%
The set (\ref{sdsdssdsd}) restricted to $V$ has cardinality $n=2$, with
minimizers $\bar{x}^{(1)}=(\sqrt{-\bar{u}_{1}/2},0)$ and $\bar{x}^{(2)}=(0,%
\sqrt{-\bar{u}_{2}/2})$. The relevant $1$-forms are given by%
\begin{eqnarray*}
\omega _{2}
&=&(4(x_{1}^{(2)})^{3}+2u_{1}x_{1}^{(2)}+2ax_{1}^{(2)}(x_{2}^{(2)})^{2})%
\mathrm{d}%
x_{1}^{(2)}+(4(x_{2}^{(2)})^{3}+2u_{2}x_{2}^{(2)}+2ax_{2}^{(2)}(x_{1}^{(2)})^{2})%
\mathrm{d}x_{2}^{(2)} \\
&&-(4(x_{1}^{(1)})^{3}+2u_{1}x_{1}^{(1)}+2ax_{1}^{(1)}(x_{2}^{(1)})^{2})%
\mathrm{d}%
x_{1}^{(1)}-(4(x_{2}^{(1)})^{3}+2u_{2}x_{2}^{(1)}+2ax_{2}^{(1)}(x_{1}^{(1)})^{2})%
\mathrm{d}x_{2}^{(1)} \\
&&+((x_{1}^{(2)})^{2}-(x_{1}^{(1)})^{2})\mathrm{d}%
u_{1}+((x_{2}^{(2)})^{2}-(x_{2}^{(1)})^{2})\mathrm{d}%
u_{2}+((x_{1}^{(2)})^{2}(x_{2}^{(2)})^{2}-(x_{1}^{(1)})^{2}(x_{2}^{(1)})^{2})%
\mathrm{d}u_{3}, \\
\alpha _{i,1} &=&(12(x_{1}^{(i)})^{2}+2u_{1}+2a(x_{2}^{(i)})^{2})\mathrm{d}%
x_{1}^{(i)}+4ax_{1}^{(i)}x_{2}^{(i)}\mathrm{d}x_{2}^{(i)}+2x_{1}^{(i)}%
\mathrm{d}u_{1}+2x_{1}^{(i)}(x_{2}^{(i)})^{2}\mathrm{d}u_{3}, \\
\alpha _{i,2} &=&(12(x_{2}^{(i)})^{2}+2u_{2}+2a(x_{1}^{(i)})^{2})\mathrm{d}%
x_{2}^{(i)}+4ax_{2}^{(i)}x_{1}^{(i)}\mathrm{d}x_{1}^{(i)}+2x_{2}^{(i)}%
\mathrm{d}u_{2}+2x_{2}^{(i)}(x_{1}^{(i)})^{2}\mathrm{d}u_{3},
\end{eqnarray*}%
with $i\in \{1,2\}$. The $1$-forms are linearly independent at the point $%
\mathbf{z}_{2}\doteq (\bar{x}^{(1)},\bar{x}^{(2)},\bar{u}_{1},\bar{u}_{2},%
\bar{u}_{3})\in V^{2}\times \mathbb{R}^{3}$. Consequently, they remain
linearly independent in an open neighborhood $U\subseteq V^{2}\times \mathbb{%
R}^{3}$ around $\mathbf{z}_{2}$. Applying Lemma \ref{Frobenius} there exists
a $2$-dimensional connected local integral submanifold $N\subset V^{2}\times 
\mathbb{R}^{3}$ passing through $\mathbf{z}_{2}$, where the cardinality of
the set (\ref{sdsdssdsd}) is locally preserved.

\paragraph{Physical Interpretation.}

We now establish a connection between the existence of a (connected) local
submanifold of minimizers -- as guaranteed by Lemma \ref{Frobenius} -- and
the occurrence of phase transitions in the physical model. To this end,
observe that for a model such as (\ref{model unpertubed}), any solution 
\begin{equation*}
c=(c_{1,-},\ldots ,c_{m_{-},-},c_{1,+},\ldots ,c_{m_{+},+})\in \mathbb{C}%
^{m_{-}+m_{+}}
\end{equation*}%
to the variational problem (\ref{variational problem1}) corresponds to an
equilibrium state $\omega $ satisfying 
\begin{equation*}
\omega (B_{n,\kappa })=c_{n,\kappa },\qquad n\in \left\{ 1,\ldots ,m_{\kappa
}\right\} ,\ \kappa \in \left\{ -,+\right\} ,
\end{equation*}%
by virtue of Theorem \ref{theorem structure of omega}. Consequently, if two
distinct minimizers $c^{(1)}$ and $c^{(2)}$ exist with $c_{n,\kappa
}^{(1)}\neq c_{n,\kappa }^{(2)}$ for some pair $(n,\kappa )$, there exist
two distinct equilibrium states $\omega _{1}$ and $\omega _{2}$ of the
associated mean-field model such that 
\begin{equation*}
\omega _{1}(B_{n,\kappa })=c_{n,\kappa }^{(1)}\quad \text{and}\quad \omega
_{2}(B_{n,\kappa })=c_{n,\kappa }^{(2)}.
\end{equation*}%
This directly implies the coexistence of different phases in the system. In
Example \ref{example r=1}, where $m_{+}=0$, $m_{-}=1$ and $%
B_{1,-}=a_{0,\downarrow }a_{0,\uparrow }$, there exists an equilibrium state 
$\omega _{1}$ with $\omega _{1}(a_{0,\downarrow }a_{0,\uparrow })=0$ and
another one $\omega _{2}$ with $\omega _{2}(a_{0,\downarrow }a_{0,\uparrow
})\neq 0$. In this scenario, $\omega _{1}$ is identified with a
ferromagnetic phase, whereas $\omega _{2}$ is associated with a
superconducting phase.

\begin{figure}[tbp]
\centering
\begin{subfigure}{.5\textwidth}
  \centering
  \includegraphics[width=0.85\linewidth]{min1.pdf}
  \caption{$f(x,u)=x^6+u_1x^2+u_2x^4$.}
  \label{fig:sub1}
\end{subfigure}%
\begin{subfigure}{.5\textwidth}
  \centering
  \includegraphics[width=0.7\linewidth]{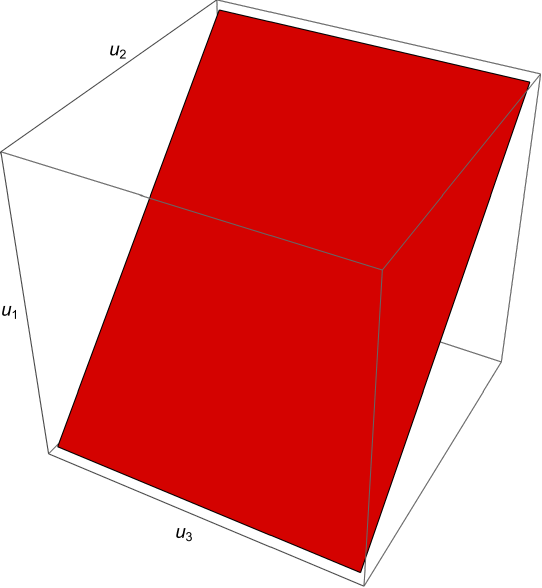}
  \caption{$f(x,u)=x_1^4+x_2^4+ax_1^2x_2^2+u_1x_1^2+u_2x_2^2$.}
  \label{fig:sub2}
\end{subfigure}
\caption{Coexistence manifolds for the functions in Example \protect\ref%
{example r=1} and \protect\ref{example r=2}, respectively.}
\label{figphase}
\end{figure}

In general, one considers the projected manifold $\Pi (N)$, where $\Pi :%
\mathbb{R}^{nd+k}\rightarrow \mathbb{R}^{k}$ is the canonical projection
defined by 
\begin{equation*}
\Pi (x^{(1)},\dots ,x^{(n)},u)=u.
\end{equation*}%
The submanifold $\Pi (N)$ parametrizes the manifold of parameter values $%
u\in \mathbb{R}^{k}$ for which the model exhibits phase coexistence when $%
n\geq 2$. Consequently, any curve in the parameter space intersecting $\Pi
(N)$ transversally corresponds to a first-order phase transition when $n\geq
2$ (see, e.g., Figure \ref{figphase}).

\subsubsection{Additional Technical Assertions}

We conclude with a few elementary technical results. Although standard,
complete proofs are included for the reader's convenience as we lacked a
precise reference.

\begin{lemma}[Continuity of convex functions]
\label{lemma conv cont}\mbox{ }\newline
Any convex function $f:\mathbb{R}^{d}\rightarrow \mathbb{R}$ with $d\in 
\mathbb{N}$ is locally Lipschitz continuous.
\end{lemma}

\begin{proof}
The proof is done in two steps, by showing first that the convex function $f:%
\mathbb{R}^{d}\rightarrow \mathbb{R}$ is locally bounded.\medskip

\noindent \underline{Step 1:} For any $x_{0}\in \mathbb{R}^{d}$, 
\begin{equation*}
S_{x_{0}}\doteq \left\{ x_{0}+\left( \alpha _{1},\ldots ,\alpha _{d}\right)
:\alpha _{1},\ldots ,\alpha _{d}\geq -1\text{\quad and\quad }\alpha
_{1}+\cdots +\alpha _{d}\leq d\right\} \subseteq \mathbb{R}^{d}
\end{equation*}%
is a $d$-simplex with $d+1$ vertices denoted $y_{0},\ldots ,y_{d}\in
S_{x_{0}}$. Hence, by convexity of $f$, for all $x_{0}\in \mathbb{R}^{d}$,%
\begin{equation}
\sup f\left( K_{x_{0}}\right) \leq m_{x_{0}}\doteq \max_{j\in \{0,\ldots
,d\}}f\left( y_{j}\right) \ ,  \label{sdsdsdghghgh}
\end{equation}%
where $K_{x_{0}}$ is the following neighborhood of $x_{0}$:%
\begin{equation*}
K_{x_{0}}\doteq \left\{ x_{0}+\left( \alpha _{1},\ldots ,\alpha _{d}\right)
:-1\leq \alpha _{1},\ldots ,\alpha _{d}\leq 1\right\} \subseteq S_{x_{0}}.
\end{equation*}%
In other words, $f$ is bounded from above on $K_{x_{0}}$ for any $x_{0}\in 
\mathbb{R}^{d}$. For any $x_{0}\in \mathbb{R}^{d}$ and $x\in K_{x_{0}}$,
observe now that $x_{0}-(x-x_{0})\in K_{x_{0}}$ and therefore,%
\begin{equation*}
f\left( x_{0}\right) \leq \frac{1}{2}f\left( x_{0}-\left( x-x_{0}\right)
\right) +\frac{1}{2}f\left( x\right) ,
\end{equation*}%
again by convexity of $f$. It follows that, for all $x_{0}\in \mathbb{R}^{d}$
and $x\in K_{x_{0}}$,%
\begin{equation*}
f\left( x\right) \geq 2f\left( x_{0}\right) -f\left( x_{0}-\left(
x-x_{0}\right) \right) \geq 2f\left( x_{0}\right) -m_{x_{0}},
\end{equation*}%
using also (\ref{sdsdsdghghgh}). Hence, $f$ is locally bounded.\medskip

\noindent \underline{Step 2:} Fix $x_{0}\in \mathbb{R}^{d}$. Let $%
B(x_{0},r)\subseteq K_{x_{0}}$ be the closed ball in $\mathbb{R}^{d}$ of
radius $r\in \mathbb{R}^{+}$, centered at $x_{0}$. Define $M_{x_{0}}\doteq
\sup f(B(x_{0},1))<\infty $ (Step 1). Assume, by contradiction, the
existence of two distinct vectors $x,y\in B(x_{0},1/2)$ such that%
\begin{equation}
\left\vert f\left( y\right) -f\left( x\right) \right\vert
>4M_{x_{0}}\left\Vert y-x\right\Vert _{\mathbb{R}^{d}}  \label{sddsdsdsdsd}
\end{equation}%
with $\left\Vert \cdot \right\Vert _{\mathbb{R}^{d}}$ being the usual
(euclidean) norm of $\mathbb{R}^{d}$. Let 
\begin{equation*}
z\doteq y+\frac{1}{2\left\Vert y-x\right\Vert _{\mathbb{R}^{d}}}\left(
y-x\right) \in B\left( x_{0},1\right) .
\end{equation*}%
Note that $y$ is a convex combination of $x$ and $z$: 
\begin{equation*}
y=\frac{2\left\Vert y-x\right\Vert _{\mathbb{R}^{d}}}{\left( 2\left\Vert
y-x\right\Vert _{\mathbb{R}^{d}}+1\right) }z+\frac{1}{\left( 2\left\Vert
y-x\right\Vert _{\mathbb{R}^{d}}+1\right) }x.
\end{equation*}%
Therefore, by convexity of $f$ and Assumption (\ref{sddsdsdsdsd}), 
\begin{equation*}
4M_{x_{0}}<\frac{\left\vert f\left( y\right) -f\left( x\right) \right\vert }{%
\left\Vert y-x\right\Vert _{\mathbb{R}^{d}}}\leq \frac{2\left\vert f\left(
z\right) -f\left( x\right) \right\vert }{\left( 2\left\Vert y-x\right\Vert _{%
\mathbb{R}^{d}}+1\right) }\leq 2\left\vert f\left( z\right) -f\left(
x\right) \right\vert \leq 2\left( \left\vert f\left( z\right) \right\vert
+\left\vert f\left( x\right) \right\vert \right) ,
\end{equation*}%
which contradicts the inequality $|f(u)|\leq M_{x_{0}}$ for all $u\in
B(x_{0},1)$. Therefore, Inequality (\ref{sddsdsdsdsd})\ cannot be true,
i.e., for all $x,y\in B(x_{0},1/2)$, one has%
\begin{equation*}
\left\vert f\left( y\right) -f\left( x\right) \right\vert \leq
4M_{x_{0}}\left\Vert y-x\right\Vert _{\mathbb{R}^{d}}.
\end{equation*}%
In other words, $f$ is locally Lipschitz continuous.
\end{proof}

By a straightforward modification of the proof of Lemma \ref{lemma conv cont}%
, we obtain the following generalized result:

\begin{proposition}[Equicontinuity of converging convex functions]
\label{prop convex equicont}\mbox{ }\newline
Let $(f_{i})_{i\in I}$ be any pointwise converging net of convex functions $%
\mathbb{R}^{d}\rightarrow \mathbb{R}$ \ with $d\in \mathbb{N}$. Then, the
family $\{f_{i}\}_{i\in I}$ of functions is Lipschitz equicontinuous in
bounded subsets of $\mathbb{R}^{d}$. In particular, $\{f_{i}\}_{i\in I}$ is
uniformly bounded in bounded subsets of $\mathbb{R}^{d}$.
\end{proposition}

For the reader's convenience, we conclude this brief subsection by setting
out a slightly simplified version of \cite[Theorem 7.14]{RudinRCA}, which is
useful in the proof of Theorem \ref{th Hess cont conv}. To this end, denote
by $\mathrm{\lambda }$ the Lebesgue measure on $\mathbb{R}^{d}$ ($d\in 
\mathbb{N}$). Recall that any positive Borel measure $\mu $ on $\mathbb{R}%
^{d}$ admits a unique Lebesgue decomposition $\mu =h\cdot \mathrm{\lambda }%
+\mu _{s}$, where $\mu _{s}\perp \mathrm{\lambda }$ (meaning $\mu _{s}$ is
singular with respect to $\mathrm{\lambda }$) and $h:\mathbb{R}%
^{d}\rightarrow \mathbb{R}^{+}$ is a non-negative measurable function, known
as the Radon-Nikodym derivative of the absolutely continuous component $\mu
_{a}\doteq h\cdot \mathrm{\lambda }$ with respect to $\mathrm{\lambda }$.
Under these definitions, \cite[Theorem 7.14]{RudinRCA} directly yields the
following result:

\begin{theorem}
\label{th Rudin legal}\mbox{ }\newline
Let $\mu $ be any positive Borel measure on $\mathbb{R}^{d}$ with $d\in 
\mathbb{N}$, and let $\mu =h\cdot \mathrm{\lambda }+\mu _{s}$ be its
Lebesgue decomposition. Then, for $x\in \mathbb{R}^{d}$ Lebesgue-a.e., one
has:%
\begin{equation*}
\lim_{r\rightarrow 0^{+}}\frac{\mu (B_{r}(x))}{\mathrm{\lambda }(B_{r}(x))}%
=h(x).
\end{equation*}
\end{theorem}

\bigskip \noindent \textit{Acknowledgments:} \textbf{None} of the proofs in
the paper were carried out using AI. The Alexandrov theorem was identified
with AI assistance, but the proof of its modified version, Theorem \ref{th
Hess cont conv}, was carried out completely independently of this reference,
long before any AI was used. This work is supported by the following grants:

\begin{itemize}
\item Grant PID2024-156184NB-I00 funded by MICIU/AEI/10.13039/501100011033
and cofunded by the European Union.

\item {Grant IT1875-26 and BERC 2022-2025 program funded by the Basque
Government}.

\item FAPESP grant 2025/12824-5 and CNPq grant 303682/2025-6.
\end{itemize}


\begin{thebibliography}{99}
\bibitem{Pirogov-Sinai1} S. A. Pirogov and Ya. G. Sinai, Phase diagrams of
classical lattice systems, \textit{Theoretical and Mathematical Physics} 
\textbf{25} (1975) 1185-1192.

\bibitem{Pirogov-Sinai2} S. A. Pirogov and Ya. G. Sinai, Phase diagrams of
classical lattice systems continuation, \textit{Theoretical and Mathematical
Physics} \textbf{26} (1976) 39-49.

\bibitem{Sinai} Ya. Sinai, \textit{Theory of phase transitions. Rigorous
results}, \textquotedblleft Nauka\textquotedblright , Moscow, 1980; English
transl., Pergamon, London, 1982.

\bibitem{Minlos} R. A. Minlos, \textit{Introduction to Mathematical
Statistical Physics}, University Lecture Series, Volume 19, American
Mathematical Society, Providence, Rhode Island, 2000.

\bibitem{Frohlich-RB-Uelt} J. Fr\"{o}hlich, L. Rey-Bellet and D. Ueltschi,
Quantum Lattice Models at Intermediate Temperature, \textit{Commun. Math.
Phys.} \textbf{224} (2001) 33-63.

\bibitem{Curie-Weiss} S. Friedli, and Y. Velenik, \textit{Statistical
Mechanics of Lattice Systems: A Concrete Mathematical Introduction},
Cambridge: Cambridge University Press, 2017.

\bibitem{Thou} D. J. Thouless, \textit{The Quantum Mechanics of Many--Body
Systems. Second Edition, }Academic Press, New York, 1972.

\bibitem{Kac-limitproceeding} J.-B. Bru, W. de Siqueira Pedra and K.
Rodrigues Alves, \textit{Thermodynamic Game and The Kac Limit in Quantum
Lattices}, pp 247-266 (19 pages) in: Correggi, M., Falconi, M. (eds) Quantum
Mathematics II. INdAM 2022. Springer INdAM Series, v. 58. Springer, 2023.

\bibitem{Kac-limit} J.-B. Bru, W. de Siqueira Pedra and K. Rodrigues Alves,
From Short-Range to Mean-Field Models in Quantum Lattices. \textit{Adv.
Theor. Math. Phys.} \textbf{28}(1) (2024) 69-159.

\bibitem{StewPost} T. Poston and I. Stewart, \textit{Catastrophe theory and
its Applications}, Dover Books on Mathematics, 1978.

\bibitem{BruPedra1} J.-B. Bru and W. de Siqueira Pedra, Effect of a locally
repulsive interaction on s--wave superconductors, \textit{Rev. Math. Phys.} 
\textbf{22}(3) (2010) 233-303.

\bibitem{kaue1} K.\ Rodrigues\ Alves. Catastrophe theory for $\gamma $%
-invariant unfoldings with applications to quantum many-body theory.
arXiv:2401.10628 [math-ph] (2024).

\bibitem{Ueltschi} D. Ueltschi, Analyticity in Hubbard Models, \textit{J.
Stat. Phys.} \textbf{95}(3/4) (1999) 693-717.

\bibitem{BruPedra2} J.-B. Bru and W. de Siqueira Pedra, Non-cooperative
Equilibria of Fermi Systems With Long Range Interactions, \textit{Memoirs of
the AMS} \textbf{224}, no. 1052 (2013).

\bibitem{BruZagrebnov8} V. A. Zagrebnov and J.-B. Bru, The Bogoliubov Model
of Weakly Imperfect Bose Gas.\textit{\ Phys. Rep.} \textbf{350} (2001)
291-434.

\bibitem{Agricola} I. Agricola and T. Friedrich, \textit{Global Analysis:
Differential Forms in Analysis, Geometry, and Physics}, American
Mathematical Society, Providence, Rhode Island, 2002.

\bibitem{frob} R.L. Bryant, S.S. Chern, R.B. Gardner, H.L. Goldschmidt, P.
A. Griffiths, \textit{Exterior Differential Systems}, Springer-Verlag, New
York Inc., 1991.

\bibitem{xuan2023high} T.X. Nguyen and R. Fern\'{a}ndez, High-Temperature
Cluster Expansion for Classical and Quantum Spin Lattice Systems With
Multi-Body Interactions, \textit{J. Stat. Phys.} \textbf{191} (2024) article
number 13.

\bibitem{BruPedra-textbook} J.-B. Bru and de Siqueira Pedra, $C^{\ast }$%
\textit{-Algebra and Mathematical Foundations of Quantum Statistical
Mechanics}, Latin American Mathematics Series - UFSCar subseries, Springer
Nature Switzerland AG, 2023.

\bibitem{BruPedra-MFII} J.-B. Bru and W. de Siqueira Pedra, Classical
Dynamics Generated by Long-Range Interactions for Lattice Fermions and
Quantum Spins, \textit{J. Math. Anal. Appl.} \textbf{493}(1) (2021) 124434
(pp 61).

\bibitem{Rudin} W. Rudin, \textit{Functional Analysis}, McGraw-Hill Science,
1991.

\bibitem{Araki-Moriya} H. Araki and H. Moriya, Equilibrium Statistical
Mechanics of Fermion Lattice Systems, \textit{Rev. Math. Phys.} \textbf{15}
(2003) 93-198.

\bibitem{atomiclimit1} R. J. Bursill and C. J. Thompson, Variational bounds
for lattice fermion models II. Extended Hubbard model in the atomic limit, 
\textit{J. Phys. A Math. Gen.} \textbf{26} (1993) 4497.

\bibitem{atomiclimit2} F. P. Mancini, F. Mancini and A. Naddeo, Exact
solution of the extended Hubbard model in the atomic limit on the Bethe
lattice, \textit{Journal of optoelectronics and advanced materials} \textbf{%
10}(Iss. 7) (2008) 1688-1693.

\bibitem{BruPedraAniko} J.-B. Bru, W. de Siqueira Pedra and A. D\"{o}mel, A
microscopic two--band model for the electron--hole asymmetry in high-$T_{c}$
superconductors and reentering behavior, \textit{J. Math. Phys.} \textbf{52}
(2011) 073301-(1--28).

\bibitem{RudinRCA} W. Rudin, \textit{Real and Complex Analysis} (Higher
Mathematics Series), McGraw-Hill Education, 3rd Edition, 1986.

\bibitem{Bauer} H. Bauer, \textit{Measure and Integration Theory}, de
Gruyter Studies in Mathematics 26, Walter de Gruyter GmbH \& Co, Berlin,
2001.

\bibitem{BRetal1} J.-B. Bru and W. de Siqueira Pedra, Universal Bounds for
Large Determinants from Non-Commutative H\"{o}lder Inequalities in Fermionic
Constructive Quantum Field Theory, \textit{Math. Models Methods Appl. Sci.} 
\textbf{27}(10) (2017) 1963-1992.

\bibitem{LD1} J.-B. Bru, N. J. B. Aza, W. de Siqueira Pedra, L. M\"{u}%
ssnich, Large deviations in weakly interacting fermions: Generating
functions as Gaussian Berezin integrals and bounds on large Pfaffians, 
\textit{Rev. Math. Phys.} \textbf{34}(1) (2022) 2150034 (73 pp).

\bibitem{Meisner} J.-B. Bru and W. de Siqueira Pedra, Microscopic
Foundations of the Meissner Effect -- Thermodynamic Aspects, \textit{Rev.
Math. Phys.} \textbf{25} (2013) 1350011--1-66.

\bibitem{landau1} L. D. Landau, On the theory of phase transitions, \textit{%
Zh. eksp. teor. Fiz.} \textbf{7} (1937) 19-32.

\bibitem{ginzburg1} V.L. Ginzburg and L.D. Landau, On the Theory of
Superconductivity. \textit{Zh. Eksp. Teor. Fiz.} \textbf{20}, 1064, (1950).
The paper can be found in: V. L. Ginzburg and L. D. Landau, \textit{On
Superconductivity and Superfluidity}, Springer, Berlin, Heidelberg, 2009,
Chapter 4.

\bibitem{tinkham1} M. Tinkham, \textit{Introduction to superconductivity},
McGraw Hill, 2nd edition, 1996.

\bibitem{golubitsky1} M. Golubitsky and D. G. Schaeffer, \textit{%
Singularities and groups in bifurcation theory: volume I}, Springer, 1984.

\bibitem{golubitsky2} M. Golubitsky, I. Stewart and D. G. Schaeffer, \textit{%
Singularities and groups in bifurcation theory: volume II}, Springer, 1985.
\end{thebibliography}
\end{document}